\documentclass[a4paper,11pt]{article}
\ifdefined\XeTeXversion\else\ifdefined\pdfoutput\pdfoutput=1\fi\fi
\usepackage[utf8]{inputenc}
\usepackage{upgreek}
\usepackage{dutchcal}
\usepackage{graphicx}
\usepackage{jheppub}
\makeatletter
\gdef\@fpheader{}
\makeatother
\usepackage{booktabs}
\usepackage{flafter}
\usepackage{amsmath,amssymb,amsthm}
\usepackage{mleftright}
\mleftright
\usepackage{tikz}
\usetikzlibrary{arrows.meta,decorations.pathmorphing,decorations.markings}
\tikzset{marrow/.style={postaction={decorate,decoration={markings,mark=at position #1 with {\arrow{>}}}}}}
\definecolor{pathA}{RGB}{0,114,178}
\definecolor{pathB}{RGB}{213,94,0}
\definecolor{pathD}{RGB}{0,158,115}
\definecolor{pathE}{RGB}{204,121,167}
\renewcommand{\to}{\longrightarrow}

\newcommand{\eqlinkraise}{3.5}
\newcommand{\raiseeqlink}{\renewcommand{\HyperRaiseLinkHook}{\setlength\HyperRaiseLinkLength{\eqlinkraise\baselineskip}}}
\AddToHook{env/equation/begin}{\raiseeqlink}
\AddToHook{env/align/begin}{\raiseeqlink}

\newtheorem{result}{Result}
\newtheorem{conjecture}{Conjecture}

\title{A singular deformation of the cubic oscillator and the ODE/IM correspondence}

\author{Nicol\`o Brizio}
\affiliation{Dipartimento di Fisica e Astronomia, Universit\`a degli Studi di Padova and INFN, Sezione di Padova, Via Marzolo 8, 35131 Padova, Italy}
\emailAdd{nicolo.brizio@unipd.it}

\abstract{In the ODE/IM correspondence the two Lee--Yang primaries are described by cubic oscillators with different centrifugal terms. We deform the oscillator by introducing three regular singular points that move with the energy and have monodromy of order three. The deformed potential is regular at the origin and reproduces the centrifugal term of the identity at large distances. We obtain closed-form expressions for the first two subleading WKB periods of the Stokes multiplier. The first defines an effective central charge that decreases monotonically from the ground-state value to that of the identity as the scale increases. Any centrifugal term that reproduces the first period gives the opposite sign for the second throughout the interpolation. For each spectral determinant the Baxter TQ relation still closes on a single entire function of the rapidity, although this function is no longer periodic. The fusion relations close on four functions and the energy-dependent trace of the total monodromy around the three singular points. We conjecture that six coupled thermodynamic Bethe ansatz equations with source terms determine the Stokes multiplier and both periods. We sketch their derivation from the differential equation. Solving the equations numerically without imposing any reality condition, we recover both periods.}

\arxivnumber{2612.29276}

\begin{document}
\addtocontents{toc}{\protect\linespread{0.94}\protect\selectfont}
\setcounter{tocdepth}{2}
\maketitle
\flushbottom
\renewcommand{\floatpagefraction}{0.85}
\setlength{\emergencystretch}{1.2em}
\relpenalty=10000
\binoppenalty=10000

\section{Introduction}

The ODE/IM correspondence relates the spectral determinants of ordinary differential equations to the eigenvalues of the $\mathrm{Q}$-operators of integrable models~\cite{Dorey:1998pt,Bazhanov:1998wj,Suzuki:1999,Dorey:1999uk}. It is reviewed in~\cite{Dorey:2007zx,Dorey:2019ngq,Ito:2025book}, and it extends to higher-rank algebras~\cite{Dorey:1999pv,Dorey:2000ma,Dorey:2006an,Ito:2020num}. In its simplest form the Schr\"odinger equation with potential $x^{2\alpha}+l(l+1)/x^2$ describes the conformal field theory with central charge $c=1-6\alpha^2/(\alpha+1)$, in the state fixed by the twist $p=(2l+1)/(4(\alpha+1))$~\cite{Bazhanov:1998wj,Bazhanov:1994ft,Bazhanov:1996dr}. The spectral determinants satisfy the Baxter $\mathrm{TQ}$ relation, which follows from the Symanzik rotation of the equation~\cite{Dorey:1999uk,Sibuya:1975}. The counting function built from them satisfies a nonlinear integral equation of Destri--de Vega type~\cite{Dorey:1998pt,Bazhanov:1996dr,Klumper:1991,Destri:1992qk}. The ground-state energy can be read both from the energy functional of this integral equation and from the Wentzel--Kramers--Brillouin (WKB) expansion of the spectral determinants~\cite{Dorey:1998pt,Bazhanov:1994ft,Voros:1983}.

For $\alpha=3/2$ the equation is the cubic oscillator, which corresponds to the Lee--Yang model~\cite{Cardy:1985yy,Cardy:1989fw} and has been studied extensively in this context, also in its $\mathcal{PT}$-symmetric form~\cite{Dorey:2001uw}. The model has two primary fields, and the centrifugal term distinguishes between them. With $l=0$ the equation describes the primary of weight $-1/5$, and with $l=1$ it describes the identity.

In this paper we study an equation that interpolates between these two cases. We add to the cubic oscillator three regular singular points, placed symmetrically around the origin. Closer to the origin than the singular points there is no centrifugal term, and farther away there is the term $2/x^2$ of the identity. The distance of the singular points from the origin depends on the energy and on a scale $r$. At small $r$ they are far away and the equation describes the first primary. At large $r$ they collapse onto the origin and the equation describes the identity. The monodromy around each of them has order three, so that they are not apparent singularities.

We ask what survives of the correspondence under this deformation. The Symanzik rotation survives, and with it the $\mathrm{TQ}$ relation. The spectral determinants, instead, are no longer periodic in the rapidity, and the usual derivation of the nonlinear integral equation fails. Our results are the following.
\begin{enumerate}
\item[\textit{(i)}] We compute the first two subleading WKB periods of the Stokes multiplier in closed form (Section~\ref{sec:energy}). The first defines $c_{\textit{eff}}(r)$, which decreases monotonically from $2/5$ to $-22/5$, the values of $c-24h$ for the two primaries. It splits into a regular part, analytic in the coupling $\tau\propto r^{12/5}$ near zero, and a contribution from the singular points of the form $r^2$ times a power series in $\tau$. The second period is positive for every $r>0$, whereas a centrifugal term matching the first period would make it negative. The deformation therefore cannot be absorbed into a scale-dependent angular momentum.
\item[\textit{(ii)}] The singular points enter the $\mathrm{TQ}$ relation only through the path along which the subdominant solution is continued to the origin (Section~\ref{sec:functional}). For each spectral determinant the relation closes on a single entire function of the rapidity, which is no longer periodic. The fusion relations of the Stokes multiplier close on four functions, as for a generic twist, with the twist replaced by the trace of the total monodromy around the singular points, which depends on the spectral parameter.
\item[\textit{(iii)}] The expansion of the spectral determinants at large rapidity contains the two parts of $c_{\textit{eff}}$ separately, and in the Stokes multiplier only their sum remains (Section~\ref{sec:asymptotics}).
\item[\textit{(iv)}] We conjecture that six coupled equations of thermodynamic Bethe ansatz (TBA) type determine the Stokes multiplier and both periods (Section~\ref{sec:tba}). A real zero of the Stokes multiplier, the hole, gives rise to source terms when one of the integration contours passes above it. We sketch a derivation in terms of Wronskians. In the numerical solution we allow the hole position to be complex, imposing no reality condition. Both periods agree with the closed forms (Section~\ref{sec:numerics}).
\item[\textit{(v)}] In the scaled variable the equation has the form that arises in affine $\widehat{\mathfrak{sl}}_2$ Gaudin models with six sites, and $c_{\textit{eff}}$ is the eigenvalue of a quadratic Hamiltonian on the reference state (Section~\ref{sec:gaudin}). At this stage this is a reformulation of the WKB formula and not an independent derivation.
\end{enumerate}

\paragraph{Relation to other work.}
Off criticality the correspondence is richer. For the massive sine-Gordon model it involves a modified sinh-Gordon equation~\cite{Lukyanov:2010rn}, and analogous constructions exist for other massive models~\cite{Dorey:2012bx,Ito:2013aea,Adamopoulou:2014fca,Bazhanov:2013cua,Negro:2016yuu,Ito:2015toda,Ito:2016b2,Ito:2018nlie,Ito:2023wkb}. In these cases, as in our equation, the spectral parameter enters in two ways, through $e^\vartheta$ and through $e^{-\vartheta}$. Recent developments of the correspondence include $\mathrm{T}\bar{\mathrm{T}}$ deformations~\cite{Aramini:2022wbn} of the type introduced in~\cite{Smirnov:2016lqw,Cavaglia:2016oda}, higher-spin theories~\cite{Ashok:2024}, the scaling Lee--Yang model~\cite{Tateo:2026} and its generalised Gibbs ensembles~\cite{Ashok:2026}, and integrable spin chains~\cite{Ashok:2026b,Bazhanov:2019alt,Bazhanov:2020z2,Kotousov:2023zr,Gehrmann:2024,Kotousov:2025zr,Kotousov:2026z5}.

On the side of exact WKB analysis, polynomial deformations of monomial potentials lead to deformed TBA systems~\cite{Masoero:2010is,Ito:2017ypt,Ito:2018eon}, also for equations of higher order~\cite{Ito:2021higher,Ito:2021wall}. A correction of first order in the Planck constant leads to $\mathbb{Z}_4$-extended TBA systems~\cite{Ito:2024susy,Shu:2025wall}. TBA equations for polynomial potentials with a regular singularity were derived in~\cite{Ito:2019jio} and continued to other problems in~\cite{Gabai:2021,Ito:2023stark,Ito:2024dtype}.

Regular singular points have appeared in the correspondence in several ways. Singular points with trivial monodromy, whose positions are fixed by algebraic equations of Bethe type, describe the excited states~\cite{Bazhanov:2003ua,Fioravanti:2004cz,Feigin:2007mr,Masoero:2018rel,Conti:2020zft}, also in the massive case~\cite{Bazhanov:2013cua,Bazhanov:2013fuchs}. Equations with several singular points at fixed positions describe the Fateev model~\cite{Bazhanov:2013cua,Bazhanov:2013fuchs,Lukyanov:2013wra,Bazhanov:2014wind}, the sausage model~\cite{Bazhanov:2017saus} and generalised affine Gaudin models~\cite{Kotousov:2021vih}. The expectation values of chiral Kondo line defects are given by the Stokes data of equations of this type~\cite{Gaiotto:2020fdr,Gaiotto:2020dhf,Wu:2021}, and related equations appear in problems with a boundary~\cite{Lukyanov:2003rt,Lukyanov:2006cu}. The singular points move with the spectral parameter in the generalised Gibbs ensembles of the Lee--Yang model~\cite{Ashok:2026} and in the spin chain of~\cite{Ashok:2026b}, where the coefficients of the cubic oscillator depend on it. There they are double poles, which describe the identity and the excited states, and the condition of trivial monodromy fixes their positions.

The singular points of this paper are of a different kind. No condition on the monodromy fixes their positions, and their monodromy is not trivial. In the scaled coordinate $\hat x=x\mathrm{E}^{-1/3}$, with $\mathrm{E}$ the energy, they do not even move. It is therefore their monodromy, rather than their motion, that distinguishes them from the apparent poles of~\cite{Ashok:2026,Ashok:2026b,Bazhanov:2003ua}.

\paragraph{Organisation.}
Section~\ref{sec:model} defines the equation and collects its constants and scales. Sections~\ref{sec:energy} to~\ref{sec:gaudin} contain the results in the order of the list above, and Section~\ref{sec:conclusions} our conclusions and the open questions. Results~\ref{res:closed} to~\ref{res:closure} are proved in Appendix~\ref{app:periods}. Appendix~\ref{app:fusion} finds the trace of the total monodromy at small energy, Appendix~\ref{app:asymptotics} the expansion of the spectral determinants at large energy, and Appendix~\ref{app:paths} the driving terms of the integral equations from the classical curve.

\section{The model}\label{sec:model}

We add to the cubic oscillator three regular singular points whose positions depend on $\tilde{\mathrm{E}}=s^6/\mathrm{E}$. The equation then depends on the energy in two ways, through $\mathrm{E}$ and through $\tilde{\mathrm{E}}$. In this section we define it, collect the constants that appear throughout the paper, and describe the singular points and the symmetries.

\subsection{The equation}

Let $s>0$ and $\mathrm{A}<0$. We write the two spectral parameters in terms of a rapidity $\vartheta$,
\begin{equation}\label{eq:spectral_params}
\mathrm{E} = s^3 e^{\kappa\vartheta}\,, \qquad \tilde{\mathrm{E}} = s^3 e^{-\kappa\vartheta}\,, \qquad \kappa = \frac{6}{5}\,.
\end{equation}
The potential is built from an exponent $\mu>0$. Let
\begin{equation}\label{eq:U_mu}
\omega = -\mu\log\left(1-\zeta\right)\,, \qquad \zeta = \frac{\mathrm{A}}{2\mu}\tilde{\mathrm{E}}x^3\,, \qquad \mathrm{U} = \omega'^2 - \omega'' = \frac{3\mu\,\zeta\left(\left(3\mu-1\right)\zeta-2\right)}{x^2\left(1-\zeta\right)^2}\,.
\end{equation}
By construction $e^{-\omega}=(1-\zeta)^\mu$ solves $-\psi''+\mathrm{U}\psi=0$. The potential $\mathrm{U}$ takes a simple form in three regions.
\begin{enumerate}
\item[\textit{(i)}] Near a point $x_*$ where $\zeta=1$ its expansion is
\begin{equation}\label{eq:U_near_xstar}
\mathrm{U}=\frac{\mu\left(\mu-1\right)}{\left(x-x_*\right)^2}+\frac{2\mu^2}{x_*\left(x-x_*\right)}+\mathcal{O}\left(1\right)\,.
\end{equation}
It follows from $1-\zeta=1-(x/x_*)^3=-(3y/x_*)\,(1+y/x_*+\mathcal{O}(y^2))$ with $y=x-x_*$, which gives $\omega'=-\mu/y-\mu/x_*+\mathcal{O}(y)$. The local exponents are $\mu$ and $1-\mu$, and the local monodromy has eigenvalues $e^{\pm 2\pi \imath\mu}$.\footnote{For instance, for $\mu=2/3$ one has $\mathrm{U}\simeq-2/(9y^{2})$. Inserting $\psi\sim y^{\lambda}$ gives $\lambda(\lambda-1)=-2/9$, hence $\psi\simeq\mathrm{a}\,y^{2/3}+\mathrm{b}\,y^{1/3}$ with constants $\mathrm{a}$ and $\mathrm{b}$. A full turn around $x_*$ multiplies the two terms by $e^{4\pi\imath/3}=e^{2\pi\imath\mu}$ and $e^{2\pi\imath/3}=e^{-2\pi\imath\mu}$.}
\item[\textit{(ii)}] Near the origin $\mathrm{U} = -3\mathrm{A}\tilde{\mathrm{E}}x + \mathcal{O}(x^4)$. There is no centrifugal term.
\item[\textit{(iii)}] At large $x$, $\mathrm{U}=3\mu(3\mu-1)/x^2+\mathcal{O}(x^{-5})$. This is a centrifugal term $l_\infty(l_\infty+1)/x^2$ with $l_\infty = 3\mu-1$.
\end{enumerate}

We take $\mu=2/3$. At large $x$ one then has $l_\infty=1$, the value that describes the identity in the undeformed correspondence. The local exponents are $2/3$ and $1/3$, and the local monodromy has order three.

At $\mu=2/3$ one has $\zeta=3\mathrm{A}\tilde{\mathrm{E}}x^3/4$, and the equation is
\begin{equation}\label{eq:schrodinger}
-\psi'' + \left[x^3 + \mathrm{U}\left(x\right)\right]\psi = \mathrm{E}\psi\,, \qquad
\mathrm{U} = \omega'^2 - \omega'' = \frac{2\zeta\left(\zeta-2\right)}{x^2\left(1-\zeta\right)^2} = \frac{2}{x^2}\left(1 - \frac{1}{\left(1-\zeta\right)^2}\right)\,.
\end{equation}
In short, the equation is a cubic oscillator with no centrifugal term for $|x|\ll|x_*|$, and with the centrifugal term $2/x^2$ for $|x|\gg|x_*|$.

\subsection{Constants and scales}

A few constants appear throughout the paper. Each of them comes from a simple property of the equation.

\paragraph{Rotation.}
Let $q=e^{2\pi\imath/5}$, so that $q^5=1$, and consider the Symanzik rotation $x\to qx$~\cite{Dorey:1999uk,Sibuya:1975} combined with the shift $\vartheta\to\vartheta-\imath\nu$, where $\nu=2\pi/3$. Since $\kappa\nu=4\pi/5$, the shift sends $\mathrm{E}$ to $q^{-2}\mathrm{E}$ and $\tilde{\mathrm{E}}$ to $q^{2}\tilde{\mathrm{E}}$. The combined transformation multiplies each quantity by the following factor.
\begin{center}
\begin{tabular}{c|cccccc}
 & $\mathrm{d}^2/\mathrm{d}x^2$ & $x^3$ & $\mathrm{E}$ & $\tilde{\mathrm{E}}$ & $\zeta\propto\tilde{\mathrm{E}}x^3$ & $\mathrm{U}$ \\
\hline
\textit{factor} & $q^{-2}$ & $q^{3}=q^{-2}$ & $q^{-2}$ & $q^{2}$ & $q^{5}=1$ & $q^{-2}$
\end{tabular}
\end{center}
The potential $\mathrm{U}$ scales as $\mathrm{d}^2/\mathrm{d}x^2$ because it is built from two $x$-derivatives of a function of the invariant $\zeta$. All the terms of the equation acquire the same factor $q^{-2}$, and the deformation preserves the symmetry. Hence, if $\psi(x,\vartheta)$ solves the equation at rapidity $\vartheta$, so does $\psi(qx,\vartheta-\imath\nu)$.

\paragraph{Twists and weights.}
In the undeformed correspondence the centrifugal term $l(l+1)/x^2$ selects a highest-weight state of the Lee--Yang model. The state is labelled by the twist $p=(2l+1)/(4(\alpha+1))$ with $\alpha=3/2$, that is $p=(2l+1)/10$. The twist determines the weight $h$ of the state and the coefficient $\mathfrak c$ of its energy on the cylinder~\cite{Dorey:1998pt,Bazhanov:1998wj,Bazhanov:1994ft},
\begin{equation}\label{eq:h_ceff}
h\left(p\right) = \frac{5}{2}p^2 - \frac{9}{40}\,, \quad \mathfrak c\left(p\right) = c - 24h\left(p\right) = 1 - 60p^2\,,
\end{equation}
where $c=-22/5$ is the central charge of the Lee--Yang model. 

The deformed equation has two twists, one for each of the two regions. Near the origin $l=0$ and the twist is $p=1/10$, which gives $h=-1/5$ and $\mathfrak c=2/5$. At large $x$ one has $l_\infty=1$ and the twist is $p_\infty=(2l_\infty+1)/10=3/10$, which gives $h=0$ and $\mathfrak c=-22/5$. The two weights are those of the two primaries of the Lee--Yang model, the second one being the identity. The two values of $\mathfrak c$ are the two limits of the function $c_{\textit{eff}}$ of Section~\ref{sec:energy}. 

\paragraph{Scale and coupling.}
We parametrise $\mathrm{E}=s^3e^{\kappa\vartheta}$ and $\tilde{\mathrm{E}}=s^3e^{-\kappa\vartheta}$ with $\kappa=6/5$, and define\footnote{An integration by parts gives $\mathrm{B}=(6/5)\int_0^\infty\mathrm{d}u/\sqrt{1+u^3}=(2/5)\,\textbf{B}(1/3,1/6)$, and the closed form follows from $\Gamma(1/6)\,\Gamma(5/6)=2\pi$.}
\begin{equation}\label{eq:B_const}
r=\mathrm{B}\,s^{5/2}\,,\qquad
\mathrm{B} = 2\int_0^\infty \left(\sqrt{u^3+1} - u^{3/2}\right)\,\mathrm{d}u = \frac{2\sqrt{\pi}\,\Gamma\left(4/3\right)}{\Gamma\left(11/6\right)}\,,
\end{equation}
\begin{equation}\label{eq:tau}
\tau = \frac{3}{4}\,\mathrm{A}\,s^6<0\,,\qquad t=-\tau>0\,.
\end{equation}
With this normalisation $\mathrm{B}\,\mathrm{E}^{5/6}=re^{\vartheta}$, as for a massless particle of rapidity $\vartheta$. In the scaled variable $\hat{x}=x\,\mathrm{E}^{-1/3}$ one has $\zeta=\tau\hat{x}^3$.

\begin{samepage}
The equation depends on $s$, $\mathrm{A}$ and $\vartheta$ only through $\mathrm{E}=s^3e^{\kappa\vartheta}$ and $\mathrm{A}\tilde{\mathrm{E}}=\mathrm{A}s^3e^{-\kappa\vartheta}$. These combinations do not change if $s$, $\mathrm{A}$ and $\vartheta$ are transformed together as follows, with $b>0$.
\begin{center}
\renewcommand{\arraystretch}{1.4}
\begin{tabular}{c|ccc|c}
 & $s\to bs$ & $\mathrm{A}\to b^{-6}\mathrm{A}$ & $\vartheta\to\vartheta-\frac{5}{2}\log b$ & \textit{combined} \\
\hline
$\mathrm{E}$ & $b^{3}$ & $1$ & $b^{-3}$ & $1$ \\
$\mathrm{A}\tilde{\mathrm{E}}$ & $b^{3}$ & $b^{-6}$ & $b^{3}$ & $1$ \\
$re^{\vartheta}$ & $b^{5/2}$ & $1$ & $b^{-5/2}$ & $1$ \\
$\tau$ & $b^{6}$ & $b^{-6}$ & $1$ & $1$
\end{tabular}
\end{center}
\end{samepage}
Different values of $s$ and $\mathrm{A}$ with the same $\tau$ therefore describe the same problem, up to a shift of $\vartheta$. The deformation has a single parameter $\tau$, and a value of $r$ has a meaning only once $\mathrm{A}$ is fixed.

\begin{figure}[t]
\centering
\begin{tikzpicture}[scale=1.18, font=\small, line cap=round, >={Latex[length=5pt,width=4pt]}]
  \newcommand{\rsing}{2.1}
  \draw[black!35] (-3.3,0) -- (0,0) (0,-2.9) -- (0,2.9);
  \draw[black!50, densely dashed] (0,0) circle[radius=\rsing];
  \draw[thick,->] (0,0) -- (3.85,0) node[right] {$\mathbb{R}_+$};
  \draw[black!60] (0.55,0) arc[start angle=0, end angle=60, radius=0.55];
  \node[text=black!75, font=\footnotesize] at (31:0.85) {$\frac{\pi}{3}$};
  \draw[pathA, very thick, ->] (300:\rsing) arc[start angle=300, end angle=353, radius=\rsing];
  \draw[pathB, very thick, densely dashed, ->] (60:\rsing) arc[start angle=60, end angle=7, radius=\rsing];
  \node[anchor=west, text=pathA!80!black] at (2.0,-1.12) {$\Im\,\vartheta=+\vartheta_c$};
  \node[anchor=west, text=pathB!80!black] at (2.0,1.12) {$\Im\,\vartheta=-\vartheta_c$};
  \draw[black!70,->] (188:2.38) arc[start angle=188, end angle=215, radius=2.38];
  \node[text=black!70, font=\footnotesize] at (-3.1,-0.98) {angle $\frac{2}{5}\,\Im\,\vartheta$};
  \node[text=black!75, font=\footnotesize] at (-2.42,1.93) {$|x|=\xi\,e^{2\,\Re\,\vartheta/5}$};
  \foreach \ang in {60,180,300}{
    \draw[very thick] (\ang:\rsing) ++(-0.09,-0.09) -- ++(0.18,0.18);
    \draw[very thick] (\ang:\rsing) ++(-0.09,0.09) -- ++(0.18,-0.18);
  }
  \node[anchor=south, inner sep=5pt] at (60:\rsing) {$x_*^{(0)}$};
  \node[anchor=south east, inner sep=3pt] at (180:\rsing) {$x_*^{(1)}$};
  \node[anchor=north, inner sep=5pt] at (300:\rsing) {$x_*^{(2)}$};
  \draw[thick, fill=white] (\rsing,0) circle[radius=0.076];
  \fill (0,0) circle[radius=0.053];
  \node[anchor=north east, inner sep=2.5pt] at (0,0) {$0$};
\end{tikzpicture}
\caption{The plane of $x$ (at fixed $\vartheta$). The crosses are the singular points~\eqref{eq:singular_points} at real $\vartheta$. An imaginary part of $\vartheta$ rotates all three by the angle $(2/5)\,\Im\,\vartheta$. The solid arc shows the motion of $x_*^{(2)}$ that brings it to the positive real axis at $\Im\,\vartheta=\vartheta_c$, and the dashed arc the motion of $x_*^{(0)}$ that brings it there at $\Im\,\vartheta=-\vartheta_c$, with $\vartheta_c=5\pi/6$.}
\label{fig:rotation}
\end{figure}
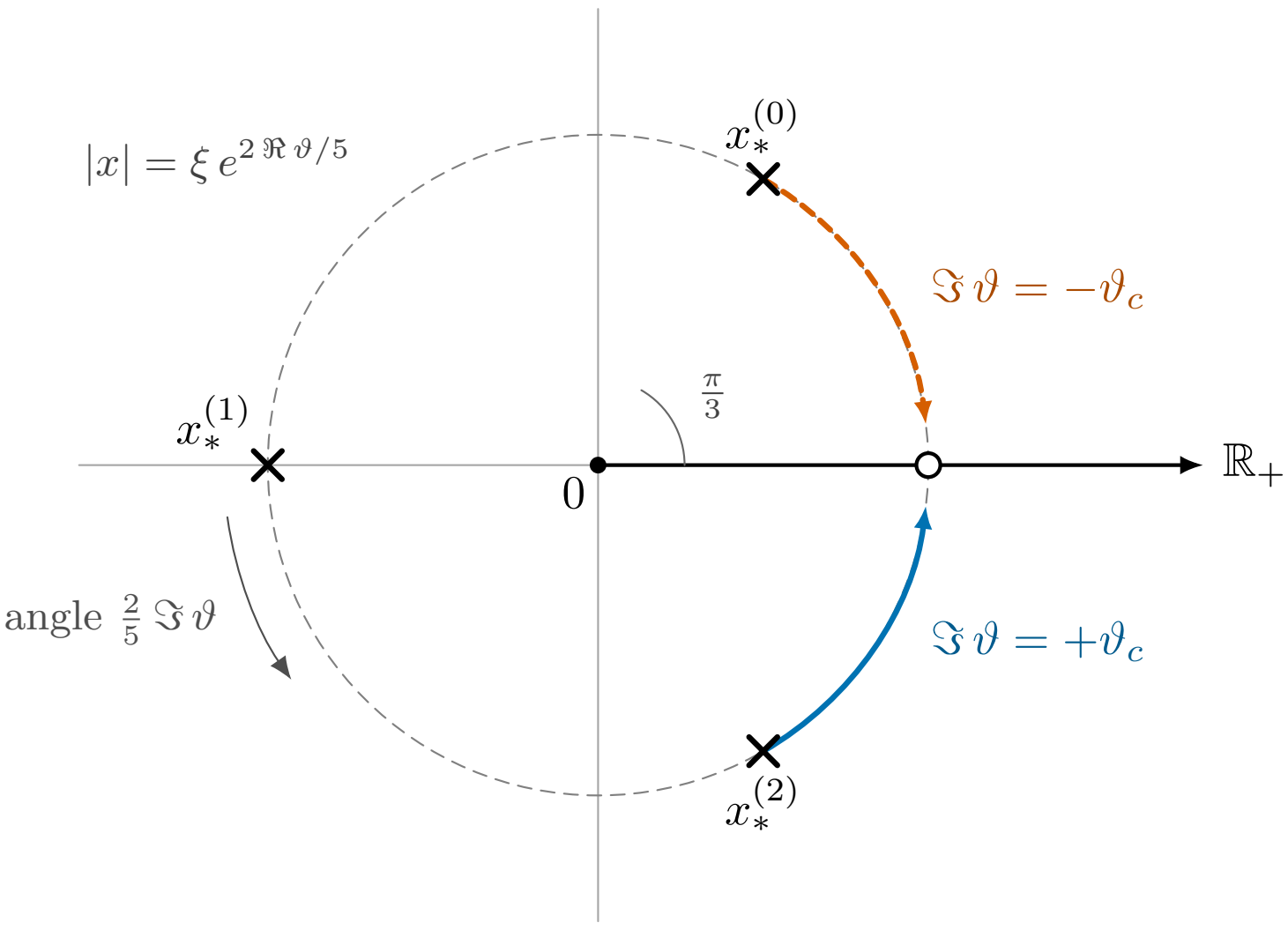

\subsection{The singular points}

The potential $\mathrm{U}$ is singular where $\zeta=1$, that is, at the three points
\begin{equation}\label{eq:singular_points}
x_*^{\left(k\right)} = \xi\, e^{2\vartheta/5} e^{\imath\pi\left(2k+1\right)/3}\,, \qquad \xi = \left(\frac{4}{3|\mathrm{A}|s^3}\right)^{1/3}\,, \qquad k=0,1,2\,,
\end{equation}
which satisfy $(x_*^{(k)})^3 = \mathrm{E}/\tau$. For real $\vartheta$ they lie at $\arg x = \pi/3, \pi, 5\pi/3$, all at the same distance from the origin (Figure~\ref{fig:rotation}). This distance grows as $e^{2\,\Re\,\vartheta/5}$, so that the singular points collapse onto the origin as $\Re\,\vartheta \to -\infty$ and move to infinity as $\Re\,\vartheta \to +\infty$. An imaginary part of $\vartheta$ rotates them by the angle $(2/5)\,\Im\,\vartheta$.

The choice $\mathrm{A}<0$ ensures that none of them lies on the positive real $x$-axis for real $\vartheta$. The subdominant solution can then be continued to the origin along $\mathbb{R}_+$ (Section~\ref{sec:functional}).

\paragraph{Branch line.}
A singular point first reaches the positive real $x$-axis at $|\Im\,\vartheta|=\vartheta_c$, with
\begin{equation}\label{eq:theta_c}
\vartheta_c = \frac{\pi}{\kappa} = \frac{5\pi}{6}\,.
\end{equation}
On the line $\Im\,\vartheta = \vartheta_c$ the energy $\mathrm{E}=s^3 e^{\kappa\vartheta}$ is real and negative, and the shift $\vartheta\to\vartheta+2\imath\vartheta_c$ takes $\mathrm{E}$ once around the origin.

We now consider this shift, $\vartheta\to\vartheta+2\imath\vartheta_c=\vartheta+5\pi\imath/3$, at fixed $x$. Since $2\kappa\vartheta_c=2\pi$, it multiplies each quantity by the following factor.
\begin{center}
\renewcommand{\arraystretch}{1.4}
\begin{tabular}{c|cccccc}
 & $\mathrm{d}^2/\mathrm{d}x^2,\ x^3$ & $\mathrm{E}$ & $\tilde{\mathrm{E}}$ & $\zeta$ & $\mathrm{U}$ & $x_*^{(k)}$ \\
\hline
\textit{factor} & $1$ & $e^{2\pi\imath}=1$ & $e^{-2\pi\imath}=1$ & $1$ & $1$ & $e^{2\pi\imath/3}$
\end{tabular}
\end{center}
\pagebreak
The equation is therefore invariant, while the singular points are permuted cyclically. For real $\vartheta$ their arguments change as follows.
\begin{center}
\renewcommand{\arraystretch}{1.4}
\begin{tabular}{c|ccc}
 & $x_*^{(0)}$ & $x_*^{(1)}$ & $x_*^{(2)}$ \\
\hline
$\arg x_*$ \textit{at} $\vartheta$ & $\pi/3$ & $\pi$ & $5\pi/3$ \\
$\arg x_*$ \textit{at} $\vartheta+2\imath\vartheta_c$ & $\pi$ & $5\pi/3$ & $7\pi/3\equiv\pi/3$
\end{tabular}
\end{center}

\section{WKB periods}\label{sec:energy}

The subdominant solution of the undeformed equation, the one that decays along the positive real $x$-axis, and its two images under the rotations $x\to q^{\pm1}x$ are three solutions of the same second-order equation. They therefore satisfy a linear relation, whose coefficient $\mathrm{T}(\mathrm{E})$ is called the Stokes multiplier. Without the deformation, $\log\mathrm{T}$ has an expansion at large energy whose leading term is proportional to $\mathrm{E}^{5/6}$. The coefficient of the next term, proportional to $\mathrm{E}^{-5/6}$, gives the energy of a state of the conformal field theory on a cylinder~\cite{Dorey:1998pt,Bazhanov:1994ft}, and hence its effective central charge.

The coefficients of this expansion can be computed without solving the equation. One writes $\psi$ as an exponential, expands the exponent at large $\mathrm{E}$, and integrates each term along a closed contour in the complex $x$-plane. We call these integrals periods. In this section we compute the first two periods beyond the leading one for the deformed equation. The first one now depends on the scale $r$. We normalise it as in the undeformed case and take it as the definition of the effective central charge $c_{\textit{eff}}(r)$.

The four results below concern the periods alone, and their proofs are in Appendix~\ref{app:periods}. That the periods also give the expansion of $\mathrm{T}$ in the presence of the deformation is a separate statement, which is in Section~\ref{sec:asymptotics} and is derived in Appendix~\ref{app:asymptotics}.

\subsection{The WKB expansion}

We use the scaled variable $\hat{x}=x\mathrm{E}^{-1/3}$ and the expansion parameter $\upepsilon=\mathrm{E}^{-5/6}$. The equation~\eqref{eq:schrodinger} becomes
\begin{equation}\label{eq:wkb_eq}
\begin{gathered}
\left(-\upepsilon^2 \frac{\mathrm d^2}{\mathrm d\hat{x}^2} + \hat{x}^3 - 1 + \upepsilon^2 \Delta \mathrm{W}\left(\hat{x}\right)\right)\,\psi = 0\,, \\
\Delta \mathrm{W}\left(\hat{x}\right) = \hat{x}^{-2} g\left(\tau\hat{x}^3\right)\,, \qquad g\left(\zeta\right) = 2 - \frac{2}{\left(1-\zeta\right)^2}\,.
\end{gathered}
\end{equation}
The whole deformation is in $\Delta\mathrm{W}$, a correction of order $\upepsilon^2$ to the cubic potential. Since $\tau$ does not depend on $\mathrm{E}$, its shape is the same at every energy, and the singular points sit at the fixed positions $\hat{x}^3 = 1/\tau$. Equations with a polynomial potential and a correction of order $\upepsilon^2$ with regular singularities are considered in exact WKB analysis~\cite{Ito:2018eon,Ito:2019jio}. The double pole of the identity in the generalised Gibbs ensemble of the Lee--Yang model enters at the same order, but its position in the scaled variable moves with the energy~\cite[Section~7]{Ashok:2026}.

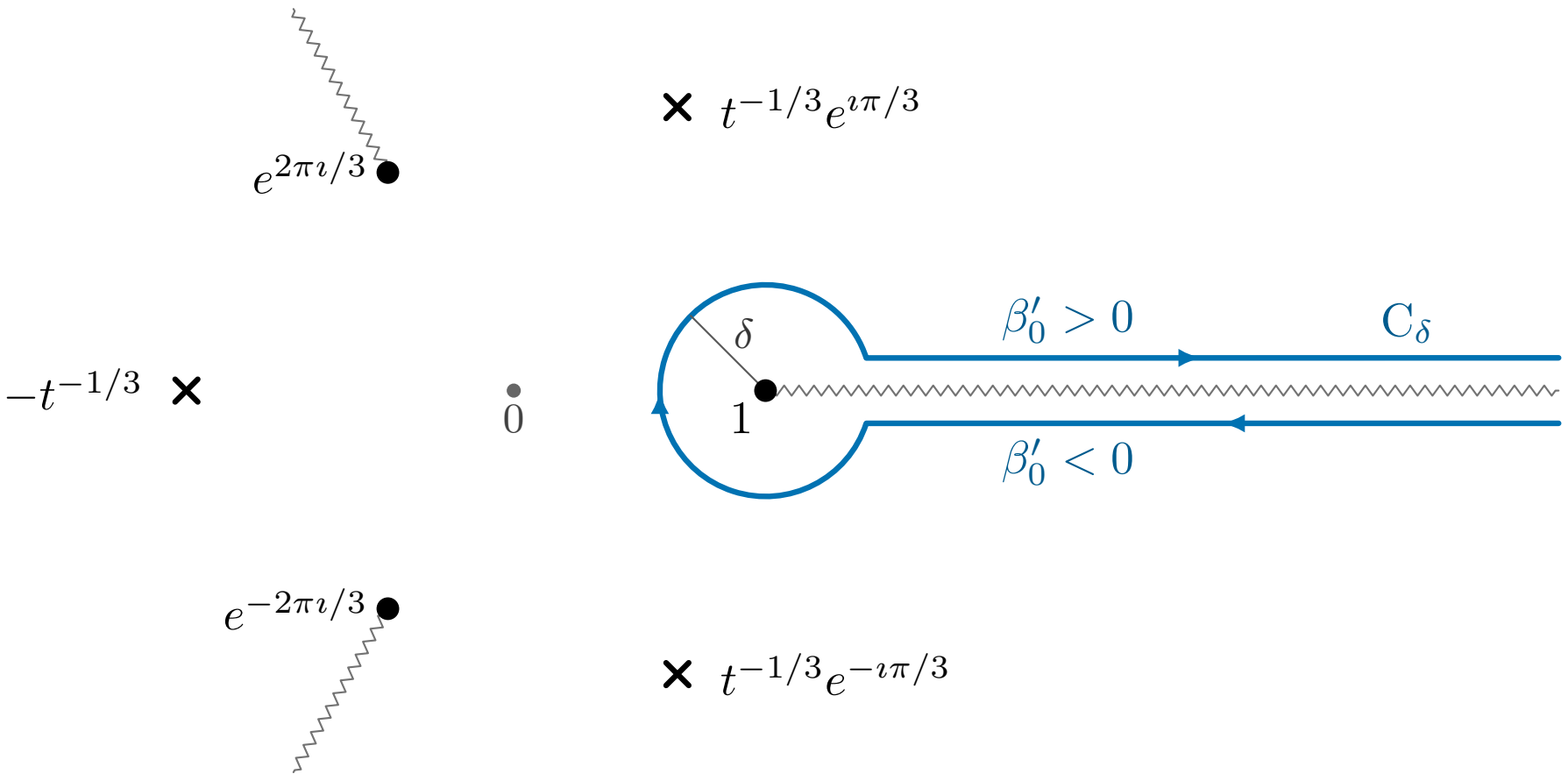
\begin{figure}[t]
\centering
\begin{tikzpicture}[x=1.9cm, y=1.9cm, font=\small, line cap=round, line join=round, >={Latex[length=5pt,width=4pt]}]
  \newcommand{\rsing}{1.3}
  \draw[black!55, decorate, decoration={zigzag, segment length=3.2pt, amplitude=1.1pt}] (1,0) -- (4.15,0);
  \foreach \ang in {120,240}
    \draw[black!55, decorate, decoration={zigzag, segment length=3.2pt, amplitude=1.1pt}] (\ang:1) -- (\ang:1.75);
  \draw[pathA, very thick, marrow=0.17, marrow=0.5, marrow=0.82]
    (4.15,-0.13) -- (1.4,-0.13) arc[start angle=-18, end angle=-342, radius=0.42] -- (4.15,0.13);
  \draw[black!65] (1,0) -- node[anchor=south west, inner sep=1pt, text=black!80, font=\footnotesize] {$\delta$} ++(135:0.42);
  \foreach \ang in {60,180,300}{
    \draw[very thick] (\ang:\rsing) ++(-0.045,-0.045) -- ++(0.09,0.09);
    \draw[very thick] (\ang:\rsing) ++(-0.045,0.045) -- ++(0.09,-0.09);
  }
  \foreach \ang in {0,120,240} \fill (\ang:1) circle[radius=0.045];
  \fill[black!60] (0,0) circle[radius=0.028];
  \node[anchor=north, inner sep=3pt, text=black!75, font=\footnotesize] at (0,0) {$0$};
  \node[anchor=north east, inner sep=2.5pt] at (1,0) {$1$};
  \node[anchor=east, inner sep=4pt] at (120:1) {$e^{2\pi\imath/3}$};
  \node[anchor=east, inner sep=4pt] at (240:1) {$e^{-2\pi\imath/3}$};
  \node[anchor=west, inner sep=9pt] at (60:\rsing) {$t^{-1/3}e^{\imath\pi/3}$};
  \node[anchor=east, inner sep=9pt] at (180:\rsing) {$-t^{-1/3}$};
  \node[anchor=west, inner sep=9pt] at (300:\rsing) {$t^{-1/3}e^{-\imath\pi/3}$};
  \node[anchor=south, inner sep=3pt, text=pathA!80!black] at (2.2,0.13) {$\beta_0'>0$};
  \node[anchor=north, inner sep=3pt, text=pathA!80!black] at (2.2,-0.13) {$\beta_0'<0$};
  \node[anchor=south, inner sep=3pt, text=pathA!80!black] at (3.55,0.13) {$\mathrm{C}_\delta$};
\end{tikzpicture}
\caption{The plane of $\hat x$ and the contour of the periods~\eqref{eq:periods}. The dots are the turning points, the crosses are the singular points of $\Delta\mathrm{W}$, and the zigzag lines are the cuts. The sign of $\beta_0'$ on the two sides of the cut along $[1,\infty)$ is indicated.}
\label{fig:keyhole}
\end{figure}

We write $\psi = \exp\sum_n \upepsilon^{n-1} \intop\beta_n'\,\mathrm d\hat x$. The first differentials follow from $\beta_0'^2 = \hat{x}^3 - 1$, $\beta_1' = -\beta_0''/(2\beta_0')$ and $\beta_2' = (\Delta \mathrm{W} - \beta_1'' - \beta_1'^2)/(2\beta_0')$. Their periods are
\begin{equation}\label{eq:periods}
\Pi_n = \int_{\mathrm{WKB}}\beta_n'\,\mathrm d\hat x\,,\qquad n\ge2\,,
\end{equation}
where $\int_{\mathrm{WKB}}$ is the integral along a contour that encircles the branch cut $[1,\infty)$ of $\beta_0'$ and runs outwards on the side of the cut where $\beta_0'>0$ (Figure~\ref{fig:keyhole}). For $n=2,4$ the differential changes sign between the two sides of the cut. The period is therefore twice the integral from $1$ to infinity on the side where $\beta_0'>0$, with the Hadamard finite part taken at the turning point when necessary.

\subsection{The first period}\label{sec:first_period}

The normalisation is fixed by the undeformed equation. With a centrifugal term $\Delta \mathrm{W} = l(l+1)\hat{x}^{-2}$, the integral
\begin{equation}\label{eq:beta_norm}
\frac{3\mathrm{B}}{\pi}\int_1^\infty \frac{\mathrm{d}\hat{x}}{\hat{x}^{2}\sqrt{\hat{x}^3-1}} = \frac{\mathrm{B}}{\pi}\,\textbf{B}\left(5/6,1/2\right) = \frac{12}{5}
\end{equation}
shows that $-(3\mathrm{B}/\pi)\,\Pi_2=2/5-(12/5)\,l(l+1)$, which is $\mathfrak c(p)$ of~\eqref{eq:h_ceff}~\cite{Dorey:1998pt,Bazhanov:1994ft}. By~\eqref{eq:B_const} the product in~\eqref{eq:beta_norm} is $2\,\Gamma(5/6)/\Gamma(11/6)$. The constant $2/5$ is the contribution of the terms of $\beta_2'$ that do not contain $\Delta\mathrm{W}$, and we compute it at the beginning of Appendix~\ref{app:periods}. The higher periods give the eigenvalues of the local integrals of motion on the same highest-weight state~\cite{Bazhanov:1998wj}, a relation that has been extended to equations of higher order~\cite{Ito:2024wsym,Ide:2026} and to coset models~\cite{Ito:2026}.

For the deformed equation we define, with the same normalisation,
\begin{equation}\label{eq:ceff_wkb}
c_{\textit{eff}}\left(r\right) = -\frac{3\mathrm{B}}{\pi}\,\Pi_2 = \frac{2}{5} - \frac{3\mathrm{B}}{\pi}\int_1^\infty \frac{\Delta \mathrm{W}\left(\hat{x}\right)\,\mathrm{d}\hat{x}}{\sqrt{\hat{x}^3-1}}\,.
\end{equation}
The integral converges, because the double pole at $\hat{x}^3=1/\tau$ lies on the negative real axis of the $\hat{x}^3$-plane. For $\tau\in(0,1]$ it would lie on the path of integration $[1,\infty)$.

\paragraph{Monotonicity.}
The bounds on $c_{\textit{eff}}$ and its monotonicity follow from~\eqref{eq:ceff_wkb} alone. For $\hat x>0$ and $t=-\tau>0$ one has
\begin{equation}\label{eq:DW_bounds}
\begin{gathered}
\Delta\mathrm{W}\left(\hat x\right)=\frac{2}{\hat x^2}\left[1-\frac{1}{\left(1+t\hat x^3\right)^2}\right]\,,\\
0<\Delta\mathrm{W}\left(\hat x\right)<\frac{2}{\hat x^2}\,,\qquad
\frac{\partial\Delta\mathrm{W}}{\partial t}\left(\hat x\right)=\frac{4\,\hat x}{\left(1+t\hat x^3\right)^3}>0\,.
\end{gathered}
\end{equation}
By~\eqref{eq:beta_norm} the last term of~\eqref{eq:ceff_wkb} lies between $-24/5$ and $0$. For $t\ge t_0>0$ the derivative $\partial_t\Delta\mathrm{W}$ is bounded by $4\,\hat x\,(1+t_0\hat x^3)^{-3}$, so we may differentiate under the integral sign. Since $\partial_t\Delta\mathrm{W}>0$ and the integral in~\eqref{eq:ceff_wkb} carries a negative prefactor, $\mathrm{d}c_{\textit{eff}}/\mathrm{d}t<0$. At fixed $\mathrm{A}$ the parameter $t\propto r^{12/5}$ grows with $r$. Hence for every $r>0$
\begin{equation}\label{eq:monotone}
 -\frac{22}{5}<c_{\textit{eff}}\left(r\right)<\frac{2}{5}\,,\qquad
 \frac{\mathrm{d}c_{\textit{eff}}}{\mathrm{d}r}<0\,.
\end{equation}
For each $t>0$ there is a unique centrifugal term with the same first period. Its coefficient is $l(l+1)=(5/12)\,(2/5-c_{\textit{eff}})$ and lies strictly between $0$ and $2$. Of the two roots $l$ and $-l-1$ we choose the one with $0<l<1$.

\paragraph{The two parts.}
We write $c_{\textit{eff}} = c_{\textit{reg}} + c_{\textit{sing}}$. The regular part $c_{\textit{reg}}(r)$ is what an expansion in powers of the coupling can see. Near $\tau=0$ we expand $\Delta\mathrm{W}$ in powers of $\tau$ and integrate term by term. Each integral diverges at infinity, and we take its finite part, which is the analytic continuation in the power of $\hat x$. The sum defines $c_{\textit{reg}}$ near $\tau=0$, and Result~\ref{res:sing} continues it to every value of the coupling. The singular part $c_{\textit{sing}}(r)$ is what this procedure misses. The expansion of $\Delta\mathrm{W}$ converges only for $|\tau|\hat x^3<1$, because of the double pole at $\hat x^3=1/\tau$, and $c_{\textit{sing}}$ turns out to be the contribution of this pole.

The splitting has an intrinsic meaning. Only the sum $c_{\textit{eff}}$ enters the expansion of the Stokes multiplier, while $c_{\textit{reg}}$ appears by itself in the expansion of the spectral determinants (Section~\ref{sec:asymptotics}). The first two results give the two parts in closed form.

\begin{result}[Closed form, proof in Appendix~\ref{app:res1}]\label{res:closed}
Let $\mathrm{F}(\tau) = {}_2\mathrm{F}_1\left(-1/3,1;1/6;\tau\right)$. For $|\tau|<1$ the regular part is
\begin{equation}\label{eq:creg_closed}
c_{\textit{reg}}\left(r\right) = -\frac{22}{5} + \frac{24}{5}\,\frac{\mathrm d}{\mathrm d\tau}\left[\tau \mathrm{F}\left(\tau\right)\right] = \frac{2}{5} - \frac{96}{5}\tau + \mathcal{O}\left(\tau^2\right)\,.
\end{equation}
\end{result}

Near $\tau=0$ the regular part is thus a convergent power series in $\tau\propto r^{12/5}$ with explicit coefficients. It contains no term proportional to $r^2$. A term of this kind comes from the singular points.

\begin{result}[Regular part and singular term, proof in Appendix~\ref{app:res2}]\label{res:sing}
The regular part is
\begin{equation}\label{eq:creg_int}
c_{\textit{reg}}\left(r\right) = \frac{2}{5} + \frac{3\sqrt{3}\,\mathrm{B}}{\pi}\int_0^1 \frac{\Delta \mathrm{W}\left(\hat{x}\right)\,\mathrm{d}\hat{x}}{\sqrt{1-\hat{x}^3}}\,,
\end{equation}
which is analytic in $\tau\in\mathbb{C}\setminus[1,\infty)$ and continues~\eqref{eq:creg_closed}. Moreover
\begin{equation}\label{eq:csing}
c_{\textit{sing}}\left(r\right) = c_{\textit{eff}}\left(r\right) - c_{\textit{reg}}\left(r\right) = -\frac{2\mathrm{B}}{3}\,\frac{\left(-\tau\right)^{5/6}\left(11-8\tau\right)}{\left(1-\tau\right)^{3/2}}\,,
\end{equation}
where $2\mathrm{B}/3=8\pi/(5\,\text{$\bf{B}$}(5/6,1/2))$ by~\eqref{eq:beta_norm}. This is $r^2$ times a power series in $r^{12/5}$, and it is the contribution of the double pole of $\Delta \mathrm{W}$ at $\hat{x}^3=1/\tau$.
\end{result}

Together, Results~\ref{res:closed} and~\ref{res:sing} give $c_{\textit{eff}}$ exactly for every $r$. Because of the factor $(-\tau)^{5/6}$ the singular term is not analytic at $\tau=0$, and $c_{\textit{eff}}$ has no expansion in integer powers of the coupling. At large $r$ a single expansion in powers of $\tau^{-1}$ is enough.

\begin{result}[Large-$r$ expansion, proof in Appendix~\ref{app:res3}]\label{res:ir}
For $\tau<-1$,
\begin{equation}\label{eq:ceff_ir}
c_{\textit{eff}}\left(r\right) = -\frac{22}{5} + \frac{24}{5}\sum_{k\ge 2}\left(k-1\right)\frac{\left(5/6\right)_k}{\left(4/3\right)_k}\tau^{-k} = -\frac{22}{5} + \frac{33}{14}\,\tau^{-2} + \mathcal{O}\left(\tau^{-3}\right)\,.
\end{equation}
Hence $c_{\textit{eff}}\to-22/5$ as $r\to\infty$, and the expansion has no term $\tau^{-1}$.
\end{result}

At $r=0$ one has $c_{\textit{reg}}=2/5$ and $c_{\textit{sing}}=0$. The function $c_{\textit{eff}}$ therefore decreases from $2/5$ at $r=0$ to $-22/5$ at $r=\infty$, the values of $c-24h$ for the two Lee--Yang primaries, and it approaches the second value with a correction of order $r^{-24/5}$.

\subsection{The second period}

The period $\Pi_3$ vanishes, because $\beta_3'$ is the derivative of a rational function that vanishes at infinity (Appendix~\ref{app:res4}).

\begin{result}[Second period, proof in Appendix~\ref{app:res4}]\label{res:pi4}
The second period is
\begin{equation}\label{eq:pi4}
\Pi_4 = \frac{385\pi}{96}\,\frac{\left(-\tau\right)^{5/2}}{\left(1-\tau\right)^{9/2}} > 0\,,
\end{equation}
while a centrifugal term $\Delta \mathrm{W} = l(l+1)\hat{x}^{-2}$ gives
\begin{equation}\label{eq:pi4_cent}
\Pi_4 = \frac{\pi}{8}\,\left(l-1\right)\,l\,\left(l+1\right)\left(l+2\right) = \frac{25\pi}{2}\,h\left(h+1/5\right)\,,
\end{equation}
with $h=h(p)$ as in~\eqref{eq:h_ceff}.
\end{result}

The second period is positive at every scale and vanishes at both ends of the interpolation. Like $c_{\textit{sing}}$, it comes entirely from the double pole of $\Delta \mathrm{W}$. Each coefficient in the formal $\tau$-expansion of its integrand has zero finite-part integral (also at infinity when needed), and $\Pi_4$ is $r^6$ times a power series in $\tau$.

This period distinguishes the deformation from a scale-dependent angular momentum. For the centrifugal term with the same first period we have $0<l(l+1)<2$, so by~\eqref{eq:pi4_cent} its second period is negative. No centrifugal term gives both periods.

\section{Spectral determinants and functional relations}\label{sec:functional}

The spectral determinants are the Wronskians between the solution that decays at infinity and the solutions fixed at the origin. In this section we define them for the deformed equation, where they depend on the path from infinity to the origin, and we derive the $\mathrm{TQ}$ relation in full. We then state the fusion relations of the Stokes multiplier, which are proved in Appendix~\ref{app:res5}, and the expansion of the spectral determinants at large energy, which is derived in Appendix~\ref{app:asymptotics}.

\subsection{Solutions and spectral determinants}\label{sec:determinants}

Let $\mathrm{S}_0 = \{\lvert\arg x\rvert < \pi/5\}$. The equation~\eqref{eq:schrodinger} has a solution $\chi(x|\vartheta)$ that decays in $\mathrm{S}_0$, normalised by~\cite{Dorey:1999uk,Sibuya:1975}
\begin{equation}\label{eq:chi_norm}
\log\chi\left(x|\vartheta\right) = -\frac{2}{5}x^{5/2} - \frac{3}{4}\log x - \frac{\mathrm{E}}{\sqrt{x}} + \mathcal{O}\left(x^{-5/2}\right)\,, \qquad |x|\to\infty\,.
\end{equation}
The potential $\mathrm{U}\simeq2/x^2$ contributes only at order $x^{-5/2}$, so that the deformation does not affect the normalisation.\footnote{The solution that decays has $\chi'/\chi\simeq-x^{3/2}$. We compare the powers $x^{1/2}$ and $x^0$ in the Riccati equation $(\chi'/\chi)'+(\chi'/\chi)^2=x^3+\mathrm{U}-\mathrm{E}$ and find the next two terms, $-3/(4x)$ and $\mathrm{E}/(2x^{3/2})$. The integral of the three terms is~\eqref{eq:chi_norm}, where the constant of integration is set to zero.}

\paragraph{Solutions at the origin.}
The origin is a regular point of the equation, and a solution is fixed by its value and its derivative there. We define two solutions $\psi_\pm$ by
\begin{equation}\label{eq:psi_pm}
\psi_+\left(0\right)=0\,, \qquad \psi_+'\left(0\right)=1\,, \qquad \psi_-\left(0\right)=1\,, \qquad \psi_-'\left(0\right)=0\,.
\end{equation}
Near the origin the equation reads $\psi''=(-\mathrm{E}-3\mathrm{A}\tilde{\mathrm{E}}x+\mathcal{O}(x^3))\,\psi$. We insert $\psi=\sum_n a_n x^n$ and compare the powers of $x$. The coefficients $a_0$ and $a_1$ are given by~\eqref{eq:psi_pm}, and each power fixes one more coefficient.
\begin{center}
\renewcommand{\arraystretch}{1.3}
\begin{tabular}{c|c|cc}
\textit{power} & \textit{equation} & $\psi_-$ & $\psi_+$ \\
\hline
 & & $a_0=1,\ a_1=0$ & $a_0=0,\ a_1=1$ \\
$x^0$ & $2a_2=-\mathrm{E}\,a_0$ & $a_2=-\mathrm{E}/2$ & $a_2=0$ \\
$x^1$ & $6a_3=-\mathrm{E}\,a_1-3\mathrm{A}\tilde{\mathrm{E}}\,a_0$ & $a_3=-\mathrm{A}\tilde{\mathrm{E}}/2$ & $a_3=-\mathrm{E}/6$ \\
$x^2$ & $12a_4=-\mathrm{E}\,a_2-3\mathrm{A}\tilde{\mathrm{E}}\,a_1$ & $a_4=\mathrm{E}^2/24$ & $a_4=-\mathrm{A}\tilde{\mathrm{E}}/4$
\end{tabular}
\end{center}
At every step one only multiplies by $\mathrm{E}$ and $\tilde{\mathrm{E}}$ and divides by a number. All the coefficients are therefore polynomials in $\mathrm{E}$ and $\tilde{\mathrm{E}}$, and hence entire functions of $\vartheta$. The only singular points of the equation at finite $x$ are the three points $x_*^{(k)}$, which lie at the same distance $|x_*|$ from the origin. The Taylor series of $\psi_\pm$ therefore converge in the disc $|x|<|x_*|$, which contains none of them.

By the Symanzik rotation, $\psi_\pm(qx|\vartheta-\imath\nu)$ solve the equation at rapidity $\vartheta$. At the origin the rotation leaves the value of each solution unchanged and multiplies its derivative by $q$. The initial conditions~\eqref{eq:psi_pm} and uniqueness therefore give
\begin{equation}\label{eq:psi_symanzik}
\psi_+\left(qx|\vartheta-\imath\nu\right) = q\,\psi_+\left(x|\vartheta\right)\,, \qquad \psi_-\left(qx|\vartheta-\imath\nu\right) = \psi_-\left(x|\vartheta\right)\,.
\end{equation}

\begin{figure}[t]
\centering
\begin{tikzpicture}[line cap=round, >={Latex[length=5pt,width=4pt]}]
  \newcommand{\Rout}{3.4}
  \newcommand{\rsing}{1.65}
  \fill[black!9] (0,0) -- (-36:\Rout) arc[start angle=-36, end angle=36, radius=\Rout] -- cycle;
  \node at (19:2.6) {$\mathrm{S}_0$};
  \draw[black!50, densely dashed] (-72:\Rout) arc[start angle=-72, end angle=72, radius=\Rout];
  \foreach \ang in {-72,0,72}{
    \draw[thick,->] (\ang:\Rout) -- (\ang:2.3);
    \draw[thick] (\ang:2.3) -- (0,0);
  }
  \node[anchor=west] at (0:{\Rout+0.05}) {$\chi$};
  \node[anchor=south west, inner sep=2pt] at (72:\Rout) {$\chi^\dagger$};
  \node[anchor=north west, inner sep=2pt] at (-72:\Rout) {$\chi^\perp$};
  \foreach \ang in {60,180,300}{
    \draw[very thick] (\ang:\rsing) ++(-0.085,-0.085) -- ++(0.17,0.17);
    \draw[very thick] (\ang:\rsing) ++(-0.085,0.085) -- ++(0.17,-0.17);
  }
  \path (60:\rsing) ++(0.12,0.06) node[anchor=south west, inner sep=1pt] {$x_*^{(0)}$};
  \path (180:\rsing) ++(0,0.14) node[anchor=south, inner sep=1pt] {$x_*^{(1)}$};
  \path (300:\rsing) ++(0.12,-0.06) node[anchor=north west, inner sep=1pt] {$x_*^{(2)}$};
  \draw[->, black!70] (188:\rsing) arc[start angle=188, end angle=214, radius=\rsing];
  \node[anchor=east, inner sep=2pt, text=black!70] at (203:{\rsing+0.1}) {$\Im\,\vartheta$};
  \fill (0,0) circle[radius=1.4pt];
  \node[anchor=north east, inner sep=2.5pt] at (0,0) {$0$};
\end{tikzpicture}
\caption{The plane of $x$ at real $\vartheta$. The crosses are the singular points~\eqref{eq:singular_points}, and the arrow shows the direction in which they move as $\Im\,\vartheta$ grows. The subdominant solution decays in the shaded sector $\mathrm{S}_0$ and is continued from large $|x|$ to the origin along the positive real axis, along the ray $\arg x=2\pi/5$ or along the ray $\arg x=-2\pi/5$, which gives $\chi$, $\chi^\dagger$ and $\chi^\perp$.}
\label{fig:xplane}
\end{figure}
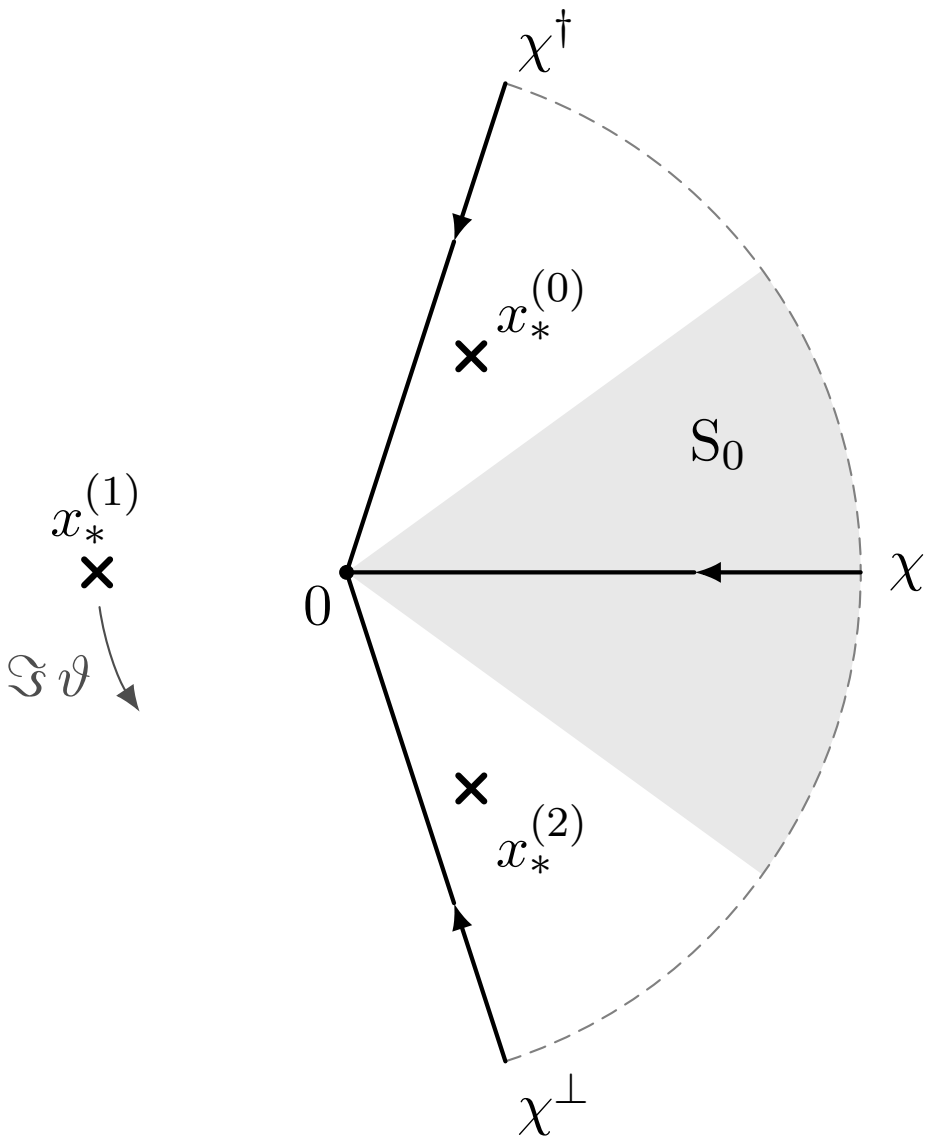

\paragraph{Three paths.}
To form the Wronskian of $\chi$ with $\psi_\pm$ we must continue $\chi$ from infinity to the origin, and the result depends on the path. Two paths give the same result if one can be deformed into the other without crossing any of the three points $x_*^{(k)}$. If a singular point lies between them, the results are in general different, because the solutions are not single-valued around it. For a path that does not turn around the singular points, what matters is therefore only on which side of each of them it passes. We use three inequivalent paths of this kind, which can be taken to be straight rays from infinity to the origin (Figure~\ref{fig:xplane}). With $\mathrm{W}[f,g] = fg' - f'g$, the corresponding spectral determinants are
\begin{equation}\label{eq:Q_defs}
\mathrm{Q}_\pm\left(\vartheta\right) = \mathrm{W}[\chi,\psi_\pm]\,, \qquad \mathrm{Q}_\pm^\dagger\left(\vartheta\right) = \mathrm{W}[\chi^\dagger,\psi_\pm]\,, \qquad \mathrm{Q}_\pm^\perp\left(\vartheta\right) = \mathrm{W}[\chi^\perp,\psi_\pm]\,,
\end{equation}
where $\chi$ is continued along the positive real axis, $\chi^\dagger$ along the ray $\arg x = 2\pi/5$ and $\chi^\perp$ along the ray $\arg x = -2\pi/5$. For real $\vartheta$ none of the three rays meets a singular point. Any other ray that is not separated from the chosen one by a singular point gives the same function.

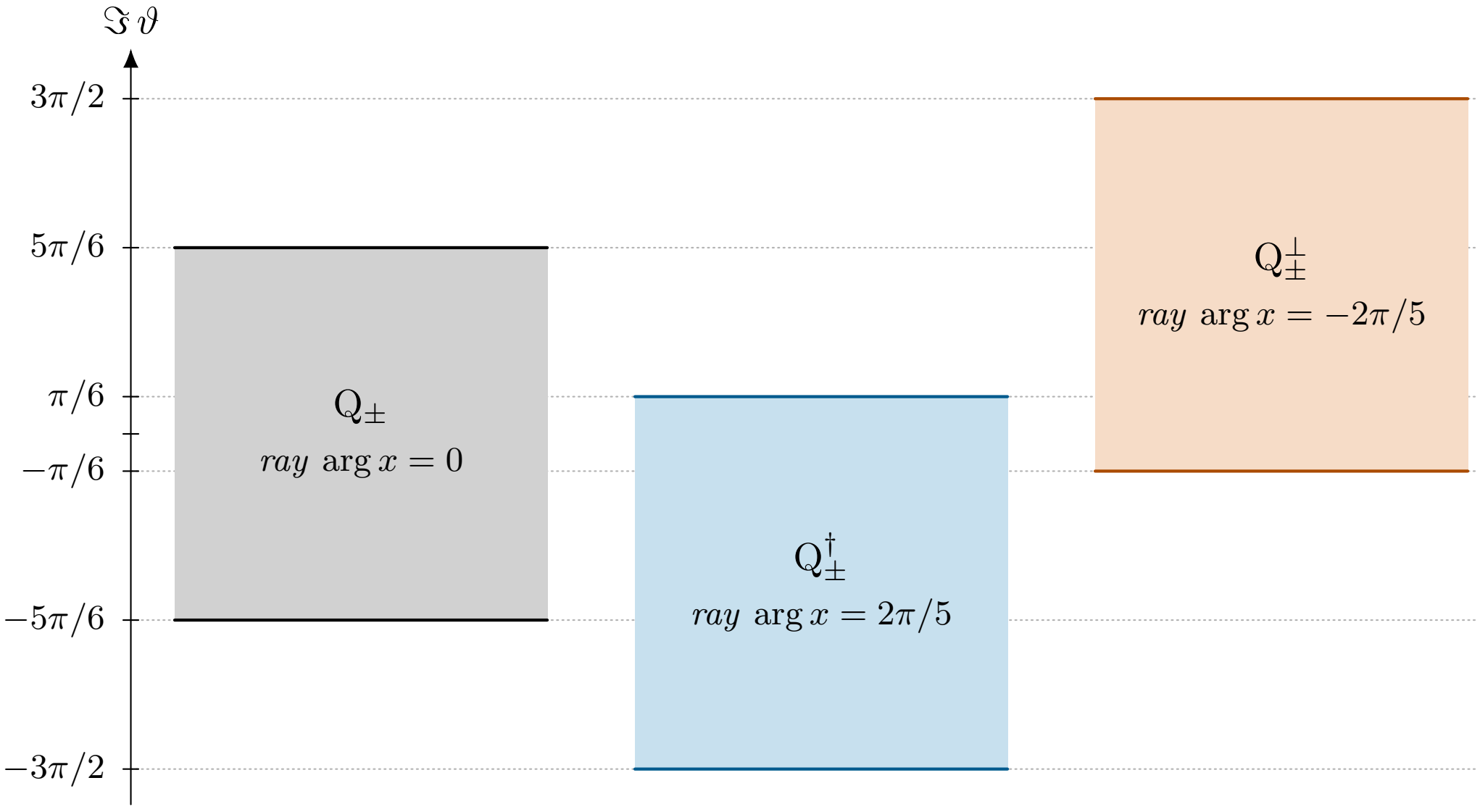
\begin{figure}[t]
\centering
\begin{tikzpicture}[y=0.34cm, font=\small, line cap=round, >={Latex[length=5pt,width=4pt]}]
  \foreach \k/\lab in {9/{3\pi/2}, 5/{5\pi/6}, 1/{\pi/6}, -1/{-\pi/6}, -5/{-5\pi/6}, -9/{-3\pi/2}}{
    \draw[black!30, densely dotted] (0,\k) -- (12.3,\k);
    \draw (-0.07,\k) -- (0.07,\k);
    \node[anchor=east, font=\footnotesize] at (-0.1,\k) {$\lab$};
  }
  \draw (-0.07,0) -- (0.07,0);
  \draw[->] (0,-9.95) -- (0,10.35) node[above] {$\Im\,\vartheta$};
  \fill[black!18] (0.4,-5) rectangle (3.8,5);
  \draw[thick] (0.4,-5) -- (3.8,-5) (0.4,5) -- (3.8,5);
  \node[align=center] at (2.1,0) {$\mathrm{Q}_\pm$\\[1pt] \footnotesize \textit{ray} $\arg x=0$};
  \fill[pathA!22] (4.6,-9) rectangle (8.0,1);
  \draw[thick, pathA!80!black] (4.6,-9) -- (8.0,-9) (4.6,1) -- (8.0,1);
  \node[align=center] at (6.3,-4) {$\mathrm{Q}_\pm^\dagger$\\[1pt] \footnotesize \textit{ray} $\arg x=2\pi/5$};
  \fill[pathB!22] (8.8,-1) rectangle (12.2,9);
  \draw[thick, pathB!80!black] (8.8,-1) -- (12.2,-1) (8.8,9) -- (12.2,9);
  \node[align=center] at (10.5,4) {$\mathrm{Q}_\pm^\perp$\\[1pt] \footnotesize \textit{ray} $\arg x=-2\pi/5$};
\end{tikzpicture}
\caption{The strips of the $\vartheta$-plane on which the three functions~\eqref{eq:Q_defs}, defined by fixed rays, are holomorphic. Each strip has height $2\vartheta_c=5\pi/3$. At an edge of a strip a singular point lies on the ray. By~\eqref{eq:Q_shift} the functions on the three strips are pieces of one entire function.}
\label{fig:strips}
\end{figure}

Each of the three functions is analytic in $\vartheta$ until a singular point crosses the corresponding ray. By~\eqref{eq:singular_points}, $\mathrm{Q}_\pm$ is analytic in $|\Im\,\vartheta|<\vartheta_c$, $\mathrm{Q}_\pm^\dagger$ in $-3\pi/2<\Im\,\vartheta<\pi/6$ and $\mathrm{Q}_\pm^\perp$ in $-\pi/6<\Im\,\vartheta<3\pi/2$ (Figure~\ref{fig:strips}). For instance, $x_*^{(0)}$ has argument $\pi/3+(2/5)\,\Im\,\vartheta$, and it reaches the ray $\arg x=2\pi/5$ at $\Im\,\vartheta=\pi/6$. Each strip has height $2\vartheta_c$, the period of the equation in $\vartheta$. On its edges the function jumps by the monodromy around a singular point, because the ray is kept fixed while the singular point crosses it. This is the only source of multivaluedness in $\mathrm{E}$, since the coefficients of~\eqref{eq:schrodinger} are rational in $\mathrm{E}$.

\paragraph{Entire continuation.}
Instead of keeping the ray fixed, we can move the path together with the singular points when $\vartheta$ leaves the strip, so that it always passes between $x_*^{(2)}$ and $x_*^{(0)}$. Then $\mathrm{Q}_\pm$ continues to an entire function of $\vartheta$, which we denote by the same symbol. The shift $\vartheta\to\vartheta\pm2\imath\vartheta_c$ leaves the equation unchanged and moves the path to the next pair of singular points. The other two functions are therefore translates of this continuation,
\begin{equation}\label{eq:Q_shift}
\mathrm{Q}_\pm^\dagger\left(\vartheta\right) = \mathrm{Q}_\pm\left(\vartheta+2\imath\vartheta_c\right)\,, \qquad \mathrm{Q}_\pm^\perp\left(\vartheta\right) = \mathrm{Q}_\pm\left(\vartheta-2\imath\vartheta_c\right)\,,
\end{equation}
each in its strip.
Complex conjugation reflects the plane across the real axis, and gives
\begin{equation}\label{eq:Q_conj}
\overline{\mathrm{Q}_\pm\left(\bar{\vartheta}\right)} = \mathrm{Q}_\pm\left(\vartheta\right)\,, \qquad \overline{\mathrm{Q}_\pm^\dagger\left(\bar{\vartheta}\right)} = \mathrm{Q}_\pm^\perp\left(\vartheta\right)\,.
\end{equation}

\subsection{The \texorpdfstring{$\mathrm{TQ}$}{TQ} relation}\label{sec:TQ}

The $\mathrm{TQ}$ relation is a linear relation between three solutions that decay in adjacent sectors, projected on the solutions at the origin. We derive it step by step, because the three spectral determinants enter it with different paths. We use that the Wronskian of two solutions of the same equation does not depend on $x$.

\paragraph{Rotated solutions.}
Let $\chi_k(x|\vartheta) = q^{k/2}\chi(q^{-k}x|\vartheta+\imath k\nu)$. By the Symanzik rotation each $\chi_k$ solves the equation at $\vartheta$, and it decays around $\arg x=2\pi k/5$. We need the three solutions
\begin{equation}\label{eq:chi_three}
\chi_{-1}(x|\vartheta)=q^{-1/2}\chi(qx|\vartheta-\imath\nu)\,,\qquad \chi_0=\chi\,,\qquad \chi_1(x|\vartheta)=q^{1/2}\chi(q^{-1}x|\vartheta+\imath\nu)\,.
\end{equation}

\paragraph{Their Wronskians.}
The asymptotics of $\chi_1$ follows from~\eqref{eq:chi_norm} with $x\to q^{-1}x$ and $\mathrm{E}\to q^2\mathrm{E}$. Since $q^{5/2}=-1$ and $q^{5/4}=\imath$, at large $x$ around the positive real axis
\begin{equation}
\chi_0\simeq x^{-3/4}\,e^{-\frac{2}{5}x^{5/2}-\mathrm{E}/\sqrt{x}}\,,\qquad
\chi_1\simeq \imath\,x^{-3/4}\,e^{\frac{2}{5}x^{5/2}+\mathrm{E}/\sqrt{x}}\,.
\end{equation}
The exponentials cancel in the Wronskian. The leading term of each derivative is obtained by multiplying by $\mp x^{3/2}$, and
\begin{equation}\label{eq:W_chi}
\mathrm{W}[\chi_0,\chi_1]=\imath\,x^{-3/2}\left(x^{3/2}+x^{3/2}\right)=2\imath\,.
\end{equation}
The corrections vanish at large $x$, and the result is exact because the Wronskian is constant. For the other pairs we use $\chi_{k+1}(x|\vartheta)=q^{k/2}\chi_1(q^{-k}x|\vartheta+\imath k\nu)$. The two prefactors give $q^{k}$ and the derivative gives $q^{-k}$, so that $\mathrm{W}[\chi_k,\chi_{k+1}]=2\imath$ for every $k$.

\paragraph{The Stokes multiplier.}
The equation is of second order, and $\chi_{-1}$ is a combination of $\chi_0$ and $\chi_1$,
\begin{equation}
\chi_{-1}=a\,\chi_0+b\,\chi_1\,.
\end{equation}
The Wronskian with $\chi_0$ gives $\mathrm{W}[\chi_{-1},\chi_0]=b\,\mathrm{W}[\chi_1,\chi_0]$, that is $2\imath=-2\imath\,b$ and $b=-1$. The Wronskian with $\chi_1$ gives $\mathrm{W}[\chi_{-1},\chi_1]=2\imath\,a$. We call $\mathrm{T}$ the coefficient $a$, and we find~\cite{Suzuki:1999,Dorey:1999uk}
\begin{equation}\label{eq:T_chi}
\mathrm{T}\left(\vartheta\right)\chi_0 = \chi_{-1} + \chi_1\,,\qquad \mathrm{T}(\vartheta)=\frac{1}{2\imath}\,\mathrm{W}[\chi_{-1},\chi_1]\,.
\end{equation}
The coefficient $\mathrm{T}$ is the Stokes multiplier. It is a Wronskian of solutions defined near infinity, and it does not depend on how they are continued to the origin. It is an entire function of $\vartheta$ with period $2\imath\vartheta_c$, real on the real axis.

\paragraph{Projection on $\psi_\pm$.}
The relation~\eqref{eq:T_chi} holds at large $x$ on the positive real axis, and it remains true if all the solutions are continued along this axis to the origin. We take its Wronskian with $\psi_\pm$,
\begin{equation}\label{eq:TQ_W}
\mathrm{T}(\vartheta)\,\mathrm{Q}_\pm(\vartheta)=\mathrm{W}[\chi_{-1},\psi_\pm]+\mathrm{W}[\chi_1,\psi_\pm]\,.
\end{equation}
In the first term we set $y=qx$ and $\vartheta'=\vartheta-\imath\nu$. By~\eqref{eq:chi_three} and~\eqref{eq:psi_symanzik}
\begin{equation}
\chi_{-1}(x|\vartheta)=q^{-1/2}\chi(y|\vartheta')\,,\qquad \psi_+(x|\vartheta)=q^{-1}\psi_+(y|\vartheta')\,,\qquad \psi_-(x|\vartheta)=\psi_-(y|\vartheta')\,,
\end{equation}
and $\mathrm{d}/\mathrm{d}x=q\,\mathrm{d}/\mathrm{d}y$. When $x$ moves along the positive real axis, $y$ moves along the ray $\arg y=2\pi/5$, which is the one that defines $\mathrm{Q}_\pm^\dagger$. Hence
\begin{equation}
\begin{aligned}
\mathrm{W}[\chi_{-1},\psi_+]&=q^{-1/2}\,q^{-1}\,q\;\mathrm{Q}_+^\dagger(\vartheta-\imath\nu)=q^{-1/2}\,\mathrm{Q}_+^\dagger(\vartheta-\imath\nu)\,,\\
\mathrm{W}[\chi_{-1},\psi_-]&=q^{-1/2}\,q\;\mathrm{Q}_-^\dagger(\vartheta-\imath\nu)=q^{1/2}\,\mathrm{Q}_-^\dagger(\vartheta-\imath\nu)\,.
\end{aligned}
\end{equation}
In the second term we set $y=q^{-1}x$ and $\vartheta''=\vartheta+\imath\nu$. Now $\chi_1(x|\vartheta)=q^{1/2}\chi(y|\vartheta'')$, $\psi_+(x|\vartheta)=q\,\psi_+(y|\vartheta'')$, $\psi_-(x|\vartheta)=\psi_-(y|\vartheta'')$ and $\mathrm{d}/\mathrm{d}x=q^{-1}\,\mathrm{d}/\mathrm{d}y$, while $y$ moves along the ray $\arg y=-2\pi/5$, which defines $\mathrm{Q}_\pm^\perp$. Hence
\begin{equation}
\begin{aligned}
\mathrm{W}[\chi_1,\psi_+]&=q^{1/2}\,q\,q^{-1}\;\mathrm{Q}_+^\perp(\vartheta+\imath\nu)=q^{1/2}\,\mathrm{Q}_+^\perp(\vartheta+\imath\nu)\,,\\
\mathrm{W}[\chi_1,\psi_-]&=q^{1/2}\,q^{-1}\;\mathrm{Q}_-^\perp(\vartheta+\imath\nu)=q^{-1/2}\,\mathrm{Q}_-^\perp(\vartheta+\imath\nu)\,.
\end{aligned}
\end{equation}
Inserting these expressions in~\eqref{eq:TQ_W} we obtain
\begin{equation}\label{eq:TQ}
\begin{aligned}
\mathrm{T}\left(\vartheta\right)\mathrm{Q}_+\left(\vartheta\right) &= q^{-1/2}\mathrm{Q}_+^\dagger\left(\vartheta-\imath\nu\right) + q^{1/2}\mathrm{Q}_+^\perp\left(\vartheta+\imath\nu\right)\,, \\
\mathrm{T}\left(\vartheta\right)\mathrm{Q}_-\left(\vartheta\right) &= q^{1/2}\mathrm{Q}_-^\dagger\left(\vartheta-\imath\nu\right) + q^{-1/2}\mathrm{Q}_-^\perp\left(\vartheta+\imath\nu\right)\,.
\end{aligned}
\end{equation}

\paragraph{The closed form.}
This is the usual $\mathrm{TQ}$ relation~\cite{Dorey:1999uk,Bazhanov:1996dr}, with one difference. The two shifted spectral determinants are continued along different paths, one above $x_*^{(0)}$ and one below $x_*^{(2)}$, and the path of the unshifted one passes between these two points. This is the only place where the singular points enter. By~\eqref{eq:Q_shift} and $2\vartheta_c-\nu=\pi$ the three functions are translates of one entire function, and the relation closes on it,
\begin{equation}\label{eq:TQ_closed}
\mathrm{T}\left(\vartheta\right)\mathrm{Q}_\pm\left(\vartheta\right) = q^{\mp1/2}\,\mathrm{Q}_\pm\left(\vartheta+\imath\pi\right) + q^{\pm1/2}\,\mathrm{Q}_\pm\left(\vartheta-\imath\pi\right)\,.
\end{equation}
For the cubic oscillator the period $2\imath\vartheta_c$ of $\mathrm{Q}_\pm$ identifies the shifts $\pm\imath\pi$ with $\mp\imath\nu$. In the deformed problem neither determinant is periodic (Appendix~\ref{app:res5}), so the usual derivation of a closed nonlinear integral equation~\cite{Dorey:1998pt,Bazhanov:1996dr,Destri:1992qk} breaks down.

\paragraph{The quantum Wronskian.}
The same substitutions give a relation that does not contain $\mathrm{T}$. By~\eqref{eq:psi_pm} and~\eqref{eq:Q_defs} one has $\chi=\mathrm{Q}_+\,\psi_--\mathrm{Q}_-\,\psi_+$, and with~\eqref{eq:chi_three} and~\eqref{eq:psi_symanzik}
\begin{equation}
\chi_{-1}=q^{-1/2}\,\mathrm{Q}_+^\dagger\left(\vartheta-\imath\nu\right)\psi_--q^{1/2}\,\mathrm{Q}_-^\dagger\left(\vartheta-\imath\nu\right)\psi_+\,.
\end{equation}
Since $\mathrm{W}[\psi_-,\psi_+]=1$, the condition $\mathrm{W}[\chi_{-1},\chi_0]=2\imath$ becomes, after a shift of $\vartheta$ by $-\imath\pi/2$~\cite{Bazhanov:1996dr},
\begin{equation}\label{eq:qW}
q^{1/2}\,\mathrm{Q}_+\left(\vartheta-\imath\pi/2\right)\,\mathrm{Q}_-\left(\vartheta+\imath\pi/2\right) - q^{-1/2}\,\mathrm{Q}_+\left(\vartheta+\imath\pi/2\right)\,\mathrm{Q}_-\left(\vartheta-\imath\pi/2\right) = 2\imath\,.
\end{equation}

\begin{figure}[t]
\centering
\begin{tikzpicture}[font=\small, line cap=round, line join=round, >={Latex[length=5pt,width=4pt]}]
  \fill[black!9] (0,0) -- (-36:2.5) arc[start angle=-36, end angle=36, radius=2.5] -- cycle;
  \foreach \k in {0,...,4} \draw[black!55] ({36+72*\k}:0.95) -- ({36+72*\k}:2.5);
  \draw[black!50, densely dashed] (0,0) circle[radius=0.95];
  \foreach \ang in {60,180,300}{
    \draw[thick] (\ang:0.55) ++(-0.07,-0.07) -- ++(0.14,0.14);
    \draw[thick] (\ang:0.55) ++(-0.07,0.07) -- ++(0.14,-0.14);
  }
  \fill (0,0) circle[radius=0.042];
  \foreach \k in {-2,...,2}{
    \node at ({72*\k}:1.75) {$\mathrm{S}_{\k}$};
    \node at ({72*\k}:2.88) {$\chi_{\k}$};
  }
  \node at (0,-3.65) {$\mathrm{T}\,\chi_0=\chi_{-1}+\chi_1$};
  \begin{scope}[shift={(7.3,0)}]
    \foreach \ang in {60,180,300}{
      \draw[very thick] (\ang:0.75) ++(-0.085,-0.085) -- ++(0.17,0.17);
      \draw[very thick] (\ang:0.75) ++(-0.085,0.085) -- ++(0.17,-0.17);
    }
    \draw[pathA, very thick, marrow=0.13, marrow=0.33, marrow=0.53, marrow=0.73, marrow=0.93]
      plot[domain=-144:216, samples=91] (\x:{1.45+0.95*(\x+144)/360});
    \foreach \k in {-2,...,3}
      \fill ({72*\k}:{1.45+0.95*(72*\k+144)/360}) circle[radius=0.062];
    \node[anchor=south west, inner sep=2.5pt] at (-144:1.4) {$\chi_{-2}$};
    \node[anchor=north west, inner sep=2.5pt] at (-72:1.66) {$\chi_{-1}$};
    \node[anchor=west, inner sep=4pt] at (0:1.83) {$\chi_{0}$};
    \node[anchor=south west, inner sep=2.5pt] at (72:2.02) {$\chi_{1}$};
    \node[anchor=south east, inner sep=2.5pt] at (144:2.21) {$\chi_{2}$};
    \node[anchor=north east, inner sep=2.5pt] at (216:2.4) {$\chi_{3}$};
    \node at (0,-3.65) {$\chi_{3}(x)=-\chi_{-2}(e^{-2\pi\imath}x)$};
  \end{scope}
\end{tikzpicture}
\caption{Left, the five sectors at infinity. The solution $\chi_k$ decays in $\mathrm{S}_k$, and the Stokes multiplier relates three consecutive solutions, which are all defined outside the three singular points. Right, five steps of~\eqref{eq:sector_rec}. They lead from $\mathrm{S}_{-2}$ once around the singular points and back to the same sector, and the last solution differs from the first one by the total monodromy.}
\label{fig:sectors}
\end{figure}
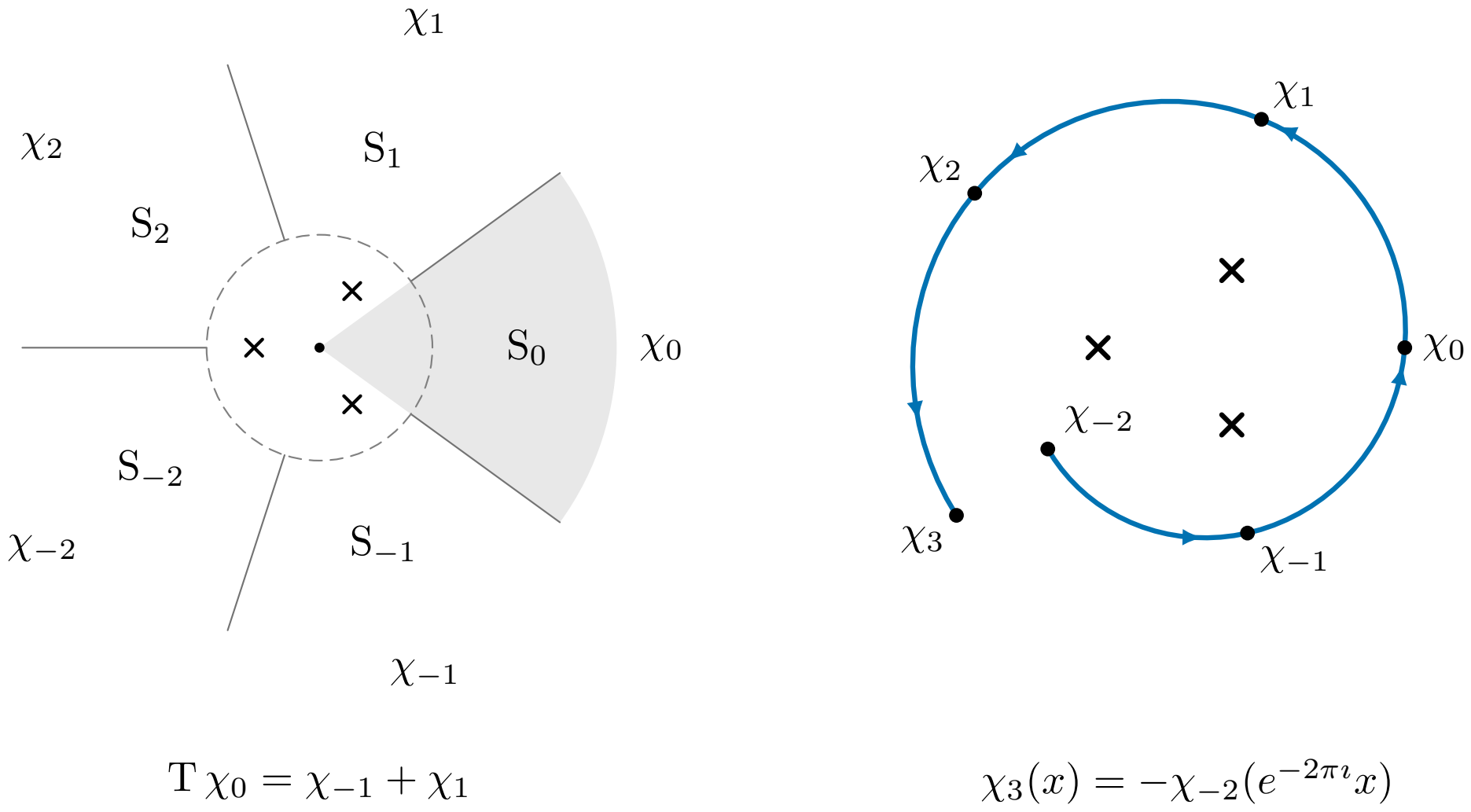

\subsection{Fusion relations and the total monodromy}\label{sec:fusion}

The relation~\eqref{eq:T_chi} contains only solutions that are defined at large $|x|$, and it can be repeated from one sector to the next. After five steps we are back in the initial sector, after one turn around the three singular points. In this way the monodromy of the equation becomes a polynomial in five values of the Stokes multiplier. The whole computation is a product of five $2\times2$ matrices.

\paragraph{Five values of $\mathrm{T}$.}
We write $f^{(k)}(\vartheta)=f(\vartheta+\imath k\nu)$ for integer $k$. Since $5\nu=4\vartheta_c$ and $\mathrm{T}$ has period $2\imath\vartheta_c$, one has $\mathrm{T}^{(k+5)}=\mathrm{T}^{(k)}$, and there are only five different functions $\mathrm{T}^{(k)}$. At fixed $t$ they are the values of the Stokes multiplier at the five energies $q^{2k}\mathrm{E}$. The relation~\eqref{eq:T_chi} for the rotated solutions is $\chi_{k+1}=\mathrm{T}^{(k)}\chi_k-\chi_{k-1}$, that is
\begin{equation}\label{eq:sector_rec}
\begin{pmatrix}\chi_{k+1}\\ \chi_k\end{pmatrix}=\mathcal{L}_k\begin{pmatrix}\chi_k\\ \chi_{k-1}\end{pmatrix}\,,\qquad \mathcal{L}_k=\begin{pmatrix}\mathrm{T}^{(k)}&-1\\ 1&0\end{pmatrix}\,.
\end{equation}

\paragraph{One turn.}
Five steps of~\eqref{eq:sector_rec} lead from the pair $(\chi_0,\chi_{-1})$ to the pair $(\chi_5,\chi_4)$, with the matrix
\begin{equation}\label{eq:five_steps}
\mathcal{L}=\mathcal{L}_4\,\mathcal{L}_3\,\mathcal{L}_2\,\mathcal{L}_1\,\mathcal{L}_0\,.
\end{equation}
By the definition of $\chi_k$ one has $\chi_{k+5}(x)=-\chi_k(e^{-2\pi\imath}x)$, where the sign is $q^{5/2}=-1$. The new pair is therefore, up to the sign, the old one continued once along a large circle that encloses the three singular points (Figure~\ref{fig:sectors}), and $-\mathcal{L}$ is the matrix of the total monodromy. It has determinant one, because every factor has determinant one. We denote its trace by
\begin{equation}\label{eq:C_def}
\mathrm{C}\left(\vartheta\right)=-\operatorname{tr}\mathcal{L}\,.
\end{equation}
A $2\times2$ matrix with determinant one has the same trace as its inverse, so that the direction of the turn is irrelevant.

\paragraph{Fewer steps.}
While $\mathrm{T}$ relates neighbouring solutions, the fused multipliers
\begin{equation}\label{eq:fusion_def}
\mathrm{T}_n=\frac{1}{2\imath}\,\mathrm{W}[\chi_{-1},\chi_n]\,,\qquad \mathrm{T}_{n+1}=\mathrm{T}^{(n)}\,\mathrm{T}_n-\mathrm{T}_{n-1}\,,
\end{equation}
relate solutions that are $n+1$ steps apart. The second formula is the Wronskian of $\chi_{-1}$ with the recurrence of the $\chi_k$, and the first values are $\mathrm{T}_{-1}=0$, $\mathrm{T}_0=1$ and $\mathrm{T}_1=\mathrm{T}$. The others are polynomials in the $\mathrm{T}^{(k)}$, and
\begin{equation}\label{eq:fused_explicit}
\mathrm{T}_2=\mathrm{T}^{(0)}\,\mathrm{T}^{(1)}-1\,,\qquad \mathrm{T}_3=\mathrm{T}^{(0)}\,\mathrm{T}^{(1)}\,\mathrm{T}^{(2)}-\mathrm{T}^{(0)}-\mathrm{T}^{(2)}\,.
\end{equation}

\begin{result}[Finite closure, proof in Appendix~\ref{app:res5}]\label{res:closure}
The functions $\mathrm{T}_1,\dots,\mathrm{T}_4$ satisfy
\begin{equation}\label{eq:closedT}
\begin{aligned}
\mathrm{T}_1\,\mathrm{T}_1^{(1)}&=1+\mathrm{T}_2\,, &\qquad
\mathrm{T}_2\,\mathrm{T}_2^{(1)}&=1+\mathrm{T}_3\,\mathrm{T}_1^{(1)}\,, \\
\mathrm{T}_3\,\mathrm{T}_3^{(1)}&=1+\mathrm{T}_4\,\mathrm{T}_2^{(1)}\,, &
\mathrm{T}_4\,\mathrm{T}_4^{(1)}&=1-\mathrm{C}\,\mathrm{T}_3^{(1)}+\left(\mathrm{T}_3^{(1)}\right)^2\,,
\end{aligned}
\end{equation}
where the trace is the polynomial
\begin{equation}\label{eq:C_explicit}
\mathrm{C} = -\prod_{k=0}^{4}\mathrm{T}^{(k)} + \sum_{k=0}^{4}\mathrm{T}^{(k)}\,\mathrm{T}^{(k+1)}\,\mathrm{T}^{(k+2)} - \sum_{k=0}^{4}\mathrm{T}^{(k)}\,.
\end{equation}
It is invariant under $\vartheta\to\vartheta+\imath\pi/3$, and is therefore a function of $\mathrm{E}^5$.
\end{result}

Up to a shift of $\vartheta$ the first three relations are the usual fusion relations~\cite{Dorey:1999uk,Bazhanov:1994ft,Bazhanov:1998blz}. The fourth one closes the system, and only there does the total monodromy enter, through its trace. Appendix~\ref{app:fusion} shows that $\mathrm{C}$ depends on the energy.

\subsection{Large energy}\label{sec:asymptotics}

The two periods of Section~\ref{sec:energy} are coefficients in the expansion of the spectral determinants and of the Stokes multiplier at large energy. The derivation is in Appendix~\ref{app:asymptotics}. From here on we use the scaled rapidity $\uptheta=\vartheta+(5/2)\log s$. In terms of it
\begin{equation}\label{eq:scaled_rapidity}
\mathrm{E}=e^{\kappa\uptheta}\,,\qquad \upepsilon=e^{-\uptheta}\,,\qquad re^{\vartheta}=\mathrm{B}e^{\uptheta}\,,
\end{equation}
so that $s$ and $\mathrm{A}$ enter only through $t$. We use the same symbol for a function and its translate.

For $0<\Im\,\uptheta<4\pi/3$ and $\Re\,\uptheta\to+\infty$ the WKB expansion gives
\begin{equation}\label{eq:Q_asym}
\begin{gathered}
\log\mathrm{Q}_\pm \simeq \frac{\mathrm{B}}{2}\,e^{\uptheta-\imath\vartheta_c} \mp \frac{1}{4}\log\left(-\mathrm{E}\right) + d_1\,e^{-\uptheta} + d_{3,\pm}\,e^{-3\uptheta} + \dots\,, \\
d_1=-\frac{\pi}{6\mathrm{B}}\,c_{\textit{eff}}+\frac{\imath\pi}{6\sqrt3\,\mathrm{B}}\,c_{\textit{reg}}\,,\qquad 2\,\Re\,d_{3,\pm}=\Pi_4\,,
\end{gathered}
\end{equation}
with $\log(-\mathrm{E})=\log\mathrm{E}-\imath\pi$. For $-4\pi/3<\Im\,\uptheta<0$ the expansion is the complex conjugate one. The real part of $d_1$ comes from the region $\hat x>1$ and the imaginary part from $0<\hat x<1$, so that the expansion contains $c_{\textit{eff}}$ and $c_{\textit{reg}}$ separately. In the relation~\eqref{eq:TQ_closed} the imaginary parts cancel, and
\begin{equation}\label{eq:T_asym}
\log\mathrm{T} \simeq \frac{\sqrt{3}}{2}\,\mathrm{B}\,e^{\uptheta} - \Pi_2\,e^{-\uptheta} - \Pi_4\,e^{-3\uptheta} + \dots\,,\qquad -\Pi_2=\frac{\pi}{3\mathrm{B}}\,c_{\textit{eff}}\,.
\end{equation}
The Stokes multiplier contains the periods of Section~\ref{sec:energy}, and of the first one only the sum $c_{\textit{eff}}$ of its two parts.

\section{Integral equations for the Stokes multiplier}\label{sec:tba}

The spectral determinants are not periodic in the rapidity, and we have no closed integral equation for them. For the Stokes multiplier we propose a closed system of integral equations of TBA type. We state it as a nonlinear problem in its own right, with no reference to the differential equation, and we conjecture that its solution gives the Stokes multiplier and the two periods. We then sketch how the equations arise from the differential equation. Section~\ref{sec:numerics} tests the conjecture numerically.

\subsection{The nonlinear system}\label{sec:tba_equations}

For a given $t>0$ the unknowns are six pseudoenergies $\varepsilon_{\mathsf g}(\uptheta)$ and the position $\uptheta_h$ of the hole, which we identify with a real zero of the Stokes multiplier. We label the pseudoenergies by $\mathsf g=\mathsf a,\mathsf b,\mathsf c,\mathsf d,\mathsf e,\mathsf p$, always in this order.

Each equation contains convolutions with the occupation functions $\Lambda_{\mathsf g}$ and a driving term $d_{\mathsf g}e^{\uptheta}$, which vanishes for $\mathsf g=\mathsf p$. The choice of integration contours determines whether the hole contributes source terms $\delta_h\sigma_{\mathsf g}$. A separate condition fixes $\uptheta_h$. Each pseudoenergy is defined on a horizontal line $\mathcal C_{\mathsf g}$ in the plane of the scaled rapidity $\uptheta$. On these lines the equations read
{\renewcommand{\eqlinkraise}{8}
\begin{equation}\label{eq:tba}
\begin{aligned}
\varepsilon_{\mathsf a}={}&d_{\mathsf a}e^{\uptheta}+\delta_h\,\sigma_{\mathsf a}\left(\uptheta-\uptheta_h\right)
+\mathrm{K}_{\pi/3}*\Lambda_{\mathsf b}+\mathrm{K}_{\pi/6}*\Lambda_{\mathsf c}+\mathrm{K}*\Lambda_{\mathsf d}\\
&+\mathrm{K}_{\pi/3}*\Lambda_{\mathsf e}+\mathrm{H}_{\pi/3}*\Lambda_{\mathsf p}\,,\\
\varepsilon_{\mathsf b}={}&d_{\mathsf b}e^{\uptheta}
+\mathrm{K}_{-\pi/3}*\Lambda_{\mathsf a}+\mathrm{K}_{-\pi/6}*\Lambda_{\mathsf c}+\mathrm{K}*\Lambda_{\mathsf d}\\
&+\mathrm{K}_{-\pi/3}*\Lambda_{\mathsf e}-\mathrm{H}_{-\pi/3}*\Lambda_{\mathsf p}\,,\\
\varepsilon_{\mathsf c}={}&d_{\mathsf c}e^{\uptheta}+\delta_h\,\sigma_{\mathsf c}\left(\uptheta-\uptheta_h\right)
+\mathrm{K}_{-\pi/6}*\Lambda_{\mathsf a}+\mathrm{K}_{\pi/6}*\Lambda_{\mathsf b}+2\mathrm{K}*\Lambda_{\mathsf c}\\
&+\mathrm{K}_{\Sigma}*\Lambda_{\mathsf d}+\mathrm{K}_{\Sigma}*\Lambda_{\mathsf e}-\mathrm{S}*\Lambda_{\mathsf p}\,,\\
\varepsilon_{\mathsf d}={}&d_{\mathsf d}e^{\uptheta}+\delta_h\,\sigma_{\mathsf d}\left(\uptheta-\uptheta_h\right)
+\mathrm{K}*\Lambda_{\mathsf a}+\mathrm{K}*\Lambda_{\mathsf b}+\mathrm{K}_{\Sigma}*\Lambda_{\mathsf c}\\
&+\mathrm{K}*\Lambda_{\mathsf d}+2\mathrm{K}*\Lambda_{\mathsf e}\,,\\
\varepsilon_{\mathsf e}={}&d_{\mathsf e}e^{\uptheta}+\delta_h\,\sigma_{\mathsf e}\left(\uptheta-\uptheta_h\right)
+\mathrm{K}_{-\pi/3}*\Lambda_{\mathsf a}+\mathrm{K}_{\pi/3}*\Lambda_{\mathsf b}+\mathrm{K}_{\Sigma}*\Lambda_{\mathsf c}\\
&+2\mathrm{K}*\Lambda_{\mathsf d}+\mathrm{K}*\Lambda_{\mathsf e}-\mathrm{K}*\Lambda_{\mathsf p}\,,\\
\varepsilon_{\mathsf p}={}&\delta_h\,\sigma_{\mathsf p}\left(\uptheta-\uptheta_h\right)
-\mathrm{H}_{-\pi/3}*\Lambda_{\mathsf a}+\mathrm{H}_{\pi/3}*\Lambda_{\mathsf b}-\mathrm{S}*\Lambda_{\mathsf c}-\mathrm{K}*\Lambda_{\mathsf e}\,.
\end{aligned}
\end{equation}}\ignorespaces
To fix the hole position we evaluate row $\mathsf b$ at $\uptheta_h$ and impose
\begin{equation}\label{eq:tba_root}
\varepsilon_{\mathsf b}\left(\uptheta_h\right)=\imath\pi\,.
\end{equation}
We now explain all the symbols, and then the behaviour of the solution at the two ends of the lines.

\paragraph{Occupations.}
The functions $\Lambda_{\mathsf g}$, the occupations, are
\begin{equation}\label{eq:tba_occ}
\Lambda_{\mathsf g}=\log\left(1+e^{-\varepsilon_{\mathsf g}}\right)\quad\left(\mathsf g\neq\mathsf p\right)\,,\qquad
\Lambda_{\mathsf p}=\log\left(1+e^{-\varepsilon_{\mathsf p}}+e^{-2\varepsilon_{\mathsf p}}\right)\,,
\end{equation}
with the logarithm continuous along each line and equal to its principal value at the right end. They enter through the convolutions
\begin{equation}\label{eq:conv}
\left(f*\Lambda_{\mathsf h}\right)\left(\uptheta\right)=\int_{\mathcal C_{\mathsf h}}f\left(\uptheta-\uptheta'\right)\Lambda_{\mathsf h}\left(\uptheta'\right)\,\mathrm d\uptheta'\,.
\end{equation}

\paragraph{Kernels.}
There are three elementary kernels,
\begin{equation}\label{eq:tba_kernels}
\mathrm{H}\left(z\right)=\frac{1}{2\pi\imath\sinh z}\,,\qquad
\mathrm{S}\left(z\right)=\frac{1}{2\pi\cosh z}\,,\qquad
\mathrm{K}\left(z\right)=\frac{\sqrt3\cosh z}{2\pi\left(\sinh^2z+3/4\right)}\,,
\end{equation}
the last of which also occurs in the Lee--Yang TBA~\cite{Zamolodchikov:1989cf}. We write $f_x(z)=\allowbreak f(z+\imath x)$ for a shift and use the abbreviation $\mathrm{K}_{\Sigma}=\mathrm{K}_{\pi/6}+\mathrm{K}_{-\pi/6}$. All the kernels are shifts of $\mathrm{S}$, because $\mathrm{H}=\pm\mathrm{S}_{\pm\pi/2}$ and $\mathrm{K}=\mathrm{S}_{\pi/6}+\mathrm{S}_{-\pi/6}$. In particular $\mathrm{H}_{\pm\pi/3}=\mp\mathrm{S}_{\mp\pi/6}$.

\paragraph{Driving terms.}
Besides the constant $\mathrm{B}$ of Section~\ref{sec:model} we need the real number
\begin{equation}\label{eq:BI}
\mathrm{I}\left(t\right)=\int_0^{t^{-1/3}}\!\sqrt{1+x^3}\,\mathrm{d}x=t^{-1/3}\,{}_2\mathrm{F}_1\left(-1/2,1/3;4/3;-1/t\right)\,.
\end{equation}
The moduli and the phase
\begin{equation}\label{eq:tba_masses}
\begin{gathered}
z_t=\sqrt3\,\mathrm{I}+\imath\left(\mathrm{B}/2-\mathrm{I}\right)\,,\qquad
m_{\mathsf a}=m_{\mathsf b}=\left|z_t\right|\,,\qquad
\varphi_t=\arg z_t\,,\\
m_{\mathsf c}=2\,\mathrm{I}+\frac{\mathrm{B}}{2}\,,\qquad
m_{\mathsf d}=\frac{\sqrt3}{2}\,\mathrm{B}\,,\qquad
m_{\mathsf e}=2\sqrt3\,\mathrm{I}
\end{gathered}
\end{equation}
give the six coefficients
\begin{equation}\label{eq:driving}
d_{\mathsf a}=z_t\,,\qquad d_{\mathsf b}=\bar z_t\,,\qquad d_{\mathsf c}=m_{\mathsf c}\,,\qquad d_{\mathsf d}=m_{\mathsf d}\,,\qquad d_{\mathsf e}=m_{\mathsf e}\,,\qquad d_{\mathsf p}=0\,.
\end{equation}
As $t$ grows from $0$ to $\infty$, $\mathrm{I}$ decreases from $\infty$ to $0$ and $\varphi_t$ increases from $-\pi/6$ to $\pi/2$.

\paragraph{Contours.}
The lines $\mathcal C_{\mathsf g}=\mathbb R+\imath y_{\mathsf g}$ are oriented to the right. Their heights are fixed by two numbers $\varrho$ and $\varphi$,
\begin{equation}\label{eq:lines_new}
y_{\mathsf a}=\varrho-\varphi\,,\qquad y_{\mathsf b}=\varrho+\varphi\,,\qquad y_{\mathsf c}=y_{\mathsf d}=y_{\mathsf e}=y_{\mathsf p}=\varrho\,,
\end{equation}
which obey
\begin{equation}\label{eq:bounds}
\varrho<0\,,\qquad 0<\varphi<\frac{\pi}{3}\,,\qquad \varrho+\varphi\neq0\,,\qquad
|\varrho|<\frac{\pi}{3}\,,\qquad \left|\varrho\pm\left(\varphi_t-\varphi\right)\right|<\frac{\pi}{2}\,.
\end{equation}
With these conditions no pole of the kernels lies on the lines, nor between $\mathcal C_{\mathsf b}$ and the real axis in the row $\mathsf b$, and the real part of $d_{\mathsf g}e^{\uptheta}$ is positive on $\mathcal C_{\mathsf g}$ for $\mathsf g\ne\mathsf p$. The last condition imposes the $t$-dependent bounds $y_{\mathsf a}>-\pi/2-\varphi_t$ and $y_{\mathsf b}>-\pi/2+\varphi_t$.

The equations keep their form when a line $\mathcal C_{\mathsf g}$ is moved, as long as $e^{\Lambda_{\mathsf g}}$ has no zeros and no poles between its old and its new position. The conditions~\eqref{eq:bounds} do not guarantee this. It is an assumption on all the six functions, and we discuss it in Section~\ref{sec:proof_sketch}.

\begin{figure}[t]
\centering
\begin{tikzpicture}[x=1cm,y=.9cm,xscale=.996,font=\small,line cap=round,line join=round,
    >={Latex[length=5pt,width=4pt]},
    track/.style={line width=.85pt,dash pattern=on 3pt off 2pt},
    sourced/.style={line width=1.9pt}]
  \newcommand{\pathtwo}{plot[smooth] coordinates {(-3.1,-3.78) (-2.23,-3.77) (-1.42,-3.73) (-.76,-3.67)
     (-.22,-3.56) (.21,-3.38) (.54,-3.14) (.78,-2.83) (1.03,-2.31) (1.20,-1.66) (1.34,-.87) (1.43,-.35) (1.48,-.09)}}
  \newcommand{\paththree}{plot[smooth] coordinates {(1.04,-4.02) (1.26,-3.86) (1.46,-3.66) (1.65,-3.39)
     (1.82,-2.94) (1.91,-2.50) (1.98,-1.66) (2.03,-.69) (2.06,-.35) (2.07,-.09)}}
  \newcommand{\pathe}{plot[smooth] coordinates {(-3.1,-1.55) (-2.64,-1.57) (-2.07,-1.62) (-1.75,-1.66)
     (-1.51,-1.71) (-.96,-1.85) (-.53,-2.01) (-.16,-2.16) (.19,-2.27) (.65,-2.35) (1.18,-2.37) (2.40,-2.37)}}
  \newcommand{\contour}[4][line width=.8pt]{\draw[#3,#1,marrow=.685] (-3.1,#2) -- (2.45,#2)
     node[right,inner sep=2.5pt,text=black] {$\mathcal C_{#4}$};}
  \newcommand{\hname}[2]{\node[left,inner sep=3pt,font=\footnotesize] at (-3.1,#1) {$#2$};}
  \newcommand{\border}[2][.78]{\draw[line width=.7pt,dash pattern=on .7pt off 1.8pt] (#2,-4.05) -- (#2,#1);}
  \newcommand{\meet}[1]{\fill #1 circle[radius=2.6pt];}
  \newcommand{\panel}[6]{
    \draw[->,black!65] (-3.1,0) -- (2.55,0) node[above left,inner sep=2pt,text=black] {$\Re\,\uptheta$};
    \draw[->,black!65] (0,-4.1) -- (0,#4) node[below right,inner sep=3pt,text=black] {$\Im\,\uptheta$};
    \node[anchor=north west,inner sep=0pt] at (-3.1,#4) {#5};
    \ifdim#1pt>0pt \contour[sourced]{#1}{pathB}{\mathsf b}\else\contour{#1}{pathB}{\mathsf b}\fi
    \contour{#2}{pathD!85!black}{\mathsf c,\mathsf d,\mathsf e,\mathsf p}
    \contour{#3}{pathA}{\mathsf a}
    \begin{scope}\clip (-3.1,#1) rectangle (2.45,0);
      \draw[sourced,pathB] \pathtwo; \draw[sourced,pathB] \paththree;\end{scope}
    \begin{scope}\clip (-3.1,#2) rectangle (2.45,0);
      \draw[sourced,pathD!85!black] \pathe;\end{scope}
    \draw[track,pathB,marrow=.42] \pathtwo;
    \draw[track,pathB,marrow=.33] \paththree;
    \draw[track,pathD!85!black,marrow=.37] \pathe;
    \node[right,inner sep=3pt] at (.68,-3.12) {$\uptheta_2$};
    \node[right,inner sep=3pt] at (1.78,-3.12) {$\uptheta_3$};
    \node[inner sep=0pt] at (-2.65,#6) {$\uptheta_{\mathsf e}$};
    \draw[decorate,decoration={zigzag,segment length=3.2pt,amplitude=1.1pt}] (-1.1,0) -- (-3.1,0);
    \fill[white] (-1.1,0) circle[radius=3.9pt];
    \draw[line width=1.2pt] (-1.1,0) ++(-2.6pt,-2.6pt) -- ++(5.2pt,5.2pt)
                            (-1.1,0) ++(-2.6pt,2.6pt) -- ++(5.2pt,-5.2pt);
    \node[above,inner sep=5pt] at (-1.1,0) {$\uptheta_h$};
    \draw[->,line width=.75pt] (-.98,0) -- (-.55,0);}
  \node at (-.3,1.95) {$\mathcal C_{\mathsf e}$ above the path of $\uptheta_{\mathsf e}$};
  \node at (6.95,1.95) {$\mathcal C_{\mathsf e}$ across the path of $\uptheta_{\mathsf e}$};
  \panel{-.35}{-.89}{-1.37}{1.35}{$\varrho+\varphi<0$}{-1.90}
  \hname{-.35}{\varrho+\varphi} \hname{-.89}{\varrho} \hname{-1.37}{\varrho-\varphi}
  \border{1.43} \node at (.72,.46) {$\delta_h=0$};
  \meet{(1.43,-.35)} \meet{(2.06,-.35)}
  \begin{scope}[xshift=7.25cm]
    \panel{-1.66}{-2.16}{-2.62}{1.35}{$\varrho+\varphi<0$}{-1.20}
    \border{-.16} \border{1.20} \node at (.60,.46) {$\delta_h=0$};
    \meet{(-1.75,-1.66)} \meet{(-.16,-2.16)} \meet{(1.20,-1.66)} \meet{(1.98,-1.66)}
  \end{scope}
  \begin{scope}[yshift=-6.75cm]
    \draw[line width=.7pt,rounded corners=2pt] (-4.25,-4.35) rectangle (3.72,3.02);
    \panel{1.54}{-.84}{-2.53}{2.75}{$\varrho+\varphi>0\,,\ \delta_h=1$}{-1.90}
    \hname{1.54}{\varrho+\varphi} \hname{-.84}{\varrho} \hname{-2.53}{\varrho-\varphi}
  \end{scope}
  \begin{scope}[xshift=7.25cm,yshift=-6.75cm]
    \panel{.84}{-2.16}{-3.50}{2.75}{$\varrho+\varphi>0$}{-1.20}
    \border[1.30]{-.16} \node at (.60,.43) {$\delta_h=1$};
    \meet{(-.16,-2.16)}
  \end{scope}
\end{tikzpicture}
\caption{Four illustrative choices of contours subject to~\eqref{eq:bounds}. The box marks the choice in Conjecture~\ref{conj:tba}. Varying $\varrho$ and $\varphi$ moves the contours but leaves the paths of the zeros and poles fixed. Arrows on the paths indicate increasing $s$. The cross marks the hole $\uptheta_h$ and the zigzag the cut of $\Lambda_{\mathsf b}$. The branches $\uptheta_2$ and $\uptheta_3$ are zeros of $e^{\Lambda_{\mathsf b}}$, while $\uptheta_{\mathsf e}$ is a zero of $e^{\Lambda_{\mathsf e}}$ and a pole of $e^{\Lambda_{\mathsf b}}$. Further zeros of $e^{\Lambda_{\mathsf b}}$ lie to the right of $\uptheta_3$ and are not shown. For $\delta_h=0$ they cross $\mathcal C_{\mathsf b}$ in turn as $s$ grows. Filled circles mark crossings. Thick segments indicate source terms, including the contribution of the hole when $\mathcal C_{\mathsf b}$ lies above the real axis. The dotted vertical lines mark the real parts of selected crossings. Different branches can reach the same abscissa at different values of $s$. To identify the sources, compare all relevant zeros and poles with their respective contours at the same $s$. If no zero or pole other than the hole is crossed, the hole is the only source for $\delta_h=1$ and there is no source for $\delta_h=0$.}
\label{fig:contours}
\end{figure}
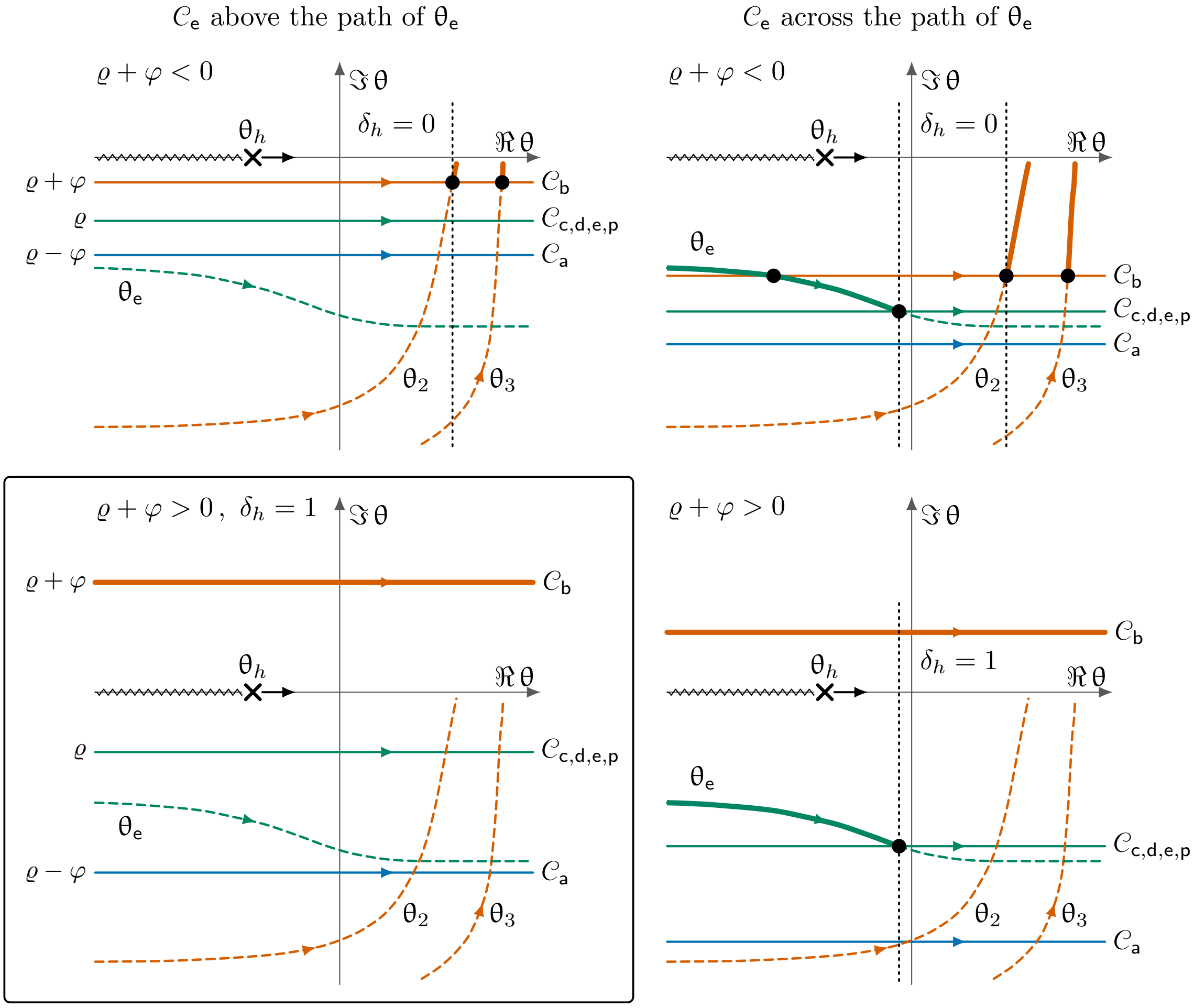

\paragraph{The hole and $\delta_h$.}
The hole is a special point of the solution on the real axis, where $1+e^{-\varepsilon_{\mathsf b}}$ vanishes. The name comes from the theory of excited states~\cite{Destri:1997yz,Fioravanti:1996rz,Feverati:1998dt}. The line $\mathcal C_{\mathsf a}$ and the line $\mathcal C_{\mathsf c,\mathsf d,\mathsf e,\mathsf p}$ of the other four functions pass below it, because $\varrho<0$. The line $\mathcal C_{\mathsf b}$ can pass above it or below it (Figure~\ref{fig:contours}), and we set
\begin{equation}\label{eq:delta_h}
\delta_h=
\begin{cases}
1 & \textit{if } \varrho+\varphi>0\,, \textit{ above the hole}\,,\\
0 & \textit{if } \varrho+\varphi<0\,, \textit{ below the hole}\,.
\end{cases}
\end{equation}
This number is not a parameter of the problem. It multiplies the terms of the equations that depend on the hole, and these terms are needed only when $\mathcal C_{\mathsf b}$ passes above it.

\paragraph{Source terms.}
The terms that depend on the hole are built from two functions, with the same notation for the shifts as for the kernels,
\begin{equation}\label{eq:tba_source}
\renewcommand{\arraystretch}{1.4}
\setlength{\arraycolsep}{9pt}
\begin{gathered}
k\left(z\right)=\log\frac{\sinh z-\imath\sqrt3/2}{\sinh z+\imath\sqrt3/2}\,,\qquad\quad h\left(z\right)=\log\tanh\frac{z}{2}\,,\\[8pt]
\begin{array}{c|cccccc}
 & \mathsf a & \mathsf b & \mathsf c & \mathsf d & \mathsf e & \mathsf p\\\hline
\sigma_{\mathsf g} & k_{\pi/3} & 0 & k_{\pi/6} & k & k_{\pi/3} & h_{\pi/3}
\end{array}
\end{gathered}
\end{equation}
Each $\sigma_{\mathsf g}$ is continuous along its line and vanishes at the right end. The source terms appear when $\mathcal C_{\mathsf b}$ is moved above the hole. The occupation $\Lambda_{\mathsf b}$ has a logarithmic branch point at $\uptheta_h$. We assume that the zero of $1+e^{-\varepsilon_{\mathsf b}}$ there is simple, and that no other zero or pole is crossed when the line is moved. We draw the cut along the real axis on the left of the hole. With the logarithm continuous from the right end, $\Lambda_{\mathsf b}$ is larger by $2\pi\imath$ above the cut than below it. For a kernel $f$ of the column $\mathsf b$ the integrals along two lines, one below and one above the hole, therefore differ by
\begin{equation}\label{eq:hook}
\begin{aligned}
\left[\int_{\textit{below}}-\int_{\textit{above}}\right]f\left(\uptheta-\uptheta'\right)\Lambda_{\mathsf b}\left(\uptheta'\right)\,\mathrm d\uptheta' &= -2\pi\imath\int_{-\infty}^{\uptheta_h}f\left(\uptheta-\uptheta'\right)\,\mathrm d\uptheta' \\
&= 2\pi\imath\int_{+\infty}^{\uptheta-\uptheta_h}f\left(z\right)\,\mathrm dz\,.
\end{aligned}
\end{equation}
The right-hand side is $\sigma_{\mathsf g}(\uptheta-\uptheta_h)$. The functions $k$ and $h$ of~\eqref{eq:tba_source} vanish at the right end, and their derivatives $\imath\sqrt3\cosh z/(\sinh^2z+3/4)$ and $1/\sinh z$ are $2\pi\imath\,\mathrm{K}$ and $2\pi\imath\,\mathrm{H}$. The shifts in $\sigma_{\mathsf g}$ are those of the kernels that multiply $\Lambda_{\mathsf b}$ in the row $\mathsf g$. The row $\mathsf b$ does not contain $\Lambda_{\mathsf b}$, and it has no source term.

Under these assumptions the two choices of $\delta_h$ describe the same functions evaluated on different lines. For $\delta_h=1$ the hole enters the equations as an unknown, and~\eqref{eq:tba_root} must be solved together with them. For $\delta_h=0$ the six equations close by themselves, and~\eqref{eq:tba_root} gives the hole afterwards. The first choice has an advantage. For $\delta_h=1$ the conditions~\eqref{eq:bounds} can be satisfied with the same $\varrho$ and $\varphi$ for every $t$. For $\delta_h=0$ they require $|\varrho|-\varphi<\pi/2-\varphi_t$, so that $\mathcal C_{\mathsf b}$ is squeezed against the real axis when $\varphi_t\to\pi/2$, that is at large $t$. We use $\delta_h=1$ in Section~\ref{sec:numerics}.

\paragraph{The equation of the hole.}
By~\eqref{eq:bounds} no pole of the kernels of the row $\mathsf b$ lies between $\mathcal C_{\mathsf b}$ and the real axis, so the convolutions in~\eqref{eq:tba_root} can be evaluated directly at $\uptheta_h$. The value $\imath\pi$ is a choice of branch, since $1+e^{-\varepsilon_{\mathsf b}}$ vanishes at every odd multiple of $\imath\pi$. Source terms and conditions of this kind also appear in excited-state TBA~\cite{Dorey:1996re,Bazhanov:1996aq,Dorey:1997rb} and in analytic continuations of related integral equations~\cite{Ito:2024susy,Gabai:2021,Ito:2023stark,Ito:2024dtype,Ito:2026}.

\paragraph{The two ends.}
The equations do not select a solution by themselves, and we must also say how it behaves at the ends of the lines. Let $\mathrm V=\kappa\,\uptheta-u_0$, where $u_0$ is a constant that is not given in advance, and $\ell=\log\left|2\cos(3\pi/5)\right|$. Up to terms that vanish, for $\Re\,\uptheta\to-\infty$ (\textit{left}) and for $\Re\,\uptheta\to+\infty$ (\textit{right}) the solution behaves as
\begin{equation}\label{eq:tba_uv}
\renewcommand{\arraystretch}{1.35}
\setlength{\arraycolsep}{4.5pt}
\begin{array}{cc|cccccc}
 & & \mathsf a & \mathsf b & \mathsf c & \mathsf d & \mathsf e & \mathsf p\\\hline
\textit{left} & \varepsilon_{\mathsf g} & -\imath\pi\kappa & \imath\pi\kappa & -\mathrm{V} & -2\mathrm{V} & \mathrm{V}+\ell-\imath\pi & \mathrm{V}\\
 & \Lambda_{\mathsf g} & \ell-2\pi\imath/5 & \ell+2\pi\imath/5 & 0 & 0 & -\mathrm{V}-\ell+\imath\pi & -2\mathrm{V}\\\hline
\textit{right} & \varepsilon_{\mathsf g}-d_{\mathsf g}e^{\uptheta} & -\frac12\log3 & -\frac12\log3 & -\frac12\log3 & 0 & -\log3 & 0\\
 & \Lambda_{\mathsf g} & 0 & 0 & 0 & 0 & 0 & \log3
\end{array}
\end{equation}
each function on its own line. The limit of $\Lambda_{\mathsf b}$ on the left is that for $\delta_h=1$. For $\delta_h=0$ the line $\mathcal C_{\mathsf b}$ passes on the other side of the branch point, and the limit is smaller by $2\pi\imath$.

\paragraph{The left end.}
The upper two rows of~\eqref{eq:tba_uv} specify the asymptotic conditions at the left end, including the branches of the logarithms. They satisfy all six equations asymptotically for any $u_0$, whose value is fixed by the full solution. To check this, recall that at the left end the driving terms vanish and the occupations are linear in $\uptheta$. The kernels $\mathrm{K}$ and $\mathrm{S}$ are even, and by~\eqref{eq:bounds} the lines on which they are evaluated can be moved to the real axis. For a linear function $\mathrm{L}$ one then has $\mathrm{K}_x*\mathrm{L}=\mathrm{L}(\uptheta+\imath x)$ and $\mathrm{S}_x*\mathrm{L}=\mathrm{L}(\uptheta+\imath x)/2$, by the integrals~\eqref{eq:kernel_int} below. The shifts of $k$ tend to $-2\pi\imath$ and $h_{\pi/3}$ tends to $\imath\pi$. The row $\mathsf p$ with $\delta_h=1$, for instance, becomes
\[
\imath\pi-\frac12\left(\ell-\frac{2\pi\imath}{5}\right)-\frac12\left(\ell+\frac{2\pi\imath}{5}\right)+\mathrm{V}+\ell-\imath\pi=\mathrm{V}\,.
\]

At small energy the singular points collapse onto the origin, and the equation becomes that of the identity, with solutions that behave as $x^{l_\infty+1}$ and $x^{-l_\infty}$ at the origin. The coefficients of the $\mathrm{TQ}$ relation are then $q^{\pm(l_\infty+1/2)}$, and at zero energy the Stokes multiplier is their sum, $2\cos(3\pi/5)$. Using the upper two rows of~\eqref{eq:tba_uv} in~\eqref{eq:tba_T} below, we find that $\log\mathrm{T}_{\mathrm{TBA}}\to\ell\pm\imath\pi$, so $\mathrm{T}_{\mathrm{TBA}}$ has the same limit.

\paragraph{The right end.}
The lower two rows of~\eqref{eq:tba_uv} follow from the equations if the integrals converge and the occupations are bounded for $\Re\,\uptheta\to+\infty$. The kernels decay as $e^{-|\Re z|}$, so that the convolutions are bounded there, and $\varepsilon_{\mathsf g}=d_{\mathsf g}e^\uptheta+\mathcal O(1)$ for $\mathsf g\neq\mathsf p$. By~\eqref{eq:bounds} the real part of $d_{\mathsf g}e^\uptheta$ grows exponentially, and these five occupations vanish faster than any exponential. The row $\mathsf p$ contains only them, and has no driving term. Each of its convolutions is of order $e^{-\uptheta}$, because $e^{\uptheta'}\Lambda_{\mathsf h}(\uptheta')$ is integrable, and so is the source term. Hence $\varepsilon_{\mathsf p}\to0$ and $\Lambda_{\mathsf p}\to\log3$. In the other rows only the convolutions with $\Lambda_{\mathsf p}$ survive. They tend to $\log3$ times the integrals of the kernels along the lines on which they are evaluated,
\begin{equation}\label{eq:kernel_int}
\int\mathrm{K}\,\mathrm dz=1\,,\qquad \int\mathrm{S}\,\mathrm dz=\frac12\,,\qquad \int\mathrm{H}_{\pm\pi/3}\,\mathrm dz=\mp\frac12\,.
\end{equation}
The first and the third follow from the second, because the kernels are shifts of $\mathrm{S}$. The first corrections are of order $e^{-\uptheta}$ in the rows $\mathsf d$ and $\mathsf p$. They are of order $\uptheta\,e^{-\uptheta}$ in the four rows that contain $\Lambda_{\mathsf p}$, where the kernel and $\Lambda_{\mathsf p}-\log3$ decay with the same exponential.

\paragraph{The Lee--Yang limit.}
As $t\to0$ the driving terms of $\mathsf a$, $\mathsf b$, $\mathsf c$ and $\mathsf e$ diverge. Formally, at fixed $\uptheta$ the equation that remains is $\varepsilon_{\mathsf d}=d_{\mathsf d}e^\uptheta+\mathrm{K}*\Lambda_{\mathsf d}$. This is the massless TBA equation of the Lee--Yang model~\cite{Zamolodchikov:1989cf,Bazhanov:1996aq}, which describes the cubic oscillator~\cite{Dorey:1998pt}. Appendix~\ref{app:paths} gives the periods in this limit.

\subsection{The Stokes multiplier and the two periods}\label{sec:period_equivalence}

From a solution of the system we define, for $\uptheta$ between $\mathcal C_{\mathsf a}$ and $\mathcal C_{\mathsf b}$, the function $\mathrm{T}_{\mathrm{TBA}}$ by
\begin{equation}\label{eq:tba_T}
\begin{aligned}
\log\mathrm{T}_{\mathrm{TBA}}\left(\uptheta\right)={}&\frac{\sqrt3}{2}\,\mathrm{B}\,e^\uptheta
+\delta_h\,\log\tanh\frac{\uptheta-\uptheta_h}{2}\\
&-\mathrm{H}*\Lambda_{\mathsf a}+\mathrm{H}*\Lambda_{\mathsf b}+\mathrm{S}*\Lambda_{\mathsf c}+\mathrm{K}*\Lambda_{\mathsf d}\,.
\end{aligned}
\end{equation}

\paragraph{Expansion at large rapidity.}
The two periods are in the expansion of $\log\mathrm{T}_{\mathrm{TBA}}$ at large $\Re\,\uptheta$, which we now compute term by term. For $\Re\,z\to+\infty$ one has
\begin{equation}\label{eq:kernel_exp}
\begin{aligned}
\mathrm{H}\left(z\right)&=\frac{1}{\imath\pi}\left(e^{-z}+e^{-3z}+\dots\right)\,,&\qquad
\mathrm{S}\left(z\right)&=\frac{1}{\pi}\left(e^{-z}-e^{-3z}+\dots\right)\,,\\
\mathrm{K}\left(z\right)&=\frac{\sqrt3}{\pi}\left(e^{-z}+0\cdot e^{-3z}+\dots\right)\,,&
\log\tanh\frac{z}{2}&=-2\left(e^{-z}+\frac13\,e^{-3z}+\dots\right)\,.
\end{aligned}
\end{equation}
The third one follows from $\mathrm{K}(z)=(\sqrt3/\pi)\,\sinh2z/\sinh3z$. We insert these expansions in~\eqref{eq:tba_T}, with $z=\uptheta-\uptheta'$ in the convolutions and $z=\uptheta-\uptheta_h$ in the second term. Each power of $e^{-\uptheta}$ is then multiplied by an integral of the occupations. For instance
\begin{equation}
-\mathrm{H}*\Lambda_{\mathsf a}=\frac{\imath}{\pi}\left[e^{-\uptheta}\int_{\mathcal C_{\mathsf a}}e^{\uptheta'}\Lambda_{\mathsf a}\,\mathrm d\uptheta'+e^{-3\uptheta}\int_{\mathcal C_{\mathsf a}}e^{3\uptheta'}\Lambda_{\mathsf a}\,\mathrm d\uptheta'+\dots\right]\,.
\end{equation}
By~\eqref{eq:tba_uv} the integrals converge at both ends. The sums of the four terms of order $e^{-\uptheta}$ and of order $e^{-3\uptheta}$ contain the two moments
\begin{equation}\label{eq:J}
\begin{aligned}
\mathcal J&=\int_{\mathcal C_{\mathsf d}}e^\uptheta\left(\sqrt3\,\Lambda_{\mathsf d}+\Lambda_{\mathsf c}\right)\,\mathrm d\uptheta
+\imath\int_{\mathcal C_{\mathsf a}}e^\uptheta\Lambda_{\mathsf a}\,\mathrm d\uptheta-\imath\int_{\mathcal C_{\mathsf b}}e^\uptheta\Lambda_{\mathsf b}\,\mathrm d\uptheta\,,\\
\mathcal J_3&=\int_{\mathcal C_{\mathsf d}}e^{3\uptheta}\Lambda_{\mathsf c}\,\mathrm d\uptheta
-\imath\int_{\mathcal C_{\mathsf a}}e^{3\uptheta}\Lambda_{\mathsf a}\,\mathrm d\uptheta+\imath\int_{\mathcal C_{\mathsf b}}e^{3\uptheta}\Lambda_{\mathsf b}\,\mathrm d\uptheta\,,
\end{aligned}
\end{equation}
where $\Lambda_{\mathsf d}$ is absent from the second one because $\mathrm{K}$ has no term in $e^{-3z}$. The result is
\begin{equation}\label{eq:TTBA_exp}
\begin{aligned}
\log\mathrm{T}_{\mathrm{TBA}}={}&\frac{\sqrt3}{2}\,\mathrm{B}\,e^\uptheta+\left(\frac{\mathcal J}{\pi}-2\,\delta_h\,e^{\uptheta_h}\right)e^{-\uptheta}\\
&-\left(\frac{\mathcal J_3}{\pi}+\frac{2}{3}\,\delta_h\,e^{3\uptheta_h}\right)e^{-3\uptheta}+\dots
\end{aligned}
\end{equation}

\paragraph{The two outputs.}
The logarithm of the Stokes multiplier has the expansion~\eqref{eq:T_asym}, with the same powers and the coefficients $\pi c_{\textit{eff}}/(3\mathrm{B})$ and $-\Pi_4$. If $\mathrm{T}_{\mathrm{TBA}}$ is the Stokes multiplier the coefficients coincide,
\begin{equation}
\frac{\pi}{3\mathrm{B}}\,c_{\textit{eff}}=\frac{\mathcal J}{\pi}-2\,\delta_h\,e^{\uptheta_h}\,,\qquad
\Pi_4=\frac{\mathcal J_3}{\pi}+\frac{2}{3}\,\delta_h\,e^{3\uptheta_h}\,.
\end{equation}
We solve the first equation for $c_{\textit{eff}}$, and we define the two outputs of the system as
\begin{equation}\label{eq:tba_c}
c_{\mathrm{TBA}}=\frac{3\mathrm{B}}{\pi^2}\,\mathcal J-\delta_h\,\frac{6\mathrm{B}}{\pi}\,e^{\uptheta_h}\,,\qquad
\Pi_{4,\mathrm{TBA}}=\frac{\mathcal J_3}{\pi}+\delta_h\,\frac{2}{3}\,e^{3\uptheta_h}\,.
\end{equation}
Explicit terms of a zero also enter the TBA equations continued in a parameter of the potential~\cite{Ito:2024susy,Ito:2023stark,Ito:2024dtype} and the continued Suzuki equations~\cite{Ito:2026}.

\begin{conjecture}\label{conj:tba}
Let $t>0$, and let the lines~\eqref{eq:lines_new} have $\varrho=-3/20$ and $\varphi=9/20$. The equations~\eqref{eq:tba} and~\eqref{eq:tba_root} have a solution with the asymptotics~\eqref{eq:tba_uv} for some constant $u_0$. For every such solution $\mathrm{T}_{\mathrm{TBA}}$ is the Stokes multiplier $\mathrm{T}$ of~\eqref{eq:schrodinger}, and
\begin{equation}\label{eq:conj_periods}
c_{\mathrm{TBA}}=c_{\textit{eff}}\,,\qquad \Pi_{4,\mathrm{TBA}}=\Pi_4\,,
\end{equation}
with the two periods~\eqref{eq:ceff_wkb} and~\eqref{eq:pi4}.
\end{conjecture}

The lines are those of Section~\ref{sec:numerics}, the same for every $t$. They can be moved within~\eqref{eq:bounds} as long as no zero or pole is crossed.

\subsection{A heuristic derivation from Wronskians}\label{sec:proof_sketch}

In the fusion relations~\eqref{eq:closedT} the trace of the total monodromy depends on the energy. The trace around a single singular point, however, is fixed by the local exponents and equals $2\cos(4\pi/3)=-1$. We can use this information by letting the two solutions in a Wronskian reach the origin on opposite sides of a singular point.

\paragraph{Five Wronskians.}
For real $\uptheta$ let $\chi_{k,g}$ be $\chi_k$ continued along a large arc to the ray $\arg x=2\pi g/3$ and then along this ray to the origin. Thus $k$ specifies the sector of decay and $g$ the gap between singular points through which the solution enters. The rotation in~\eqref{eq:chi_three} takes gap $g$ to gap $g-k$. Hence by~\eqref{eq:Q_shift} the argument of $\mathrm{Q}_\pm$ shifts by $\imath s_{k,g}$, where $s_{k,g}=k\nu+2(g-k)\vartheta_c$. Let $\gamma=\pi/6$ and $\eta=(5m-3j)\gamma$. Evaluating the Wronskian at the origin and centring the rapidity between its two arguments gives
\begin{equation}\label{eq:centred_W}
\begin{aligned}
\frac{\mathrm{W}[\chi_{k,g},\chi_{k+j,g+m}]}{2\imath}
  &=\mathrm{W}_{j,m}\left(\uptheta+\imath s_{k,g}+\imath\eta\right)\,,\\
2\imath\,\mathrm{W}_{j,m}(\uptheta)
  &=q^{j/2}\,\mathrm{Q}_+(\uptheta+\imath\eta)\,\mathrm{Q}_-(\uptheta-\imath\eta)\\
  &\quad-q^{-j/2}\,\mathrm{Q}_+(\uptheta-\imath\eta)\,\mathrm{Q}_-(\uptheta+\imath\eta)\,.
\end{aligned}
\end{equation}
In particular $\mathrm{W}_{1,0}=1$ by~\eqref{eq:qW}, and $\mathrm{W}_{2,0}=\mathrm{T}$ by~\eqref{eq:T_chi}. The four other functions we need are
\[
\mathrm{X}=\mathrm{W}_{1,1}\,,\qquad \mathrm{D}=\mathrm{W}_{0,1}\,,\qquad
\mathrm{G}=\mathrm{W}_{2,1}\,,\qquad \mathrm{R}=\mathrm{W}_{2,2}\,.
\]

\paragraph{The six ratios.}
We propose the middle column below as a solution of the system. With this choice the Pl\"ucker identity turns the sums in~\eqref{eq:tba_occ} into ratios of the same five Wronskians, as shown in the last column. We use $f_x(\uptheta)=f(\uptheta+\imath x)$ as for the kernels.
\begin{equation}\label{eq:eps_wronskians}
\renewcommand{\arraystretch}{1.55}
\setlength{\arraycolsep}{12pt}
\begin{array}{c|c|c}
\mathsf g & e^{-\varepsilon_{\mathsf g}} & e^{\Lambda_{\mathsf g}}\\ \hline
\mathsf a & \mathrm{D}_{-\gamma}/\mathrm{G}_{5\gamma}
 & \mathrm{T}\,\mathrm{X}_{2\gamma}/\mathrm{G}_{5\gamma}\\
\mathsf b & \mathrm{D}_{\gamma}/\mathrm{G}_{-5\gamma}
 & \mathrm{T}\,\mathrm{X}_{-2\gamma}/\mathrm{G}_{-5\gamma}\\
\mathsf c & \mathrm{D}/(\mathrm{G}_{4\gamma}\mathrm{G}_{-4\gamma})
 & \mathrm{R}_{\gamma}\mathrm{R}_{-\gamma}/(\mathrm{G}_{4\gamma}\mathrm{G}_{-4\gamma})\\
\mathsf d & 1/(\mathrm{X}\mathrm{R})
 & \mathrm{G}_{3\gamma}\mathrm{G}_{-3\gamma}/(\mathrm{X}\mathrm{R})\\
\mathsf e & \mathrm{D}_{\gamma}\mathrm{D}_{-\gamma}/(\mathrm{R}\mathrm{T})
 & \mathrm{G}_{5\gamma}\mathrm{G}_{-5\gamma}/(\mathrm{R}\mathrm{T})\\
\mathsf p & \mathrm{X} & \mathrm{D}_{3\gamma}\mathrm{D}_{-3\gamma}
\end{array}
\end{equation}
The last row explains why one occupation differs from the other five. The two bases $(\chi_{0,0},\chi_{1,0})$ and $(\chi_{0,1},\chi_{1,1})$ are related by the monodromy around $x_*^{(0)}$. At the central rapidity its diagonal entries are $-\mathrm{W}_{-1,1}$ and $\mathrm{X}$. Since their sum is $-1$, the Pl\"ucker identity for these four solutions gives
\begin{equation}\label{eq:local_plucker}
\mathrm{D}_{3\gamma}\mathrm{D}_{-3\gamma}
 =1+\mathrm{X}\,\mathrm{W}_{-1,1}=1+\mathrm{X}+\mathrm{X}^2\,.
\end{equation}

The row $\mathsf b$ identifies the hole. For $\chi_{-1,-1},\chi_{-1,0},\chi_{0,0},\chi_{1,0}$ the same identity reads
\begin{equation}\label{eq:hole_plucker}
\mathrm{G}_{-5\gamma}+\mathrm{D}_{\gamma}=\mathrm{T}\,\mathrm{X}_{-2\gamma}\,.
\end{equation}
On the real axis $\mathrm{T}$ changes sign. Its small-energy limit is $2\cos(3\pi/5)<0$, while~\eqref{eq:T_asym} makes it positive at large energy. We assume that this real zero $\uptheta_h$ is simple and is the only zero of $\mathrm{T}$ between $\mathcal C_{\mathsf a}$ and $\mathcal C_{\mathsf b}$. If $\mathrm{X}_{-2\gamma}$ and $\mathrm{G}_{-5\gamma}$ are nonzero at $\uptheta_h$, then $1+e^{-\varepsilon_{\mathsf b}}$ has a simple zero there as well. Equation~\eqref{eq:tba_root} selects the branch at this zero.

\paragraph{Recovering the Stokes multiplier.}
To see how the kernels arise, consider the four convolutions in~\eqref{eq:tba_T}. We first remove the leading WKB term from each logarithm, writing $\mathrm{L}_f=\log f-b_f e^\uptheta$. The assignment of paths in Appendix~\ref{app:paths} amounts to taking
\begin{equation}\label{eq:leading_W}
b_{\mathrm{T}}=b_{\mathrm{R}}=m_{\mathsf d}\,,\qquad b_{\mathrm{X}}=0\,,\qquad
b_{\mathrm{D}}=\mathrm{B}-2\mathrm{I}\,,\qquad b_{\mathrm{G}}=-m_{\mathsf d}\,e^{\pm\imath\gamma}\,,
\end{equation}
with the two signs for $\mathrm{G}$ above and below the real axis, respectively. The leading terms cancel in $\Lambda_{\mathsf g}$ and give $d_{\mathsf g}e^\uptheta$ in $\varepsilon_{\mathsf g}$. For instance, the first ratio gives
\[
d_{\mathsf a}=b_{\mathrm{G}}\,e^{5\imath\gamma}-b_{\mathrm{D}}\,e^{-\imath\gamma}
=m_{\mathsf d}-(\mathrm{B}-2\mathrm{I})\,e^{-\imath\gamma}=z_t\,.
\]
We assume that the remaining logarithms are bounded on the right, grow at most linearly on the left and have compatible branches giving~\eqref{eq:tba_uv}. We can then integrate them separately.

A change of variable in $\mathrm{S}_x*(\mathrm{L}_f)_y$ replaces the kernel by $\mathrm{S}_{x+y}$ and shifts the integration line by $\imath y$. Consider the two factors $\mathrm{X}_{\pm2\gamma}$ in the last column of~\eqref{eq:eps_wronskians}. Since $-\mathrm{H}=\mathrm{S}_{-3\gamma}$ and $\mathrm{H}=\mathrm{S}_{3\gamma}$, their contribution to~\eqref{eq:tba_T} on the common line is
\[
-\mathrm{H}*(\mathrm{L}_{\mathrm{X}})_{2\gamma}+\mathrm{H}*(\mathrm{L}_{\mathrm{X}})_{-2\gamma}
=\left(\mathrm{S}_{-\gamma}+\mathrm{S}_{\gamma}\right)*\mathrm{L}_{\mathrm{X}}
=\mathrm{K}*\mathrm{L}_{\mathrm{X}}\,,
\]
where we have brought the two shifted lines to height $\varrho$. This cancels the contribution of $1/\mathrm{X}$ in $\Lambda_{\mathsf d}$. The factors of $\mathrm{R}$ cancel in the same way. For $\mathrm{G}$ the four shifts $\pm2\gamma,\pm4\gamma$ from $\mathsf a,\mathsf b,\mathsf c$ cancel those from $\mathsf d$. Only the two factors of $\mathrm{T}$ remain, one on either side of the hole. Thus
\begin{equation}\label{eq:recover_T}
\begin{aligned}
&-\mathrm{H}*\Lambda_{\mathsf a}+\mathrm{H}*\Lambda_{\mathsf b}
 +\mathrm{S}*\Lambda_{\mathsf c}+\mathrm{K}*\Lambda_{\mathsf d}\\
&\qquad=\left[\int_{\mathcal C_{\mathsf b}}-\int_{\mathcal C_{\mathsf a}}\right]
\mathrm{H}(\uptheta-\uptheta')\,\mathrm{L}_{\mathrm{T}}(\uptheta')\,\mathrm d\uptheta'
=\mathrm{L}_{\mathrm{T}}(\uptheta)-\log\tanh\frac{\uptheta-\uptheta_h}{2}\,.
\end{aligned}
\end{equation}
The pole at $\uptheta'=\uptheta$ gives the first term and the cut of $\log\mathrm{T}$ gives the second by~\eqref{eq:hook}. Restoring the leading term gives~\eqref{eq:tba_T} with $\mathrm{T}$ on the left, first on the common line and then by analytic continuation.

\paragraph{The six equations.}
In~\eqref{eq:tba} we first move the term $\mathrm{L}_{\mathrm{T}}$ in $\Lambda_{\mathsf b}$ to a line just below the hole and above the common line. By~\eqref{eq:hook} the integral on this line equals the original integral plus the source term in each row. We can now repeat the cancellations above. For each factor $f_y$ in the middle column of~\eqref{eq:eps_wronskians} the two surviving kernels are $\mathrm{S}_{y+3\gamma}$ and $\mathrm{S}_{y-3\gamma}$, with the sign of $\log f_y$ in $\varepsilon_{\mathsf g}$. Their contours enclose the pole at $\uptheta'=\uptheta+\imath y$ and give $(\mathrm{L}_f)_y$. For example, the two factors of $\mathrm{X}$ that cancelled in~\eqref{eq:recover_T} now reconstruct $\varepsilon_{\mathsf p}$. Once the terms in $\mathrm{T}$, $\mathrm{G}$ and $\mathrm{R}$ have cancelled, the row $\mathsf p$ reduces to
\[
-\mathrm{S}_{\gamma}*(\mathrm{L}_{\mathrm{X}})_{2\gamma}
-\mathrm{S}_{-\gamma}*(\mathrm{L}_{\mathrm{X}})_{-2\gamma}
=-\mathrm{L}_{\mathrm{X}}=\varepsilon_{\mathsf p}\,.
\]
Restoring the driving terms yields the six equations. Comparing~\eqref{eq:TTBA_exp} with~\eqref{eq:T_asym} then gives both periods~\eqref{eq:conj_periods}.

\paragraph{What remains to be justified.}
We assume that the logarithms are analytic in the strips swept out by the contours, apart from the cut at the hole. This is why we separate $\mathrm{L}_{\mathrm{T}}$ from the other terms in $\Lambda_{\mathsf b}$. For $\mathrm{L}_{\mathrm{X}}$ we need just the strip between $y_{\mathsf b}-2\gamma$ and $y_{\mathsf a}+2\gamma$, which contains $\varrho$.\footnote{Consider the zero $\uptheta_2$ of $1+e^{-\varepsilon_{\mathsf b}}$ in Figure~\ref{fig:contours}. For the branch shown it comes from $\mathrm{X}_{-2\gamma}$ in~\eqref{eq:eps_wronskians}, so the corresponding zero of $\mathrm{X}$ is at $\uptheta_2-2\imath\gamma$. For $\delta_h=1$ and $\Im\,\uptheta_2<0$ we have $\Im\,\uptheta_2-2\gamma<y_{\mathsf b}-2\gamma$, so this zero lies below the strip even when $\uptheta_2$ crosses the common line.} The other strips are $|\Im\,\uptheta-\varrho|\le\varphi$ for $\mathrm{T}$ apart from the hole, $|\Im\,\uptheta-\varrho|\le\pi/6$ for $\mathrm{R}$, $|\Im\,\uptheta-\varrho|\le\pi/2$ for $\mathrm{D}$ and $\pi/2\le|\Im\,\uptheta-\varrho|\le5\pi/6$ for $\mathrm{G}$.

\subsection{Numerical test of the two periods}\label{sec:numerics}

Table~\ref{tab:tba} tests~\eqref{eq:conj_periods} at twelve values of $s$ for $\mathrm{A}=-3/5$, so that $t=9s^6/20$. The two periods probe different combinations of the occupations. In particular, $\Lambda_{\mathsf d}$ contributes directly to $\mathcal J$ but drops out of $\mathcal J_3$.

We solve~\eqref{eq:tba} and~\eqref{eq:tba_root} together by Newton's method on the contours of Conjecture~\ref{conj:tba}, with $\delta_h=1$. We use a uniform grid in $\Re\,\uptheta$ with step $1/40$ on $-45\le\Re\,\uptheta\le21$, extend the occupations by~\eqref{eq:tba_uv} at both ends and evaluate the convolutions by fast Fourier transforms.\footnote{Full reproducibility from the text alone is not an objective of this section. The numerical data and code are available from the author upon reasonable request.} We allow all six pseudoenergies, $\uptheta_h$ and $u_0$ to be complex. We discard solutions of the discretised equations whose hole lies within four grid steps of a line, since they solve the sums and not the integral equations. The closed forms enter only in the final comparison, after we have added the hole contributions to the moments as in~\eqref{eq:tba_c}.

\begin{table}[htbp]
\centering
\footnotesize
\renewcommand{\arraystretch}{1.18}
\setlength{\tabcolsep}{0pt}
\begin{tabular*}{\textwidth}{@{\extracolsep{\fill}}crrrrrr@{}}
\toprule
 & \multicolumn{2}{c}{$c_{\mathrm{TBA}}$} & & \multicolumn{2}{c}{$\Pi_{4,\mathrm{TBA}}$} & \\
\cmidrule(lr){2-3}\cmidrule(lr){5-6}
$s$ & \multicolumn{1}{c}{$\Re$} & \multicolumn{1}{c}{$\Im$} & \multicolumn{1}{c}{$c_{\textit{eff}}$} & \multicolumn{1}{c}{$\Re$} & \multicolumn{1}{c}{$\Im$} & \multicolumn{1}{c}{$\Pi_4$}\\
\midrule
$1/8$ & $0.39964581095$ & $1.6\cdot10^{-15}$ & $0.39964581095$ & $4.86426799\cdot10^{-14}$ & $-5.6\cdot10^{-27}$ & $4.86426799\cdot10^{-14}$\\
$1/4$ & $0.38972147599$ & $2.6\cdot10^{-15}$ & $0.38972147599$ & $1.59314787\cdot10^{-9}$ & $-1.9\cdot10^{-22}$ & $1.59314787\cdot10^{-9}$\\
$3/8$ & $0.33001513182$ & $1.0\cdot10^{-14}$ & $0.33001513182$ & $6.94057631\cdot10^{-7}$ & $-9.7\cdot10^{-20}$ & $6.94057631\cdot10^{-7}$\\
$1/2$ & $0.13989084235$ & $3.1\cdot10^{-14}$ & $0.13989084235$ & $5.06089648\cdot10^{-5}$ & $-6.9\cdot10^{-18}$ & $5.06089648\cdot10^{-5}$\\
$5/8$ & $-0.28196628080$ & $8.5\cdot10^{-14}$ & $-0.28196628080$ & $1.31777875\cdot10^{-3}$ & $-2.0\cdot10^{-16}$ & $1.31777875\cdot10^{-3}$\\
$4/5$ & $-1.35784590121$ & $2.3\cdot10^{-13}$ & $-1.35784590121$ & $3.64580868\cdot10^{-2}$ & $-6.1\cdot10^{-15}$ & $3.64580868\cdot10^{-2}$\\
$1$ & $-2.89178841667$ & $5.0\cdot10^{-13}$ & $-2.89178841667$ & $3.21524923\cdot10^{-1}$ & $-7.5\cdot10^{-14}$ & $3.21524923\cdot10^{-1}$\\
$5/4$ & $-4.03649525904$ & $7.5\cdot10^{-13}$ & $-4.03649525904$ & $5.41870252\cdot10^{-1}$ & $-2.7\cdot10^{-13}$ & $5.41870252\cdot10^{-1}$\\
$3/2$ & $-4.33381803955$ & $9.8\cdot10^{-13}$ & $-4.33381803955$ & $2.15036836\cdot10^{-1}$ & $-3.9\cdot10^{-13}$ & $2.15036836\cdot10^{-1}$\\
$7/4$ & $-4.38757229826$ & $1.1\cdot10^{-12}$ & $-4.38757229826$ & $5.39287230\cdot10^{-2}$ & $-3.9\cdot10^{-13}$ & $5.39287230\cdot10^{-2}$\\
$2$ & $-4.39731848248$ & $9.7\cdot10^{-13}$ & $-4.39731848248$ & $1.30270896\cdot10^{-2}$ & $-3.4\cdot10^{-13}$ & $1.30270896\cdot10^{-2}$\\
$5/2$ & $-4.39980769543$ & $1.1\cdot10^{-12}$ & $-4.39980769543$ & $1.00213448\cdot10^{-3}$ & $-3.6\cdot10^{-13}$ & $1.00213448\cdot10^{-3}$\\
\bottomrule
\end{tabular*}
\caption{The TBA results~\eqref{eq:tba_c} and the WKB periods. The reference values are $c_{\textit{eff}}=c_{\textit{reg}}+c_{\textit{sing}}$ from~\eqref{eq:creg_closed}, continued to $\tau<-1$ as in Result~\ref{res:sing}, and~\eqref{eq:csing}, and $\Pi_4$ from~\eqref{eq:pi4}. The imaginary parts provide a separate check, since no reality condition is imposed.}
\label{tab:tba}
\end{table}

The real parts agree with the WKB values to all digits shown. While $\Re\,c_{\mathrm{TBA}}$ changes sign, $\Re\,\Pi_{4,\mathrm{TBA}}$ stays positive and varies by more than thirteen orders of magnitude.

\section{An affine Gaudin formulation}\label{sec:gaudin}

The scaled equation~\eqref{eq:wkb_eq} has the form that arises in affine $\widehat{\mathfrak{sl}}_2$ Gaudin models~\cite{Feigin:2007mr,Kotousov:2021vih,Gaiotto:2020dhf,Lacroix:2018fhf}. In this section we make the identification explicit, first at the level of the potential and then at the level of the quantum Hamiltonian. The result is a reformulation of the WKB formula~\eqref{eq:ceff_wkb} and not an independent derivation. It gives neither a spectrum nor Bethe equations.

\paragraph{The sites.}
In the coset scaling limit of~\cite[Section~5.1]{Gaiotto:2020dhf} we take six sites $\hat x_i$ with levels $k_i$ and spins $\ell_i$. The three turning points $\hat x_i^3=1$ have $(k_i,\ell_i)=(1,0)$, and the three singular points $\hat x_i^3=1/\tau$ have $(k_i,\ell_i)=(0,-2/3)$, where the spin is $-\mu$. With no Bethe roots the spectral polynomial and the Miura field are
\[
 \mathrm{P}=\prod_i\left(\hat x-\hat x_i\right)^{k_i}=\hat x^3-1\,,\qquad
 v=-\sum_i\frac{\ell_i}{\hat x-\hat x_i}
   =-\frac{2\tau\hat x^2}{1-\tau\hat x^3}\,,\qquad
 v^2+v'=\Delta\mathrm{W}\,.
\]
Equivalently $v=-\mathrm{d}\omega/\mathrm{d}\hat x$ with $\omega=-(2/3)\log(1-\zeta)$ as in~\eqref{eq:U_mu}, so the relation $v^2+v'=\Delta\mathrm{W}$ is the definition of the deformation in the scaled coordinate. The potential $\upepsilon^{-2}\mathrm{P}+v^2+v'$ is that of~\eqref{eq:wkb_eq}, including the coefficients~\eqref{eq:U_near_xstar} of the double and simple poles at each singular point.

\paragraph{The quadratic Hamiltonian.}
On the quantum side we take three vacuum modules of level one and three highest-weight modules of level zero and spin $-2/3$ of the current algebra, with currents $\mathrm{J}^a_{i,n}$, whose central term is $(k_i/2)\,m\,\delta^{ab}\delta_{m+n,0}$, and Sugawara zero modes $\mathrm{L}_0^{(i)}$. We use the quadratic density built from the loop generators in~\cite[Section~5.3, eqs.~(5.11)--(5.13)]{Lacroix:2018fhf}, that is the generating function of the quadratic Hamiltonians without its twisted-derivative term,
\begin{equation}\label{eq:gaudin_S}
\mathcal{S}\left(\hat{x}\right) = \sum_i\frac{\left(k_i+2\right)\,\mathrm{L}_0^{\left(i\right)}}{\left(\hat{x}-\hat{x}_i\right)^2} + \sum_{i<j}\frac{2\,\mathcal{J}_{ij}}{\left(\hat{x}-\hat{x}_i\right)\left(\hat{x}-\hat{x}_j\right)}\,, \qquad
\mathcal{J}_{ij} = \sum_{n\in\mathbb{Z}}\sum_{a=1}^{3}\mathrm{J}^a_{i,-n}\mathrm{J}^a_{j,n}\,,
\end{equation}
where the sums over modes are finite on every state of the modules. On the tensor product $|\Omega\rangle$ of the highest-weight vectors, which the positive modes and the raising operators annihilate, $(k_i+2)\,\mathrm{L}_0^{(i)}$ gives $\ell_i(\ell_i+1)$ and $\mathcal{J}_{ij}$ gives $\ell_i\ell_j$. The eigenvalue of the density is therefore
$\sum_i\ell_i(\ell_i+1)/(\hat x-\hat x_i)^2
+2\sum_{i<j}\ell_i\ell_j/[(\hat x-\hat x_i)(\hat x-\hat x_j)]$.
Since $v=-\sum_i\ell_i/(\hat x-\hat x_i)$, this is exactly $v^2+v'$, so that $\mathcal{S}(\hat{x})|\Omega\rangle = \Delta \mathrm{W}(\hat{x})|\Omega\rangle$.

For sites of nonzero level, integrals of $\mathcal{S}/\sqrt{\mathrm{P}}$ over closed twisted cycles commute, because the commutator of two densities is a twisted total derivative~\cite[Lemma~5.7]{Lacroix:2018fhf}. We have not checked the extension to the three sites of level zero. The integral over the WKB contour is twice the integral over $[1,\infty)$ for integrable terms, so that on the contour of Section~\ref{sec:energy}
\begin{equation}\label{eq:gaudin_c}
\widehat{c} = \frac{2}{5} - \frac{3\mathrm{B}}{2\pi}\int_{\mathrm{WKB}}\frac{\mathcal{S}\left(\hat{x}\right)\,\mathrm{d}\hat{x}}{\sqrt{\hat{x}^3-1}}\,, \qquad
\widehat{c}\,|\Omega\rangle = c_{\textit{eff}}\left(r\right)\,|\Omega\rangle\,,
\end{equation}
by~\eqref{eq:ceff_wkb}. The constant $2/5$ is the contribution of the undeformed oscillator.

\paragraph{Limits of the formulation.}
The modules of level zero and fractional spin lie outside the integrable representations of the compact WZW model. In the language of $\lambda$-opers~\cite{Masoero:2023,Grigorev:2026}, the operator with potential $\lambda\mathrm{P}+v^2+v'$, $\lambda=\upepsilon^{-2}$, is not $\lambda$-monodromy free, since its poles away from the zeros of $\mathrm{P}$ have monodromy of order three for every $\lambda$. Here $\tau$ fixes the ratio $(-\tau)^{-1/3}$ between the moduli of the two groups of sites. Three questions remain open. They are the interpretation of $\tau$ as a physical coupling, a transfer operator whose eigenvalues reproduce the full Stokes data, including $\mathrm{C}$, and a possible relation of $\Pi_4$ to the quartic Hamiltonians of~\cite{Franzini:2022}.

\section{Conclusions}\label{sec:conclusions}

We have studied a cubic oscillator with three regular singular points, which has no centrifugal term at short distance and that of the identity of the Lee--Yang model at large distance. The Symanzik rotation survives the deformation and gives a closed $\mathrm{TQ}$ relation for each spectral determinant. A turn through all the sectors probes the monodromy of the three singular points, whose trace depends on the energy even though these points are fixed in the scaled coordinate.

The first two subleading periods of the Stokes multiplier are explicit, with no hypothesis on its zeros. A centrifugal term that matches the first one would give the second one the opposite sign throughout the interpolation. The TBA equations of Section~\ref{sec:tba} make no reference to the differential equation. Their numerical solution reproduces both periods.

\paragraph{Towards a proof.}
To prove Conjecture~\ref{conj:tba} it would suffice to justify the assumptions of Section~\ref{sec:proof_sketch} and to show that all the solutions with the asymptotics~\eqref{eq:tba_uv} give the same Stokes multiplier and the same periods. An estimate of the remainders of the WKB expansion, uniform in $t$, would help to control the zeros of the five functions. A derivation directly from the exact WKB jump problem with regular singularities~\cite{Ito:2018eon,Ito:2019jio,Ito:2024dtype}, which suggested the form of the integral equations, would also explain the list of paths in Figure~\ref{fig:paths}. For the spectral determinants themselves we have no closed integral equation, because the periodicity that leads to it in the undeformed problem is lost.

\paragraph{Physical interpretation.}
The identification of an integrable quantum field theory whose ground state realises the interpolation is open. Flows between two conformal points have been described by nonlinear integral equations in other settings~\cite{Dorey:2000zb}. For integrable boundary flows, the overlaps of the boundary state are given by differential equations in which the scale plays the role of the spectral parameter~\cite{Lukyanov:2003paperclip,Fateev:2005akns,Lukyanov:2012pillow}, while here the scale enters through the coupling $\tau$, which does not depend on the spectral parameter.

Defects lead to similar structures. Transfer matrices of integrable models with line defects have an ODE/IM description~\cite{Kotousov:2021vih,Gaiotto:2020fdr,Gaiotto:2020dhf,Wu:2021}, and perturbed defects of the Lee--Yang model satisfy functional relations of the same type~\cite{Runkel:2007wd,Bajnok:2013waa,Ambrosino:2026semiring,Ambrosino:2026fusion}. Whether the present deformation belongs to this class is left for future work. The Gaudin formulation of Section~\ref{sec:gaudin} may be a step in this direction. In the ODE/IQFT correspondence for the Fateev model, the trace of the monodromy of the linear problem along a Pochhammer loop around two of the punctures has an asymptotic expansion that gives the eigenvalues of the local integrals of motion~\cite{Bazhanov:2013cua,Bazhanov:2013fuchs}, and connection coefficients between the punctures give the eigenvalues of non-local ones, the reflection operators~\cite{Kotousov:2019refl}.

\paragraph{Extensions.}
Further extensions include excited states, nonzero angular momentum, and the closed forms of Section~\ref{sec:energy} for other exponents $\mu$. The construction is not specific to the cubic oscillator. For an integer power $2\alpha\ge2$ the Symanzik rotation acts as $x\to qx$ and $\tilde{\mathrm{E}}\to q^2\tilde{\mathrm{E}}$ with $q^{2\alpha+2}=1$, so that the choice $\zeta\propto\tilde{\mathrm{E}}x^{2\alpha}$ in~\eqref{eq:U_mu} again leaves $\zeta$ invariant and preserves the rotation. There the local exponents at the singular points are again $\mu$ and $1-\mu$, the exponent $\mu$ fixes the change of the centrifugal term at large $x$, now $l_\infty=2\alpha\mu-1$, and the origin remains a regular point.

\acknowledgments
We are grateful to Roberto Tateo for his invaluable help during the final stages of drafting this manuscript. We thank Stefano Negro and Beno\^it Vicedo for useful discussions on related topics. This work was supported by the CARIPARO Foundation under grant No.~68079.

\paragraph{AI disclosure.}
The author used \texttt{Claude} (\texttt{Anthropic}) and \texttt{ChatGPT} (\texttt{OpenAI}) for drafting and editing the text, for writing the numerical code, and for assistance with analytical derivations and cross-checks. \texttt{Grok} (\texttt{xAI}), \texttt{Gemini} (\texttt{Google}) and \texttt{DeepSeek} were used to referee drafts of the manuscript and to write prompts.

\paragraph{Data availability.}
The data that support the findings of this study and the code that produces them are available from the author upon reasonable request.

\appendix

\section{Proofs of Results~\ref{res:closed}--\ref{res:closure}}\label{app:periods}

This appendix proves the four results of Section~\ref{sec:energy} and that of Section~\ref{sec:fusion}, one by one. For the first three, every term in the expansion of $g$, at small or at large argument, integrates to a Beta function in the variable $u=\hat x^3$, and we first compute this integral. The fourth one follows from the residue theorem, and the fifth one from a product of $2\times2$ matrices.

\paragraph{The constant $2/5$.}
The terms of $\beta_2'$ that do not contain $\Delta\mathrm{W}$ are $-(\beta_1''+\beta_1'^2)/(2\beta_0')$. From $\beta_0'=(\hat x^3-1)^{1/2}$ and $\beta_1'=-\beta_0''/(2\beta_0')$ we find that they are equal to
\begin{equation}\label{eq:beta2_zero}
-\frac{21\,\hat x^4+24\,\hat x}{32\left(\hat x^3-1\right)^{5/2}}
=-\frac{1}{12\,\hat x^2\left(\hat x^3-1\right)^{1/2}}
+\frac{\mathrm d}{\mathrm d\hat x}\,\frac{11\,\hat x^3+4}{48\,\hat x\left(\hat x^3-1\right)^{3/2}}\,,
\end{equation}
as one checks by taking the derivative. The function in the last term vanishes at infinity, and its derivative does not contribute to the integral along the contour. What remains is the term $\Delta\mathrm{W}/(2\beta_0')$ of a centrifugal term with $l(l+1)=-1/6$. By~\eqref{eq:beta_norm} it contributes $(12/5)/6=2/5$ to $-(3\mathrm{B}/\pi)\,\Pi_2$.

\paragraph{The variable $u$.}
With $u=\hat x^3$ one has $\mathrm{d}\hat x=u^{-2/3}\,\mathrm{d}u/3$ and $\Delta\mathrm{W}=u^{-2/3}g(\tau u)$, so that~\eqref{eq:ceff_wkb} becomes
\begin{equation}\label{eq:ceff_u}
c_{\textit{eff}}\left(r\right) = \frac{2}{5} - \frac{\mathrm{B}}{\pi}\int_1^\infty \frac{g\left(\tau u\right)\,\mathrm{d}u}{u^{4/3}\left(u-1\right)^{1/2}}\,.
\end{equation}
The normalisation~\eqref{eq:beta_norm}, which we use throughout, is $(\mathrm{B}/\pi)\,\textbf{B}(5/6,1/2)=12/5$.

\paragraph{The integral of a power.}
The term of order $k$ in the expansion of $g(\tau u)$ gives the integral of $u^{\sigma-1}(u-1)^{-1/2}$ with $\sigma=k-1/3$. For $\sigma<1/2$ this integral converges, and the substitution $u=1/v$ gives
\begin{equation}\label{eq:beta_int}
\int_1^\infty \frac{u^{\sigma-1}\,\mathrm{d}u}{\left(u-1\right)^{1/2}} = \int_0^1 \frac{v^{-\sigma-1/2}\,\mathrm{d}v}{\left(1-v\right)^{1/2}} = \textbf{B}\left(1/2-\sigma,1/2\right) = \frac{\Gamma\left(1/2-\sigma\right)\,\Gamma\left(1/2\right)}{\Gamma\left(1-\sigma\right)}\,.
\end{equation}
For $\sigma>1/2$ it diverges at infinity, and we need its finite part. We cut the integral at $u=\mathrm{L}$ and separate the terms that diverge. Let $\gamma_j$ be the Taylor coefficients of $(1-z)^{-1/2}$, so that $(u-1)^{-1/2}=\sum_{j\ge0}\gamma_j\,u^{-j-1/2}$ for $u>1$. For any integer $n>\sigma-1/2$
\begin{equation}\label{eq:fp_cut}
\int_1^{\mathrm{L}} \frac{u^{\sigma-1}\,\mathrm{d}u}{\left(u-1\right)^{1/2}} = \int_1^{\mathrm{L}} u^{\sigma-1}\left[\frac{1}{\left(u-1\right)^{1/2}}-\sum_{j=0}^{n-1}\frac{\gamma_j}{u^{j+1/2}}\right]\mathrm{d}u + \sum_{j=0}^{n-1}\gamma_j\,\frac{\mathrm{L}^{\sigma-j-1/2}-1}{\sigma-j-1/2}\,.
\end{equation}
The first integral on the right converges as $\mathrm{L}\to\infty$, because its integrand is $\mathcal{O}(u^{\sigma-n-3/2})$. The finite part is the limit of the right-hand side once the powers of $\mathrm{L}$ are dropped. At $\sigma=k-1/3$ none of their exponents vanishes, so that no logarithm of $\mathrm{L}$ appears, and a cutoff on $\hat x$ gives the same finite part as a cutoff on $u$.

As a function of a complex $\sigma$ the finite part is analytic for $\Re\,\sigma<n+1/2$, apart from simple poles at $\sigma=j+1/2$, and for $\Re\,\sigma<1/2$ it is the convergent integral. It is therefore the analytic continuation of~\eqref{eq:beta_int}, and for every integer $k$
\begin{equation}\label{eq:fp_beta}
\mathrm{f.p.}\int_1^\infty \frac{u^{k-4/3}\,\mathrm{d}u}{\left(u-1\right)^{1/2}} = \textbf{B}\left(5/6-k,1/2\right)\,.
\end{equation}

\subsection{The regular contribution}\label{app:res1}

\paragraph{The expansion in powers of $\tau$.}
For $|\zeta|<1$ one has $(1-\zeta)^{-2}=\sum_{k\ge0}(k+1)\,\zeta^k$. The term $k=0$ cancels the constant in $g$, and
\begin{equation}\label{eq:g_small}
g\left(\zeta\right) = 2-\frac{2}{\left(1-\zeta\right)^2} = -2\sum_{k\ge1}\left(k+1\right)\zeta^k\,.
\end{equation}
By definition, the regular part is obtained by inserting this series, with $\zeta=\tau u$, in~\eqref{eq:ceff_u} and taking the finite part of each term. By~\eqref{eq:fp_beta} this gives
\begin{equation}\label{eq:creg_beta}
c_{\textit{reg}}\left(r\right) = \frac{2}{5} + \frac{2\mathrm{B}}{\pi}\sum_{k\ge1}\left(k+1\right)\,\textbf{B}\left(5/6-k,1/2\right)\,\tau^k\,.
\end{equation}

\paragraph{The coefficients.}
We compare each Beta function with the one at $k=0$, which is fixed by the normalisation. The identity $\Gamma(z-k)=(-1)^k\,\Gamma(z)/(1-z)_k$, used at $z=5/6$ and at $z=4/3$, gives
\begin{equation}\label{eq:beta_ratio}
\frac{\textbf{B}\left(5/6-k,1/2\right)}{\textbf{B}\left(5/6,1/2\right)} = \frac{\Gamma\left(5/6-k\right)}{\Gamma\left(5/6\right)}\,\frac{\Gamma\left(4/3\right)}{\Gamma\left(4/3-k\right)} = \frac{\left(-1/3\right)_k}{\left(1/6\right)_k}\,.
\end{equation}
These are the Taylor coefficients $\mathrm{F}_k$ of $\mathrm{F}(\tau)={}_2\mathrm{F}_1(-1/3,1;1/6;\tau)$, because the factor $(1)_k$ of the hypergeometric series cancels the $k!$ in its denominator.

\paragraph{The sum.}
By the normalisation $(2\mathrm{B}/\pi)\,\textbf{B}(5/6,1/2)=24/5$. Since $\mathrm{F}_0=1$,
\begin{equation}\label{eq:creg_sum}
c_{\textit{reg}}\left(r\right) = \frac{2}{5} + \frac{24}{5}\sum_{k\ge1}\left(k+1\right)\mathrm{F}_k\,\tau^k = \frac{2}{5} + \frac{24}{5}\left(\frac{\mathrm d}{\mathrm d\tau}\left[\tau\mathrm{F}\left(\tau\right)\right]-1\right)\,,
\end{equation}
which is~\eqref{eq:creg_closed}. The ratio $\mathrm{F}_{k+1}/\mathrm{F}_k=(k-1/3)/(k+1/6)$ tends to one, so that the series converges for $|\tau|<1$. Since $\mathrm{F}_1=-2$, the term of first order in~\eqref{eq:creg_sum} is $-(96/5)\,\tau$.

\subsection{The singular contribution}\label{app:res2}

The proof has two parts. We first write the regular part as an integral over $[0,1]$, which exists for every value of the coupling. We then compute its difference from $c_{\textit{eff}}$ with a contour integral, to which only the double pole of $g(\tau u)$ contributes.

\paragraph{From $[1,\infty)$ to $[0,1]$.}
For $\sigma>0$ the integral of the same power over $[0,1]$ is
\begin{equation}\label{eq:beta_01}
\int_0^1 \frac{u^{\sigma-1}\,\mathrm{d}u}{\left(1-u\right)^{1/2}} = \textbf{B}\left(\sigma,1/2\right) = \frac{\Gamma\left(\sigma\right)\,\Gamma\left(1/2\right)}{\Gamma\left(\sigma+1/2\right)}\,.
\end{equation}
The products $\Gamma(\sigma)\,\Gamma(1-\sigma)=\pi/\sin\pi\sigma$ and $\Gamma(1/2-\sigma)\,\Gamma(1/2+\sigma)=\pi/\cos\pi\sigma$ give the ratio of the two Beta functions,
\begin{equation}\label{eq:beta_tan}
\frac{\textbf{B}\left(1/2-\sigma,1/2\right)}{\textbf{B}\left(\sigma,1/2\right)} = \frac{\Gamma\left(1/2-\sigma\right)\,\Gamma\left(1/2+\sigma\right)}{\Gamma\left(\sigma\right)\,\Gamma\left(1-\sigma\right)} = \tan\pi\sigma\,.
\end{equation}
At $\sigma=k-1/3$ the tangent is $-\sqrt3$ for every integer $k$. For every $k\ge1$ we then have
\begin{equation}\label{eq:fp_01}
\mathrm{f.p.}\int_1^\infty \frac{u^{k-4/3}\,\mathrm{d}u}{\left(u-1\right)^{1/2}} = -\sqrt3\int_0^1 \frac{u^{k-4/3}\,\mathrm{d}u}{\left(1-u\right)^{1/2}}\,.
\end{equation}
The factor does not depend on $k$, so the whole series can be summed on $[0,1]$. For $|\tau|<1$ the series~\eqref{eq:g_small} at $\zeta=\tau u$, divided by $u$, converges uniformly on this interval, and $u^{-1/3}(1-u)^{-1/2}$ is integrable. The sum can then be exchanged with the integral, and the result is
\begin{equation}\label{eq:creg_u}
c_{\textit{reg}}\left(r\right) = \frac{2}{5} + \frac{\sqrt3\,\mathrm{B}}{\pi}\int_0^1 \frac{g\left(\tau u\right)\,\mathrm{d}u}{u^{4/3}\left(1-u\right)^{1/2}}\,,
\end{equation}
which is~\eqref{eq:creg_int} in the variable $u$.

\paragraph{The continuation in $\tau$.}
Since $g(\zeta)=2\zeta(\zeta-2)/(1-\zeta)^2$, the integrand of~\eqref{eq:creg_u} is singular in $\tau$ only where $\tau u=1$, and for $\tau\in\mathbb{C}\setminus[1,\infty)$ this never happens on $[0,1]$. If $\tau$ varies in a compact subset of this domain, $|1-\tau u|$ is bounded from below, and the integrand is bounded by a multiple of $u^{-1/3}(1-u)^{-1/2}$, which is integrable. The integral is therefore analytic in $\mathbb{C}\setminus[1,\infty)$. It coincides with~\eqref{eq:creg_closed} for $|\tau|<1$ and continues it to the whole negative axis.

\begin{figure}[t]
\centering
\begin{tikzpicture}[font=\small, line cap=round, line join=round, >={Latex[length=5pt,width=4pt]}]
  \begin{scope}
    \draw[black!30] (-3.1,0) -- (3.1,0);
    \draw[black!55, decorate, decoration={zigzag, segment length=3.2pt, amplitude=1.1pt}] (0,0) -- (3.1,0);
    \draw[black!50, densely dashed, marrow=0.5] (3.0,0.2) arc[start angle=4, end angle=176, radius=3.0];
    \draw[pathA, very thick, marrow=0.09, marrow=0.42, marrow=0.63, marrow=0.92]
      (-3.0,0.2) -- (-1.9,0.2) arc[start angle=140, end angle=40, radius=0.26] -- (-0.2,0.2) arc[start angle=135, end angle=45, radius=0.283] -- (1.0,0.2) arc[start angle=135, end angle=45, radius=0.283] -- (3.0,0.2);
    \draw[very thick] (-1.7,0) ++(-0.085,-0.085) -- ++(0.17,0.17) (-1.7,0) ++(-0.085,0.085) -- ++(0.17,-0.17);
    \fill (0,0) circle[radius=0.06] (1.2,0) circle[radius=0.06];
    \node[anchor=north, inner sep=5pt] at (-1.7,0) {$u_*$};
    \node[anchor=north, inner sep=5pt] at (0,0) {$0$};
    \node[anchor=north, inner sep=5pt] at (1.2,0) {$1$};
    \node[anchor=south, inner sep=3pt] at (-0.98,0.3) {$e^{\imath\pi/6}\,\mathrm{J}_-$};
    \node[anchor=south, inner sep=3pt] at (0.6,0.42) {$-\imath\,\mathrm{J}_0$};
    \node[anchor=south, inner sep=3pt] at (2.2,0.2) {$\mathrm{J}_1$};
    \node at (0,-1.35) {Result~\ref{res:sing}};
  \end{scope}
  \begin{scope}[shift={(7.6,0.55)}]
    \draw[black!30] (-1.9,0) -- (1.2,0);
    \draw[black!55, decorate, decoration={zigzag, segment length=3.2pt, amplitude=1.1pt}] (0.55,0) -- (1.95,0);
    \draw[pathA, very thick, marrow=0.17, marrow=0.86] (1.89,-0.16) -- (0.75,-0.16) arc[start angle=-39, end angle=-321, radius=0.255] -- (1.89,0.16);
    \draw[black!50, densely dashed, marrow=0.27, marrow=0.77] (1.89,0.16) arc[start angle=4.8, end angle=355.2, radius=1.9];
    \draw[very thick] (-1.15,0) ++(-0.085,-0.085) -- ++(0.17,0.17) (-1.15,0) ++(-0.085,0.085) -- ++(0.17,-0.17);
    \fill (0.55,0) circle[radius=0.06];
    \draw[fill=white, thick] (-0.25,0) circle[radius=0.06];
    \node[anchor=north, inner sep=5pt] at (-1.15,0) {$u_*$};
    \node[anchor=north, inner sep=5pt] at (-0.25,0) {$0$};
    \node[anchor=north, inner sep=9pt] at (0.62,0) {$1$};
    \node at (0,-2.45) {Result~\ref{res:pi4}};
  \end{scope}
\end{tikzpicture}
\caption{The contours in the plane of $u=\hat x^3$. Left, the path of the proof of Result~\ref{res:sing}, which passes above the double pole $u_*=1/\tau$ and above the points $0$ and $1$, with the contribution of each interval. It can be pushed to infinity in the upper half-plane (dashed line). Right, the contour of the second period, closed by a large circle (dashed line). It encloses the pole $u_*$ of the deformed equation, or the pole at $u=0$ of the centrifugal term (empty circle).}
\label{fig:uplane}
\end{figure}
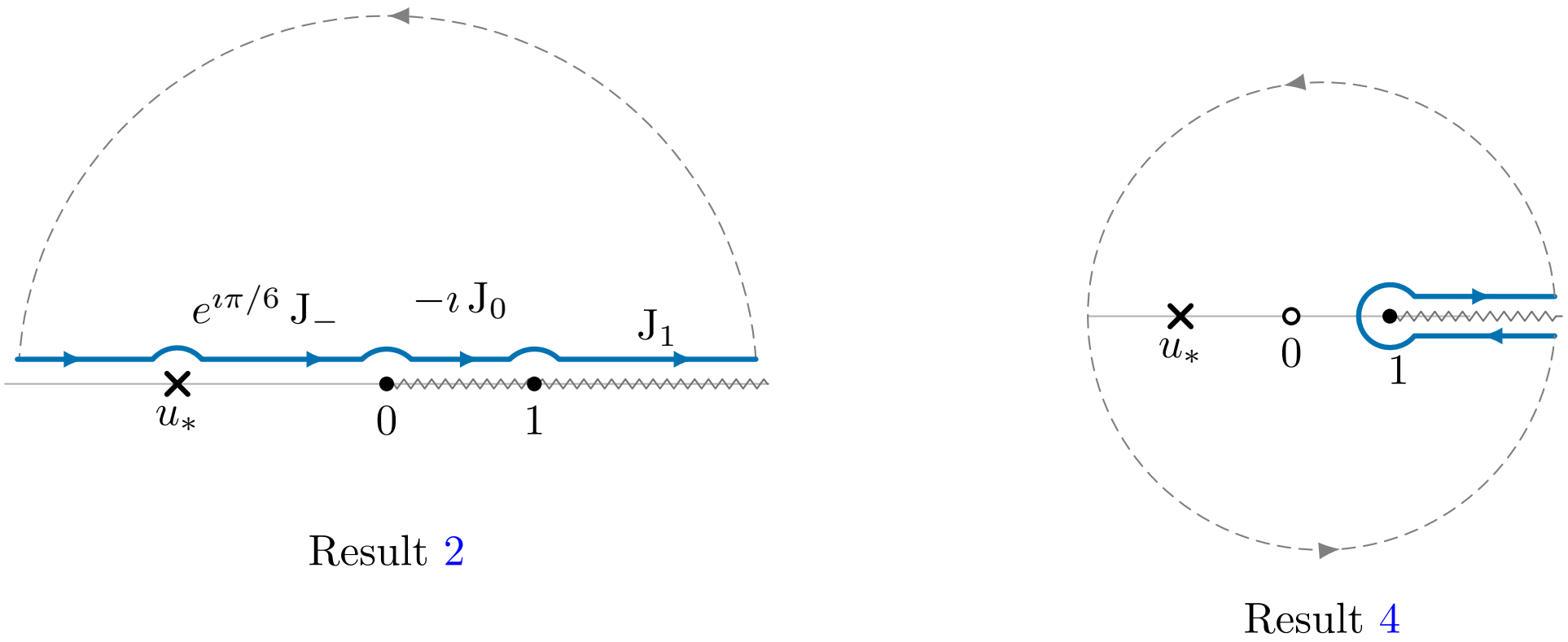

\paragraph{The contour integral.}
Let
\begin{equation}\label{eq:J10}
\mathrm{J}_1=\int_1^\infty \frac{g\left(\tau u\right)\,\mathrm{d}u}{u^{4/3}\left(u-1\right)^{1/2}}\,, \qquad \mathrm{J}_0=\int_0^1 \frac{g\left(\tau u\right)\,\mathrm{d}u}{u^{4/3}\left(1-u\right)^{1/2}}\,.
\end{equation}
By~\eqref{eq:ceff_u} and~\eqref{eq:creg_u} the singular term is
\begin{equation}\label{eq:csing_J}
c_{\textit{sing}}\left(r\right) = c_{\textit{eff}}\left(r\right)-c_{\textit{reg}}\left(r\right) = -\frac{\mathrm{B}}{\pi}\left(\mathrm{J}_1+\sqrt3\,\mathrm{J}_0\right)\,.
\end{equation}
The two integrals are pieces of a single one. The function $\Phi(u)=u^{-4/3}(u-1)^{-1/2}$, positive on $(1,\infty)$, is analytic in the upper half-plane, and the only singularity of $g(\tau u)$ is a double pole at $u_*=1/\tau$, on the negative real axis. We integrate $\Phi(u)\,g(\tau u)$ along the real axis from left to right, passing above $u_*$, $0$ and $1$ (Figure~\ref{fig:uplane}). The integrand is analytic above this path and is $\mathcal{O}(u^{-11/6})$ at infinity, so that the path can be pushed to infinity in the upper half-plane and the integral vanishes. The small arcs around $0$ and $1$ do not contribute, because the integrand is $\mathcal{O}(u^{-1/3})$ at the origin, where $g(\tau u)=\mathcal{O}(u)$, and $\mathcal{O}((u-1)^{-1/2})$ at $u=1$.

The points $0$ and $1$ divide the real axis into three intervals, and the phase of $\Phi$ is constant on each of them. For the negative axis we define
\begin{equation}\label{eq:Jminus}
\phi\left(u\right)=\frac{1}{\left(-u\right)^{4/3}\left(1-u\right)^{1/2}}\,, \qquad \mathrm{J}_-=\int_{-\infty}^0 \phi\left(u\right)g\left(\tau u\right)\,\mathrm{d}u\,,
\end{equation}
where $\phi$ is real and the path passes above $u_*$. The three intervals contribute as follows.
\begin{center}
\renewcommand{\arraystretch}{1.25}
\begin{tabular}{c|ccc}
 & $(-\infty,0)$ & $(0,1)$ & $(1,\infty)$ \\
\hline
$\arg u$ & $\pi$ & $0$ & $0$ \\
$\arg(u-1)$ & $\pi$ & $\pi$ & $0$ \\
\textit{phase of} $\Phi$ & $e^{-4\pi\imath/3-\imath\pi/2}=e^{\imath\pi/6}$ & $e^{-\imath\pi/2}=-\imath$ & $1$ \\
\textit{integral} & $e^{\imath\pi/6}\,\mathrm{J}_-$ & $-\imath\,\mathrm{J}_0$ & $\mathrm{J}_1$
\end{tabular}
\end{center}
Their sum vanishes,
\begin{equation}\label{eq:J_sum}
\mathrm{J}_1-\imath\,\mathrm{J}_0+e^{\imath\pi/6}\,\mathrm{J}_-=0\,.
\end{equation}

\paragraph{The double pole.}
Since $\tau u_*=1$, one has $1-\tau u=-(u-u_*)/u_*$ and
\begin{equation}\label{eq:g_pole}
g\left(\tau u\right) = 2-\frac{2u_*^2}{\left(u-u_*\right)^2}\,.
\end{equation}
The residue of $\phi(u)\,g(\tau u)$ at $u_*$ is then $-2u_*^2\,\phi'(u_*)$. This function is real on the negative axis, so that the integral along a path that passes below $u_*$ is the complex conjugate of $\mathrm{J}_-$. The difference $\bar{\mathrm{J}}_--\mathrm{J}_-$ is the integral along a loop that encircles $u_*$ once counterclockwise, that is $2\pi\imath$ times the residue. Hence
\begin{equation}\label{eq:J_im}
-2\imath\,\Im\,\mathrm{J}_- = -4\pi\imath\,u_*^2\,\phi'\left(u_*\right)\,, \qquad \Im\,\mathrm{J}_- = 2\pi\,u_*^2\,\phi'\left(u_*\right)\,.
\end{equation}

\paragraph{The singular term.}
We multiply~\eqref{eq:J_sum} by $e^{-\imath\pi/6}$ and take the imaginary part. Since $\mathrm{J}_1$ and $\mathrm{J}_0$ are real,
\begin{equation}
-\frac{1}{2}\,\mathrm{J}_1-\frac{\sqrt3}{2}\,\mathrm{J}_0+2\pi\,u_*^2\,\phi'\left(u_*\right)=0\,,
\end{equation}
and with~\eqref{eq:csing_J}
\begin{equation}\label{eq:csing_phi}
\mathrm{J}_1+\sqrt3\,\mathrm{J}_0 = 4\pi\,u_*^2\,\phi'\left(u_*\right)\,, \qquad c_{\textit{sing}}\left(r\right) = -4\mathrm{B}\,u_*^2\,\phi'\left(u_*\right)\,.
\end{equation}
It remains to evaluate the derivative at $u_*=1/\tau$. There
\begin{equation}
\begin{gathered}
\phi\left(u_*\right) = \frac{\left(-\tau\right)^{11/6}}{\left(1-\tau\right)^{1/2}}\,, \\
\frac{\phi'\left(u_*\right)}{\phi\left(u_*\right)} = -\frac{4}{3u_*}+\frac{1}{2\left(1-u_*\right)} = -\frac{4\tau}{3}-\frac{\tau}{2\left(1-\tau\right)} = -\frac{\tau\left(11-8\tau\right)}{6\left(1-\tau\right)}\,,
\end{gathered}
\end{equation}
and since $u_*^2=\tau^{-2}$
\begin{equation}
u_*^2\,\phi'\left(u_*\right) = \frac{\left(-\tau\right)^{5/6}\left(11-8\tau\right)}{6\left(1-\tau\right)^{3/2}}\,.
\end{equation}
Inserted in~\eqref{eq:csing_phi}, this is~\eqref{eq:csing}. The second form of the coefficient $2\mathrm{B}/3$ in the statement follows from the normalisation. Finally, $(-\tau)^{5/6}\propto s^5\propto r^2$ and the other factors are analytic at $\tau=0$, so that $c_{\textit{sing}}$ is $r^2$ times a power series in $\tau\propto r^{12/5}$.

\subsection{The large-\texorpdfstring{$r$}{r} expansion}\label{app:res3}

\paragraph{The expansion in powers of $\tau^{-1}$.}
For $|\zeta|>1$ we expand in powers of $\zeta^{-1}$,
\begin{equation}\label{eq:g_large}
\frac{1}{\left(1-\zeta\right)^2} = \frac{\zeta^{-2}}{\left(1-\zeta^{-1}\right)^2} = \sum_{k\ge2}\left(k-1\right)\zeta^{-k}\,, \qquad g\left(\zeta\right) = 2-2\sum_{k\ge2}\left(k-1\right)\zeta^{-k}\,.
\end{equation}
The sum starts at $k=2$, and there is no term $\zeta^{-1}$. For $\tau<-1$ one has $|\tau u|\ge|\tau|>1$ on the whole range $u\ge1$, so that the series at $\zeta=\tau u$ converges uniformly and~\eqref{eq:ceff_u} can be integrated term by term. All the integrals converge, and no finite part is needed.

\paragraph{The constant term.}
The constant $2$ in $g$ is a centrifugal term with $l_\infty(l_\infty+1)=2$. Together with the $2/5$ of the undeformed equation it gives
\begin{equation}\label{eq:ir_const}
\frac{2}{5}-\frac{2\mathrm{B}}{\pi}\,\textbf{B}\left(5/6,1/2\right) = \frac{2}{5}-\frac{24}{5} = -\frac{22}{5} = \mathfrak c\left(p_\infty\right)\,.
\end{equation}

\paragraph{The other terms.}
The power $u^{-k}$ corresponds to $\sigma=-k-1/3$ in~\eqref{eq:beta_int}. The identity $\Gamma(z+k)=(z)_k\,\Gamma(z)$ gives
\begin{equation}\label{eq:beta_ir}
\int_1^\infty \frac{u^{-k-4/3}\,\mathrm{d}u}{\left(u-1\right)^{1/2}} = \textbf{B}\left(5/6+k,1/2\right) = \frac{\left(5/6\right)_k}{\left(4/3\right)_k}\,\textbf{B}\left(5/6,1/2\right)\,.
\end{equation}
The coefficient of $\tau^{-k}$ in $c_{\textit{eff}}$ is then
\begin{equation}
\frac{2\mathrm{B}}{\pi}\left(k-1\right)\textbf{B}\left(5/6+k,1/2\right) = \frac{24}{5}\left(k-1\right)\frac{\left(5/6\right)_k}{\left(4/3\right)_k}\,, \qquad k\ge2\,,
\end{equation}
and the sum over $k$, added to~\eqref{eq:ir_const}, is~\eqref{eq:ceff_ir}. The first coefficient is
\begin{equation}
\frac{24}{5}\,\frac{\left(5/6\right)\left(11/6\right)}{\left(4/3\right)\left(7/3\right)} = \frac{24}{5}\cdot\frac{55}{112} = \frac{33}{14}\,.
\end{equation}
As $r\to\infty$ one has $\tau\to-\infty$, and only the constant term survives.

\subsection{The second WKB period}\label{app:res4}

The contour of~\eqref{eq:periods} stays away from the turning point, and in the variable $u$ the integrand of $\Pi_4$ has no cut other than $[1,\infty)$. The period is therefore a sum of residues. We first express the integrand in terms of $\beta_2'$, then open the contour, and finally compute the residues in the two cases of the statement.

\paragraph{The differentials.}
With $\beta_0'=(\hat x^3-1)^{1/2}$ one has
\begin{equation}\label{eq:beta1}
\beta_1' = -\frac{\beta_0''}{2\beta_0'} = -\frac{3\,\hat x^2}{4\left(\hat x^3-1\right)}\,, \qquad \beta_1''+\beta_1'^2 = \frac{21\,\hat x^4+24\,\hat x}{16\left(\hat x^3-1\right)^2}\,.
\end{equation}
Inserted in $\beta_2'=(\Delta\mathrm{W}-\beta_1''-\beta_1'^2)/(2\beta_0')$, this gives
\begin{equation}\label{eq:beta2_N}
\beta_2' = \frac{\textbf{N}\left(u\right)}{32\,\hat{x}^2\left(u-1\right)^{5/2}}\,, \qquad \textbf{N}\left(u\right) = 16\,\hat{x}^2\Delta \mathrm{W}\,\left(u-1\right)^2-21u^2-24u\,,
\end{equation}
where $\hat x^2\Delta\mathrm{W}$ is $g(\tau u)$ for the deformation and $l(l+1)$ for the centrifugal term. The next two orders of~\eqref{eq:wkb_eq} in $\upepsilon$ give
\begin{equation}\label{eq:beta_rec}
2\beta_0'\beta_3' = -\beta_2''-2\beta_1'\beta_2'\,, \qquad 2\beta_0'\beta_4' = -\beta_3''-2\beta_1'\beta_3'-\beta_2'^2\,.
\end{equation}
Since $2\beta_1'=-\beta_0''/\beta_0'$, one has $\beta_n''+2\beta_1'\beta_n'=\beta_0'\,(\beta_n'/\beta_0')'$ for every $n$, and therefore
\begin{equation}\label{eq:beta34}
\beta_3' = -\frac{1}{2}\left(\frac{\beta_2'}{\beta_0'}\right)'\,, \qquad \beta_4' = -\frac{1}{2}\left(\frac{\beta_3'}{\beta_0'}\right)'-\frac{\beta_2'^2}{2\beta_0'}\,.
\end{equation}
The ratio $\beta_2'/\beta_0'=\textbf{N}/(32\,\hat x^2(u-1)^3)$ is a rational function of $\hat x$ and is $\mathcal{O}(\hat x^{-5})$ at infinity, while $\beta_3'/\beta_0'$ is $\mathcal{O}(\hat x^{-15/2})$. The contour starts and ends at infinity, where both vanish, so that the two derivatives integrate to zero. Hence $\Pi_3=0$, and only the last term of $\beta_4'$ contributes to $\Pi_4$.

\paragraph{The contour.}
With $\mathrm{d}\hat x=u^{-2/3}\,\mathrm{d}u/3$ the fractional powers of $u$ cancel, and
\begin{equation}\label{eq:pi4_int}
\Pi_4 = -\frac{1}{2}\int_{\mathrm{WKB}} \frac{\beta_2'^2}{\beta_0'}\,\mathrm{d}\hat x = -\frac{1}{6144}\int_{\mathrm{WKB}} \frac{\textbf{N}\left(u\right)^2\,\mathrm{d}u}{u^2\left(u-1\right)^{11/2}}\,.
\end{equation}
In the $u$-plane the contour encircles the cut $[1,\infty)$ as in Figure~\ref{fig:keyhole}. Outside the cut the integrand has only poles, and it is $\mathcal{O}(u^{-7/2})$ at infinity. We close the contour with a large circle, which does not contribute (Figure~\ref{fig:uplane}). The closed contour runs once counterclockwise around the region outside the cut, and the integral is $2\pi\imath$ times the sum of the residues in this region. The root $(u-1)^{1/2}$ is positive on the upper side of the cut, and its continuation to this region is $\imath\,(1-u)^{1/2}$, with $(1-u)^{1/2}>0$ for $u<1$. Since $\imath^{-11}=\imath$,
\begin{equation}\label{eq:pi4_res}
\Pi_4 = \frac{\pi}{3072}\,\sum_{\textit{poles}}\,\mathrm{Res}\,\frac{\textbf{N}\left(u\right)^2}{u^2\left(1-u\right)^{11/2}}\,.
\end{equation}

\paragraph{The centrifugal term.}
Let $\Lambda=l(l+1)$. Then $\textbf{N}(u)$ is a polynomial, with $\textbf{N}(0)=16\Lambda$ and $\textbf{N}'(0)=-32\Lambda-24$, and the only pole is the double pole at $u=0$. Its residue is
\begin{equation}\label{eq:res_cent}
\frac{\mathrm d}{\mathrm du}\,\frac{\textbf{N}\left(u\right)^2}{\left(1-u\right)^{11/2}}\,\bigg|_{u=0} = 2\,\textbf{N}\left(0\right)\textbf{N}'\left(0\right)+\frac{11}{2}\,\textbf{N}\left(0\right)^2 = 384\,\Lambda\left(\Lambda-2\right)\,,
\end{equation}
so that $\Pi_4=\pi\Lambda(\Lambda-2)/8$. Since $\Lambda-2=(l-1)(l+2)=10h$, this gives the two forms of~\eqref{eq:pi4_cent}.

\paragraph{The deformed problem.}
Here $g(0)=0$ implies $\textbf{N}(0)=0$. There is then no pole at $u=0$, and the only one is at $u_*=1/\tau$. By~\eqref{eq:g_pole}
\begin{equation}\label{eq:N_pole}
\textbf{N}\left(u\right) = \textbf{N}_\infty\left(u\right)-\frac{32\,u_*^2\left(u-1\right)^2}{\left(u-u_*\right)^2}\,, \qquad \textbf{N}_\infty\left(u\right) = 11u^2-88u+32\,,
\end{equation}
where $\textbf{N}_\infty$ is the polynomial of the centrifugal term with $\Lambda=2$. In $\textbf{N}^2$ the cross term has a double pole, and the square of the second term has a pole of order four. Their residues are
\begin{equation}\label{eq:res_def}
\begin{aligned}
-64\,u_*^2\,\frac{\mathrm d}{\mathrm du}\,\frac{\textbf{N}_\infty\left(u\right)}{u^2\left(1-u\right)^{7/2}}\,\bigg|_{u=u_*} &= 32\,\frac{128-528\,u_*+792\,u_*^2-77\,u_*^3}{u_*\left(1-u_*\right)^{9/2}}\,, \\[1ex]
\frac{512}{3}\,u_*^4\,\frac{\mathrm d^3}{\mathrm du^3}\,\frac{1}{u^2\left(1-u\right)^{3/2}}\,\bigg|_{u=u_*} &= -32\,\frac{128-528\,u_*+792\,u_*^2-462\,u_*^3}{u_*\left(1-u_*\right)^{9/2}}\,.
\end{aligned}
\end{equation}
For the second one we have used the Leibniz rule,
\begin{equation}
\frac{\mathrm d^3}{\mathrm du^3}\,\frac{1}{u^2\left(1-u\right)^{3/2}}=\frac{-24\left(1-u\right)^3+27\,u\left(1-u\right)^2-\frac{45}{2}\,u^2\left(1-u\right)+\frac{105}{8}\,u^3}{u^5\left(1-u\right)^{9/2}}\,.
\end{equation}
In the sum of the two residues only the cubic terms survive, and~\eqref{eq:pi4_res} becomes
\begin{equation}\label{eq:pi4_ustar}
\Pi_4 = \frac{\pi}{3072}\,\frac{32\cdot385\,u_*^2}{\left(1-u_*\right)^{9/2}} = \frac{385\pi}{96}\,\frac{u_*^2}{\left(1-u_*\right)^{9/2}}\,.
\end{equation}
Since $u_*=1/\tau$ and $1-u_*=(1-\tau)/(-\tau)$, this is~\eqref{eq:pi4}.

An expansion of the integrand in powers of $\tau$ misses this pole. Because $g(0)=0$, each coefficient in the expansion of $\textbf{N}^2$ is $u^2$ times a polynomial, and the integral becomes one of half-integer powers of $u-1$, whose finite part vanishes.

\subsection{Closure of the fusion relations}\label{app:res5}

The proof is a computation with the matrices $\mathcal{L}_k$ of~\eqref{eq:sector_rec}. It uses only two facts. Every $\mathcal{L}_k$ has determinant one, and five of them complete one turn around the singular points. No function is divided by another, so that the relations hold also at the zeros of $\mathrm{T}_n$.

\paragraph{The periodicity.}
The shift $\vartheta\to\vartheta+2\imath\vartheta_c$ leaves the equation and the normalisation of $\chi$ at infinity unchanged, and $\mathrm{T}$ is determined by the solutions at large $|x|$ only, where the positions of the singular points play no role. Hence $\mathrm{T}$ has period $2\imath\vartheta_c$, and $\mathrm{T}^{(k+5)}=\mathrm{T}^{(k)}$ because $5\nu=4\vartheta_c$. For the spectral determinants we must also follow the path to the origin.

\paragraph{The product of the first $n$ matrices.}
The fused multipliers~\eqref{eq:fusion_def} are the entries of this product,
\begin{equation}\label{eq:matrix_product}
\mathcal{L}_{n-1}\cdots\mathcal{L}_1\,\mathcal{L}_0=\begin{pmatrix}\mathrm{T}_n&-\mathrm{T}_{n-1}^{(1)}\\[4pt] \mathrm{T}_{n-1}&-\mathrm{T}_{n-2}^{(1)}\end{pmatrix}\,.
\end{equation}
For $n=1$ the right-hand side is $\mathcal{L}_0$, because $\mathrm{T}_1=\mathrm{T}^{(0)}$, $\mathrm{T}_0=1$ and $\mathrm{T}_{-1}=0$. We assume~\eqref{eq:matrix_product} for $n$ and multiply it by $\mathcal{L}_n$ from the left. The old first row becomes the second one. The entries of the new first row are
\begin{equation}
\mathrm{T}^{(n)}\,\mathrm{T}_n-\mathrm{T}_{n-1}=\mathrm{T}_{n+1}\,,\qquad
-\mathrm{T}^{(n)}\,\mathrm{T}_{n-1}^{(1)}+\mathrm{T}_{n-2}^{(1)}=-\mathrm{T}_n^{(1)}\,,
\end{equation}
by the recurrence in~\eqref{eq:fusion_def} and by the same recurrence with $n-1$ in the place of $n$ and $\vartheta$ shifted by $\imath\nu$. This is~\eqref{eq:matrix_product} for $n+1$.

\paragraph{The first three relations.}
The product of $n+1$ matrices has determinant one, and by~\eqref{eq:matrix_product}
\begin{equation}\label{eq:fusion_n}
\mathrm{T}_n\,\mathrm{T}_n^{(1)}-\mathrm{T}_{n+1}\,\mathrm{T}_{n-1}^{(1)}=1\,.
\end{equation}
For $n=1,2,3$ these are the first three relations in~\eqref{eq:closedT}. For $n=4$ the relation contains $\mathrm{T}_5$, which we find from the trace of $\mathcal{L}$.

\paragraph{One turn.}
By definition
\begin{equation}
\chi_{k+5}(x|\vartheta)=q^{5/2}\,q^{k/2}\,\chi\left(q^{-5}\,q^{-k}x\,|\,\vartheta+\imath k\nu+5\imath\nu\right)\,.
\end{equation}
There are three changes with respect to $\chi_k$. The prefactor is $q^{5/2}=e^{\imath\pi}=-1$. The argument is multiplied by $q^{-5}=e^{-2\pi\imath}$, that is, it goes once clockwise around the origin. The shift $5\imath\nu=4\imath\vartheta_c$ is twice the period, and leaves $\chi$ unchanged at large $|x|$. Hence $\chi_{k+5}(x)=-\chi_k(e^{-2\pi\imath}x)$, and~\eqref{eq:five_steps} says that
\begin{equation}
\begin{pmatrix}\chi_0\\ \chi_{-1}\end{pmatrix}\left(e^{-2\pi\imath}x\right)=-\mathcal{L}\begin{pmatrix}\chi_0\\ \chi_{-1}\end{pmatrix}\left(x\right)\,.
\end{equation}
The rows of $-\mathcal{L}$ are the coefficients of the two continued solutions in the basis of $\chi_0$ and $\chi_{-1}$. This is the matrix of the total monodromy, and its trace is $\mathrm{C}$.

\paragraph{The fourth relation.}
By~\eqref{eq:matrix_product} with $n=5$ the trace of $\mathcal{L}$ is $\mathrm{T}_5-\mathrm{T}_3^{(1)}$, and by~\eqref{eq:C_def} it is $-\mathrm{C}$. Hence $\mathrm{T}_5=\mathrm{T}_3^{(1)}-\mathrm{C}$, and~\eqref{eq:fusion_n} with $n=4$ gives
\begin{equation}
\mathrm{T}_4\,\mathrm{T}_4^{(1)}=1+\mathrm{T}_5\,\mathrm{T}_3^{(1)}=1-\mathrm{C}\,\mathrm{T}_3^{(1)}+\left(\mathrm{T}_3^{(1)}\right)^2\,.
\end{equation}

\paragraph{The polynomial.}
The recurrence in~\eqref{eq:fusion_def} gives
\begin{equation}
\begin{aligned}
\mathrm{T}_5&=\mathrm{T}^{(0)}\mathrm{T}^{(1)}\mathrm{T}^{(2)}\mathrm{T}^{(3)}\mathrm{T}^{(4)}-\mathrm{T}^{(0)}\mathrm{T}^{(1)}\mathrm{T}^{(2)}-\mathrm{T}^{(0)}\mathrm{T}^{(1)}\mathrm{T}^{(4)}\\
&\quad-\mathrm{T}^{(0)}\mathrm{T}^{(3)}\mathrm{T}^{(4)}-\mathrm{T}^{(2)}\mathrm{T}^{(3)}\mathrm{T}^{(4)}+\mathrm{T}^{(0)}+\mathrm{T}^{(2)}+\mathrm{T}^{(4)}\,,\\
\mathrm{T}_3^{(1)}&=\mathrm{T}^{(1)}\mathrm{T}^{(2)}\mathrm{T}^{(3)}-\mathrm{T}^{(1)}-\mathrm{T}^{(3)}\,.
\end{aligned}
\end{equation}
In the difference $\mathrm{C}=\mathrm{T}_3^{(1)}-\mathrm{T}_5$ the product of the five values has a minus sign, the cubic terms are the five products of three consecutive factors on a circle, and the linear terms are all the five values. This is~\eqref{eq:C_explicit}.

\paragraph{The invariance.}
The shift $\vartheta\to\vartheta+\imath\nu$ changes $\mathcal{L}_k$ into $\mathcal{L}_{k+1}$, and $\mathcal{L}_5=\mathcal{L}_0$ by the periodicity. It therefore changes $\mathcal{L}$ into
\begin{equation}
\mathcal{L}_0\,\mathcal{L}_4\,\mathcal{L}_3\,\mathcal{L}_2\,\mathcal{L}_1=\mathcal{L}_0\,\mathcal{L}\,\mathcal{L}_0^{-1}\,,
\end{equation}
which has the same trace. The shift by the period $2\imath\vartheta_c$ does not change the trace either. Since $2\vartheta_c-2\nu=\pi/3$, the trace is invariant under $\vartheta\to\vartheta+\imath\pi/3$. A function with this period depends only on $e^{6\vartheta}$, that is on $\mathrm{E}^5$, because $5\kappa=6$. This completes the proof.

\paragraph{More than five steps.}
The functions $\mathrm{T}_n$ with $n\ge5$ contain nothing new. Every five steps multiply the product~\eqref{eq:matrix_product} by one more matrix with determinant $1$ and trace $-\mathrm{C}$. By the Cayley--Hamilton theorem its square is $-\mathrm{C}$ times the matrix minus the identity, and the first diagonal entry gives
\begin{equation}
\mathrm{T}_{n+10}+\mathrm{C}\,\mathrm{T}_{n+5}+\mathrm{T}_n=0\,.
\end{equation}

\paragraph{Non-periodicity of the spectral determinants.}
Fix $t>0$ and write $\Delta=2\imath\vartheta_c$. By~\eqref{eq:trace_E10} and~\eqref{eq:trace_ck} the trace $\mathrm{C}$ depends on the energy, so~\eqref{eq:C_explicit} implies that $\mathrm{T}$ is nonconstant. If either determinant had a nonzero period, it would also be a period of $\mathrm{T}$ by~\eqref{eq:TQ_closed}. The periods of a nonconstant entire function are commensurate. Hence $3n\Delta$ would be a period of that determinant for some integer $n\ge1$.

By~\eqref{eq:singular_points} a shift by $3\Delta$ rotates the three singular points through $2\pi$. The path to the origin acquires one turn around them, while the normalisations at both ends remain unchanged. The two opposite shifts thus act by mutually inverse monodromies. Taking the Wronskian with $\psi_\pm$ and using the Cayley--Hamilton theorem gives
\[
\mathrm{Q}_\pm\left(\vartheta+3n\Delta\right)+\mathrm{Q}_\pm\left(\vartheta-3n\Delta\right)
=\operatorname{tr}\left[(-\mathcal{L})^n\right]\mathrm{Q}_\pm\left(\vartheta\right)\,.
\]
Neither determinant vanishes identically by~\eqref{eq:qW}. Periodicity would therefore force the trace on the right to be identically two. This is impossible because it is a polynomial of degree $n$ in the nonconstant function $\mathrm{C}$.

\paragraph{The undeformed case.}
Without the singular points the solutions are single-valued, so that $\chi_{k+5}=-\chi_k$ and $\mathcal{L}=-1$. We insert this in~\eqref{eq:fusion_def},
\begin{equation}
\begin{aligned}
\mathrm{T}_4&=\frac{\mathrm{W}[\chi_{-1},\chi_4]}{2\imath}=-\frac{\mathrm{W}[\chi_{-1},\chi_{-1}]}{2\imath}=0\,,\\
\mathrm{T}_3&=\frac{\mathrm{W}[\chi_{-1},\chi_3]}{2\imath}=-\frac{\mathrm{W}[\chi_{-1},\chi_{-2}]}{2\imath}=1\,,\\
\mathrm{T}_2&=\frac{\mathrm{W}[\chi_{-1},\chi_2]}{2\imath}=-\frac{\mathrm{W}[\chi_{-1},\chi_{-3}]}{2\imath}=\mathrm{T}^{(-2)}=\mathrm{T}^{(3)}\,.
\end{aligned}
\end{equation}
In the last line we have used $\mathrm{W}[\chi_{k-1},\chi_{k+1}]=2\imath\,\mathrm{T}^{(k)}$ with $k=-2$, and the periodicity. With $\mathrm{C}=2$ the first two relations in~\eqref{eq:closedT} both become $\mathrm{T}\,\mathrm{T}^{(1)}=1+\mathrm{T}^{(3)}$, up to a shift, the third one is $1=1$, and the fourth one is $0=1-2+1$. The condition $\mathrm{C}=2$ alone is not sufficient for this reduction, because a matrix with trace $2$ and determinant $1$ need not be the identity.

\section{The total monodromy at small energy}\label{app:fusion}

This appendix finds the trace $\mathrm{C}$ of Result~\ref{res:closure} at small energy and shows that it depends on the energy. We write the equation in a coordinate where the singular points are fixed and the energy multiplies a small perturbation. Without the perturbation the equation has elementary solutions, which return to themselves after one turn around the three singular points. We then follow one turn order by order in the perturbation. The first two orders give nothing. The third one gives a matrix that we find explicitly, and the determinant of this matrix gives the trace.

\paragraph{The small parameter.}
The singular points are at $x^3=-\mathrm{E}/t$, and at small energy they are close to the origin. We set $x=(\mathrm{E}/t)^{1/3}\,y$, so that they are at $y^3=-1$. In~\eqref{eq:schrodinger} one then has $\zeta=-y^3$ and $x^3-\mathrm{E}=\mathrm{E}\,(y^3/t-1)$. We multiply the equation by $(\mathrm{E}/t)^{2/3}$ and find
\begin{equation}\label{eq:small_E_eq}
\psi''=\left[\frac{2}{y^2}\left(1-\frac{1}{\left(1+y^3\right)^2}\right)+\delta\,v\right]\psi\,,\qquad \delta=\frac{\mathrm{E}^{5/3}}{t^{2/3}}\,,\qquad v=\frac{y^3}{t}-1\,,
\end{equation}
where the derivatives are with respect to $y$. The energy appears only in $\delta$, which is small.

\paragraph{Zero energy.}
At $\delta=0$ one solution is the function $e^{-\omega}=(1-\zeta)^{2/3}$ of~\eqref{eq:U_mu}. Its product with the integral of its inverse square is a second solution, with unit Wronskian,
\begin{equation}\label{eq:f12}
f_1=\left(1+y^3\right)^{2/3}\,,\qquad f_2=f_1\int\frac{\mathrm dy}{f_1^2}=y\left(1+y^3\right)^{1/3}\,,\qquad f_1f_2'-f_1'f_2=1\,.
\end{equation}
The integral is elementary, because the derivative of $y\,(1+y^3)^{-1/3}$ is $(1+y^3)^{-4/3}$. A turn around one singular point multiplies $f_1$ by $e^{4\pi\imath/3}$ and $f_2$ by $e^{2\pi\imath/3}$, and a turn around all three of them multiplies both by one. The same is clear from their form at $|y|>1$,
\begin{equation}\label{eq:f12_out}
f_1=y^2\left(1+y^{-3}\right)^{2/3}\,,\qquad f_2=y^2\left(1+y^{-3}\right)^{1/3}\,,
\end{equation}
where the binomial series contain only integer powers of $y$. At $\delta=0$ the total monodromy is therefore the identity, and $\mathrm{C}=2$.

\paragraph{The equation for the coefficients.}
For $\delta\neq0$ we write $\psi=a\,f_1+b\,f_2$, where $a$ and $b$ are functions of $y$ such that $a'f_1+b'f_2=0$. The equation~\eqref{eq:small_E_eq} then becomes $a'f_1'+b'f_2'=\delta\,v\,\psi$. These are two linear conditions on $a'$ and $b'$. Since the Wronskian is one, the solution is $a'=-\delta\,v\,f_2\,\psi$ and $b'=\delta\,v\,f_1\,\psi$, that is
\begin{equation}\label{eq:ab_eq}
\frac{\mathrm d}{\mathrm dy}\begin{pmatrix}a\\ b\end{pmatrix}=\delta\,\mathcal{A}\begin{pmatrix}a\\ b\end{pmatrix}\,,\qquad
\mathcal{A}=v\begin{pmatrix}-f_1f_2&-f_2^2\\ f_1^2&f_1f_2\end{pmatrix}\,.
\end{equation}
The functions $f_1$ and $f_2$ return to themselves after one turn along a circle with $|y|>1$. The total monodromy is therefore the change of the vector $(a,b)$ in this turn.

\paragraph{One turn, order by order.}
We look for a matrix solution of~\eqref{eq:ab_eq} of the form $1+\delta\,\mathcal{P}_1+\delta^2\mathcal{P}_2+\delta^3\mathcal{P}_3+\dots$, where $\mathcal{P}_1'=\mathcal{A}$ and $\mathcal{P}_{n+1}'=\mathcal{A}\,\mathcal{P}_n$. For $|y|>1$ the products $f_1^2$, $f_1f_2$ and $f_2^2$ are $y^4$ times powers of $1+y^{-3}$, and $v=y^3\,(t^{-1}-y^{-3})$. The entries of $\mathcal{A}$ are therefore series in the powers $y^{7-3n}$ with $n=0,1,2,\dots$, and we integrate them term by term, with no additive constants. Then $\mathcal{P}_1$ contains only the powers $y^{8-3n}$ and $\mathcal{P}_2$ only the powers $y^{16-3n}$. There are no logarithms, because $8$ and $16$ are not multiples of three, and $\mathcal{P}_1$ and $\mathcal{P}_2$ return to themselves after one turn. At the third order $\mathcal{P}_3'=\mathcal{A}\,\mathcal{P}_2$ contains the powers $y^{23-3n}$, and for $n=8$ this is $y^{-1}$. Its primitive is $\log y$, which grows by $2\pi\imath$ in a counterclockwise turn. The matrix solution is then multiplied, on the right, by
\begin{equation}\label{eq:M_third}
1+2\pi\imath\,\delta^3\,\mathcal{R}+\mathcal{O}\left(\delta^4\right)\,,\qquad
\mathcal{R}=\left[\mathcal{A}\,\mathcal{P}_2\right]_{-1}\,,
\end{equation}
where $[\,\cdot\,]_{-1}$ is the coefficient of $y^{-1}$.

\paragraph{The matrix $\mathcal{R}$.}
The derivative of a series in powers of $y$ has no term $y^{-1}$, so that inside the bracket we can integrate by parts. Since $\mathcal{A}=\mathcal{P}_1'$ and $\mathcal{P}_2'=\mathcal{A}\,\mathcal{P}_1$, we find
\begin{equation}\label{eq:R_parts}
\mathcal{R}=\left[\mathcal{P}_1'\,\mathcal{P}_2\right]_{-1}=-\left[\mathcal{P}_1\,\mathcal{P}_2'\right]_{-1}=-\left[\mathcal{P}_1\,\mathcal{P}_1'\,\mathcal{P}_1\right]_{-1}\,,
\end{equation}
and only the first order is needed. With $w=1+y^3$ one has $f_1f_2=yw$, $f_2^2=y^2w^{2/3}$ and $f_1^2=w^{4/3}$, and the primitives of the entries of $\mathcal{A}$ are
\begin{equation}\label{eq:P1_entries}
\begin{gathered}
\mathcal{P}_1=\begin{pmatrix}-\Phi_1&-\Phi_2\\ \Phi_3&\Phi_1\end{pmatrix}\,,\qquad
\Phi_1=\frac{y^8}{8t}+\frac{1-t}{5t}\,y^5-\frac{y^2}{2}\,,\qquad
\Phi_2=\frac{w^{8/3}}{8t}-\frac{1+t}{5t}\,w^{5/3}\,,\\
\Phi_3=\frac{y\,w^{7/3}}{8t}-\frac{1+8t}{8t}\,\Psi\,,\qquad
\Psi=\sum_{n\ge0}\binom{4/3}{n}\frac{y^{5-3n}}{5-3n}\,,
\end{gathered}
\end{equation}
where $\Psi$ is the primitive of $w^{4/3}$. The matrix~\eqref{eq:R_parts} has zero trace, and one more integration by parts gives its entries
\begin{equation}\label{eq:rho_res}
\begin{gathered}
\mathcal{R}=\begin{pmatrix}\rho_1&\rho_2\\ \rho_3&-\rho_1\end{pmatrix}\,,\qquad
\rho_1=2\left[\Phi_1'\,\Phi_2\,\Phi_3\right]_{-1}\,,\\
\rho_2=-\left[\Phi_2^2\,\Phi_3'+2\,\Phi_1^2\,\Phi_2'\right]_{-1}\,,\qquad
\rho_3=2\left[\Phi_1^2\,\Phi_3'-\Phi_2\,\Phi_3\,\Phi_3'\right]_{-1}\,.
\end{gathered}
\end{equation}

\paragraph{The entries.}
Each of them is a finite sum of binomial coefficients. For $t\to\infty$ one has $v=-1$, and $\Phi_1$, $\Phi_2$ and $\Phi_3$ reduce to $-y^5/5-y^2/2$, $-w^{5/3}/5$ and $-\Psi$. Then
\begin{equation}\label{eq:rho_lead}
\begin{aligned}
\rho_1&=-\frac25\left[y\,w^{8/3}\,\Psi\right]_{-1}=-\frac25\sum_{n=0}^{5}\frac{1}{5-3n}\binom{8/3}{5-n}\binom{4/3}{n}=\frac{8}{175}\,,\\
\rho_2&=\frac{1}{25}\binom{14/3}{5}+2\left[\frac14\binom{2/3}{3}+\frac15\binom{2/3}{4}+\frac{1}{25}\binom{2/3}{5}\right]=\frac{64}{2025}\,,\\
\rho_3&=-2\left[\frac14\binom{4/3}{3}+\frac15\binom{4/3}{4}+\frac{1}{25}\binom{4/3}{5}\right]\\
&\quad-\frac25\sum_{n=0}^{3}\frac{1}{3n+1}\binom{3}{n}\binom{4/3}{n+2}=-\frac{848}{14175}\,.
\end{aligned}
\end{equation}
For finite $t$ the entries are polynomials of degree three in $t^{-1}$, whose coefficients are sums of the same kind. We collect them in a table, with one row for each power of $t$,
\begin{equation}\label{eq:R_entries}
\renewcommand{\arraystretch}{1.4}
\setlength{\arraycolsep}{9pt}
\begin{array}{c|ccc}
 & \rho_1 & \rho_2 & \rho_3\\\hline
1 & 8/175 & 64/2025 & -848/14175\\
t^{-1} & 6/175 & 56/2025 & -106/2835\\
t^{-2} & 69/9100 & 119/16200 & -8563/1474200\\
t^{-3} & 73/145600 & 5779/10497600 & -215281/955281600
\end{array}
\end{equation}

\paragraph{The trace.}
The matrix~\eqref{eq:M_third} is the total monodromy in another basis, so that its determinant is one and its trace is $\mathrm{C}$. For a $2\times2$ matrix with these properties the determinant of the difference from the identity is $1-\mathrm{C}+1=2-\mathrm{C}$. This determinant is quadratic in the difference, which starts at order $\delta^3$. The matrix at order $\delta^3$ is therefore enough to find the trace at order $\delta^6=\mathrm{E}^{10}/t^4$,
\begin{equation}\label{eq:trace_det}
2-\mathrm{C}=\left(2\pi\imath\,\delta^3\right)^2\det\mathcal{R}+\dots
=4\pi^2\,\frac{\mathrm{E}^{10}}{t^4}\left(\rho_1^2+\rho_2\,\rho_3\right)+\mathcal{O}\left(\mathrm{E}^{15}\right)\,.
\end{equation}
The next term is of order $\mathrm{E}^{15}$, because by Result~\ref{res:closure} the trace is a function of $\mathrm{E}^5$. The first row of the table gives $(8/175)^2-(64/2025)\,(848/14175)=(8/567)^2$, and with the other rows we find
\begin{equation}\label{eq:trace_E10}
2-\mathrm{C}=\left(\frac{16\,\pi}{567}\right)^2\frac{\mathrm{E}^{10}}{t^4}\left(1+\sum_{k=1}^6\frac{c_k}{t^k}\right)+\mathcal{O}\left(\mathrm{E}^{15}\right)\,,
\end{equation}
with the coefficients
\begin{equation}\label{eq:trace_ck}
\begin{aligned}
c_1&=\frac{3}{2}\,,&\qquad c_2&=\frac{276551}{260000}\,,&\qquad c_3&=\frac{2834729}{6240000}\,,\\[6pt]
c_4&=\frac{3941338439}{35043840000}\,,& c_5&=\frac{322750651}{23362560000}\,,& c_6&=\frac{145227583}{227084083200}\,.
\end{aligned}
\end{equation}
They are all positive. For each fixed $t>0$ one has therefore $\mathrm{C}<2$ for all sufficiently small $\mathrm{E}>0$, while $\mathrm{C}=2$ at $\mathrm{E}=0$. The trace depends on the energy.

\section{The spectral determinants at large energy}\label{app:asymptotics}

This appendix derives the expansions of Section~\ref{sec:asymptotics}.

\paragraph{The spectral determinants as values at the origin.}
The Wronskian~\eqref{eq:Q_defs} does not depend on $x$, and we can compute it at the origin, where the values of $\psi_\pm$ and of their derivatives are given by~\eqref{eq:psi_pm},
\begin{equation}\label{eq:Q_chi0}
\begin{aligned}
\mathrm{Q}_+&=\chi\left(0\right)\psi_+'\left(0\right)-\chi'\left(0\right)\psi_+\left(0\right)=\chi\left(0\right)\,,\\
\mathrm{Q}_-&=\chi\left(0\right)\psi_-'\left(0\right)-\chi'\left(0\right)\psi_-\left(0\right)=-\chi'\left(0\right)\,.
\end{aligned}
\end{equation}
The origin is a regular point of the equation, so that $\chi(0)$ and $\chi'(0)$ are finite. Here $\chi$ is the solution that decays at infinity, continued to the origin along the path of $\mathrm{Q}_\pm$, which passes between $x_*^{(2)}$ and $x_*^{(0)}$. Its normalisation is~\eqref{eq:chi_norm}, and it fixes that of $\mathrm{Q}_\pm$. The problem is therefore to follow one solution from infinity to the origin. At large energy the WKB expansion does it, and we must find a path along which the expansion holds. We do not estimate the remainders.

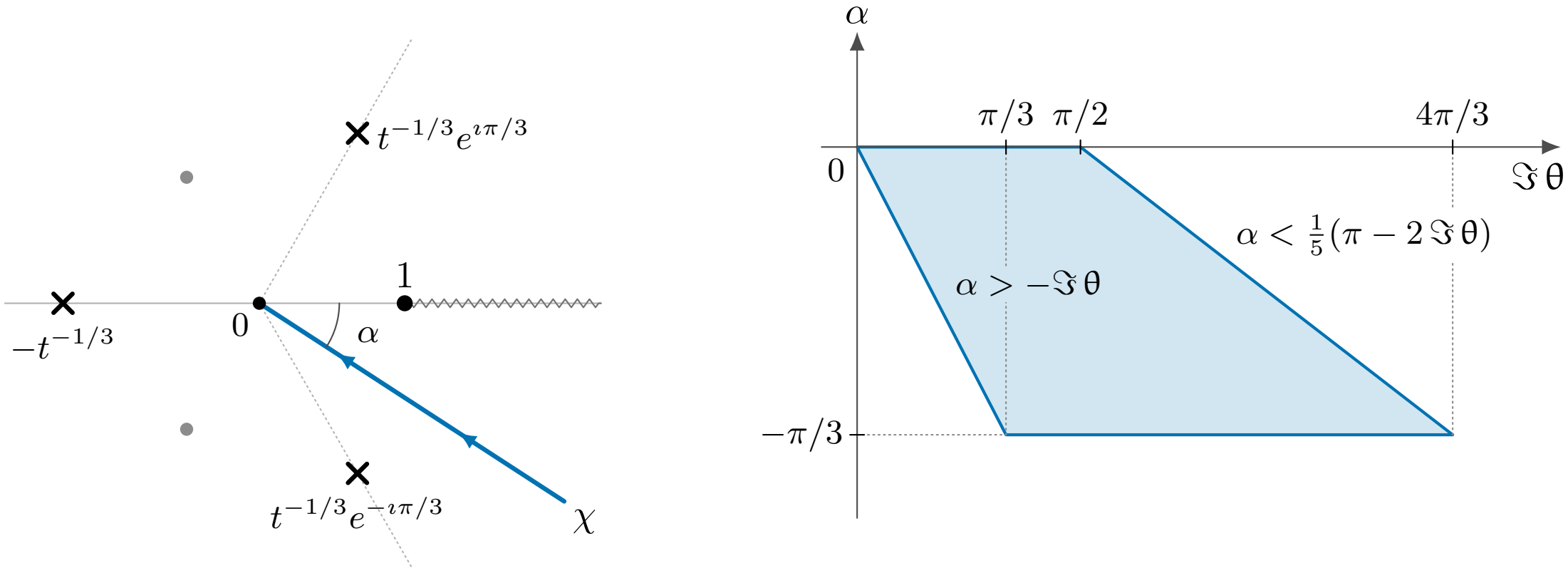
\begin{figure}[t]
\centering
\begin{tikzpicture}[font=\small, line cap=round, line join=round, >={Latex[length=5pt,width=4pt]}]
  \begin{scope}[scale=1.35]
    \draw[black!30] (-1.75,0) -- (2.35,0);
    \draw[black!30, densely dotted] (0,0) -- (60:2.1) (0,0) -- (-60:2.1);
    \draw[black!55, decorate, decoration={zigzag, segment length=3.2pt, amplitude=1.1pt}] (1,0) -- (2.35,0);
    \foreach \ang in {60,180,300}{
      \draw[very thick] (\ang:1.35) ++(-0.065,-0.065) -- ++(0.13,0.13);
      \draw[very thick] (\ang:1.35) ++(-0.065,0.065) -- ++(0.13,-0.13);
    }
    \foreach \ang in {120,240} \fill[black!45] (\ang:1) circle[radius=0.045];
    \fill (1,0) circle[radius=0.055];
    \draw[pathA, very thick, marrow=0.35, marrow=0.75] (-33:2.5) -- (0,0);
    \draw[black!70] (0.55,0) arc[start angle=0, end angle=-33, radius=0.55];
    \node[font=\footnotesize] at (-16:0.78) {$\alpha$};
    \fill (0,0) circle[radius=0.045];
    \node[anchor=north east, inner sep=2.5pt, font=\footnotesize] at (0,0) {$0$};
    \node[anchor=south, inner sep=4pt] at (1,0) {$1$};
    \node[anchor=north west, inner sep=2pt] at (-33:2.5) {$\chi$};
    \node[anchor=west, inner sep=5pt, font=\footnotesize] at (60:1.35) {$t^{-1/3}e^{\imath\pi/3}$};
    \node[anchor=north, inner sep=6pt, font=\footnotesize] at (180:1.35) {$-t^{-1/3}$};
    \node[anchor=north, inner sep=6pt, font=\footnotesize] at (300:1.35) {$t^{-1/3}e^{-\imath\pi/3}$};
  \end{scope}
  \begin{scope}[shift={(5.55,1.45)}, x=1.32cm, y=2.55cm]
    \fill[pathA!18] (0,0) -- ({pi/3},{-pi/3}) -- ({4*pi/3},{-pi/3}) -- ({pi/2},0) -- cycle;
    \draw[pathA, thick] (0,0) -- ({pi/3},{-pi/3}) -- ({4*pi/3},{-pi/3}) -- ({pi/2},0) -- cycle;
    \draw[->, black!70] (-0.25,0) -- (4.95,0) node[below, inner sep=4pt, text=black, xshift=-6pt] {$\Im\,\uptheta$};
    \draw[->, black!70] (0,-1.35) -- (0,0.42) node[above, inner sep=2pt, text=black] {$\alpha$};
    \draw[black!45, densely dotted] (0,{-pi/3}) -- ({pi/3},{-pi/3}) -- ({pi/3},0) ({4*pi/3},{-pi/3}) -- ({4*pi/3},0);
    \foreach \x/\l in {{pi/3}/{\pi/3},{pi/2}/{\pi/2},{4*pi/3}/{4\pi/3}}{
      \draw (\x,-0.025) -- (\x,0.025);
      \node[above, inner sep=3.5pt, font=\footnotesize] at (\x,0) {$\l$};
    }
    \draw (-0.05,{-pi/3}) -- (0.05,{-pi/3});
    \node[left, inner sep=3.5pt, font=\footnotesize] at (0,{-pi/3}) {$-\pi/3$};
    \node[anchor=north east, inner sep=3pt, font=\footnotesize] at (0,0) {$0$};
    \node[font=\footnotesize, anchor=west, fill=pathA!18, inner sep=1pt] at (0.66,-0.5) {$\alpha>-\Im\,\uptheta$};
    \node[font=\footnotesize, anchor=west, fill=white, inner sep=1.5pt] at (2.62,-0.32) {$\alpha<\frac{1}{5}\left(\pi-2\,\Im\,\uptheta\right)$};
  \end{scope}
\end{tikzpicture}
\caption{Left, the plane of $\hat x$ with the ray along which the subdominant solution is continued to the origin. The dots are the turning points and the crosses the singular points. The ray passes below the turning point $\hat x=1$ and does not cross any singular point if $-\pi/3<\alpha<0$. Right, the region~\eqref{eq:alpha_region}. For every $0<\Im\,\uptheta<4\pi/3$ there is a direction $\alpha$ along which the WKB expansion holds.}
\label{fig:wkbray}
\end{figure}

\paragraph{The path.}
In the variable $\hat x$ the singular points do not move, and the path to the origin passes between those with $\arg\hat x=\pm\pi/3$. The turning point $\hat x=1$ lies between them, and we must choose on which side of it the path passes. We take the ray $\hat x=ye^{\imath\alpha}$ with $y>0$ and $-\pi/3<\alpha<0$, which passes below it. When $y$ grows from $0$ to $\infty$, the point $\hat x^3-1$ moves along a straight line from $-1$ to infinity, and its argument increases from $-\pi$ to $3\alpha$. The phase of $e^{\uptheta}\sqrt{\hat x^3-1}\,\mathrm d\hat x$ therefore varies between $\Im\,\uptheta+\alpha-\pi/2$ and $\Im\,\uptheta+5\alpha/2$. If both values lie between $-\pi/2$ and $\pi/2$, the exponential in the WKB approximation of $\chi$ is monotonic along the ray and the approximation can be continued to the origin. This gives the conditions
\begin{equation}\label{eq:alpha_region}
-\frac{\pi}{3}<\alpha<0\,,\qquad -\Im\,\uptheta<\alpha<\frac{\pi-2\,\Im\,\uptheta}{5}\,.
\end{equation}
The upper and the lower bounds are compatible for every $0<\Im\,\uptheta<4\pi/3$ (Figure~\ref{fig:wkbray}).

\paragraph{The expansion along the path.}
With the normalisation~\eqref{eq:chi_norm} the logarithm of the subdominant solution has the formal WKB expansion
\begin{equation}\label{eq:chi_wkb}
\begin{aligned}
\log\chi\simeq{}&-e^{\uptheta}\left[\frac{2}{5}\,\hat x^{5/2}-\int_{\hat x}^\infty\left(\sqrt{y^3-1}-y^{3/2}\right)\mathrm dy\right]-\frac14\log\left(\hat x^3-1\right)-\frac14\log\mathrm{E}\\
&+\sum_{n\ge2}\left(-1\right)^n e^{-\left(n-1\right)\uptheta}\int_{\hat x}^\infty\beta_n'\,\mathrm dy\,.
\end{aligned}
\end{equation}
The differentials are those of Section~\ref{sec:energy}, with $\beta_0'=\sqrt{\hat x^3-1}$ positive on $\hat x>1$ and continued along the path. For the decaying solution $\beta_0'$ is replaced by $-\beta_0'$, which changes the sign of the terms of even order. At large $\hat x$ the bracket is $(2/5)\,\hat x^{5/2}+\hat x^{-1/2}+\mathcal{O}(\hat x^{-7/2})$, which reproduces the first and the last terms of~\eqref{eq:chi_norm}.

\paragraph{The leading terms.}
At $\hat x=0$ the first term is $e^\uptheta\int_0^\infty(\sqrt{\hat x^3-1}-\hat x^{3/2})\,\mathrm d\hat x$ along the path. We rotate the path to $\arg\hat x=-\pi/3$, where $\hat x^3=-u^3$ and $\sqrt{\hat x^3-1}=-\imath\sqrt{u^3+1}$ with $u=|\hat x|$. By~\eqref{eq:B_const} the integral is $-\imath\,e^{-\imath\pi/3}\,\mathrm{B}/2=(\mathrm{B}/2)\,e^{-\imath\vartheta_c}$. Since $\log(\hat x^3-1)=-\imath\pi$ at the origin, the next two terms are $-(1/4)(\log\mathrm{E}-\imath\pi)=-(1/4)\log(-\mathrm{E})$. This gives the first terms of $\log\mathrm{Q}_+$. For $\mathrm{Q}_-$ the derivative multiplies $\chi(0)$ by
\begin{equation}
\mathrm{E}^{-1/3}\,e^\uptheta\,\sqrt{\hat x^3-1}\,\Big|_{\hat x=0}=-\imath\,\mathrm{E}^{1/2}=\left(-\mathrm{E}\right)^{1/2}\,,
\end{equation}
and the coefficient of the logarithm changes from $-1/4$ to $1/4$.

\paragraph{The coefficient $d_1$.}
It is the integral of $\beta_2'$ from $0$ to $\infty$ along the path. We divide it at the turning point, where the integrand contains half-integer powers of $\hat x-1$, so that the integral is the sum of two finite parts.
\begin{enumerate}
\item[\textit{(i)}] On $\hat x>1$ the finite part is half of the period $\Pi_2$. By~\eqref{eq:ceff_wkb} it is $-\pi c_{\textit{eff}}/(6\mathrm{B})$.
\item[\textit{(ii)}] On $0<\hat x<1$ the path passes below the turning point, where $\beta_0'=-\imath\sqrt{1-\hat x^3}$, and the finite part is imaginary. By~\eqref{eq:creg_int} the term with $\Delta\mathrm{W}$ is
\begin{equation}
\frac{\imath}{2}\int_0^1\frac{\Delta\mathrm{W}\left(\hat x\right)\mathrm d\hat x}{\sqrt{1-\hat x^3}}=\frac{\imath\pi}{6\sqrt3\,\mathrm{B}}\left(c_{\textit{reg}}-\frac25\right)\,.
\end{equation}
The remaining term is that of the undeformed equation. By~\eqref{eq:beta2_zero} it is that of a centrifugal term with $l(l+1)=-1/6$, up to the derivative of a function whose expansions at $\hat x=0$ and $\hat x=1$ have no constant term, so that its finite part vanishes. The relation~\eqref{eq:fp_01} holds also for $k=0$, with the finite part at $u=0$ on the right-hand side, and by~\eqref{eq:beta_norm} this term adds $2/5$ to the bracket.
\end{enumerate}
The sum of the two parts is $d_1$ in~\eqref{eq:Q_asym}.

\paragraph{The coefficients $d_{3,\pm}$.}
By~\eqref{eq:beta34} the differential $\beta_3'$ is a total derivative. Its contribution to $\log\mathrm{Q}_+$ is $-(1/2)\,\beta_2'/\beta_0'$ at the origin, which vanishes because $\textbf{N}(u)=\mathcal{O}(u)$, and there is no term of order $e^{-2\uptheta}$. At the next order
\begin{equation}
d_{3,+}=\int_0^\infty\beta_4'\,\mathrm d\hat x=\frac{\beta_3'}{2\beta_0'}\,\bigg|_{\hat x=0}-\frac12\int_0^\infty\frac{\beta_2'^2}{\beta_0'}\,\mathrm d\hat x\,.
\end{equation}
The first term is imaginary, because at the origin $\beta_0'=-\imath$ and $\beta_3'=t-3/8$, which follows from~\eqref{eq:beta34} and $\textbf{N}(u)=(64\,t-24)\,u+\mathcal{O}(u^2)$. In the second one the region $\hat x>1$ gives half of the period $\Pi_4$, and the region $0<\hat x<1$ an imaginary number. For $\mathrm{Q}_-$ the derivative adds $-\beta_3'/\beta_0'$ at the origin. Hence
\begin{equation}\label{eq:d3_diff}
2\,\Re\,d_{3,+}=2\,\Re\,d_{3,-}=\Pi_4\,,\qquad d_{3,-}-d_{3,+}=\imath\left(\frac38-t\right)\,.
\end{equation}

\paragraph{The Stokes multiplier.}
Let $0<\Im\,\uptheta<\pi/3$. The points $\uptheta+\imath\pi$ and $\uptheta-\imath\pi$ lie in the two regions where the expansion and its complex conjugate hold. The leading exponents of the two terms on the right-hand side of~\eqref{eq:TQ_closed} differ by $(\imath\mathrm{B}/2)\,e^{\uptheta}$. The modulus of the first term is therefore smaller by a factor $\exp[-(\mathrm{B}/2)\,e^{\Re\,\uptheta}\sin\Im\,\uptheta]$, and
\begin{equation}
\log\mathrm{T}\simeq\pm\frac{\imath\pi}{5}+\log\mathrm{Q}_\pm\left(\uptheta-\imath\pi\right)-\log\mathrm{Q}_\pm\left(\uptheta\right)\,.
\end{equation}
The constants cancel, because the two logarithms of $-\mathrm{E}$ differ by $2\pi\imath-\imath\pi\kappa=4\pi\imath/5$, the leading terms add up to $-\mathrm{B}\,e^\uptheta\cos\vartheta_c$, and of the other coefficients only the real parts remain, multiplied by $-2$. This is~\eqref{eq:T_asym}. Its coefficients are real, so that the expansion is the same for $-\pi/3<\Im\,\uptheta<0$. On the real axis the two terms of~\eqref{eq:TQ_closed} have the same modulus, and we use that $\mathrm{T}$ is entire. At fixed $t$ we can compute the Wronskian~\eqref{eq:T_chi} at a fixed point of the plane of $\hat x$ outside the singular points. There the two solutions grow at most as the exponential of a multiple of $e^{\Re\,\uptheta}$, and so does $\mathrm{T}$. The Phragm\'en--Lindel\"of principle, applied for $|\Im\,\uptheta|\le a<\pi/3$ to $e^{n\uptheta}$ times the remainder of order $n$ in the expansion of $\mathrm{T}\exp(-\sqrt3\,\mathrm{B}\,e^\uptheta/2)$, then extends it to the real axis.

\section{The driving terms from the classical curve}\label{app:paths}

The pseudoenergies~\eqref{eq:eps_wronskians} are logarithms of ratios of Wronskians. We assume that at large $\Re\,\uptheta$ the logarithm of such a ratio is $e^\uptheta$ times a period, the integral of the classical momentum along a path between two special points, as in the exact WKB analysis of polynomial potentials~\cite{Ito:2018eon,Ito:2019jio,Gaiotto:2009hg}. This does not follow from~\eqref{eq:Q_asym} alone, because in $\mathrm{D}$ the leading exponentials of the two products cancel. The coefficients~\eqref{eq:driving} of the driving terms are then given by the leading order of the WKB expansion. At this order only the classical momentum $\beta_0'=\sqrt{\hat x^3-1}$ of~\eqref{eq:wkb_eq} matters, that is the curve $y^2=\hat x^3-1$, and the deformation enters only through the position of the singular points. In this appendix we find the numbers~\eqref{eq:tba_masses} by integrating the momentum between the special points.

\begin{figure}[!ht]
\centering
\begin{tikzpicture}[scale=2.0, line cap=round, line join=round]
  \newcommand{\rsing}{1.3}
  \foreach \k in {0,1,2}{
    \coordinate (T\k) at ({120*\k}:1);
    \coordinate (S\k) at ({120*\k+60}:\rsing);
  }
  \foreach \k in {0,1,2}
    \draw[black!55, decorate, decoration={zigzag, segment length=3.2pt, amplitude=1.1pt}] (T\k) -- ({120*\k}:1.85);
  \draw[pathA, thin] (T1) -- (S1) (T2) -- (S2);
  \draw[pathB, thin, dashed] (T1) -- (S0) (T2) -- (S1);
  \draw[black, thin, dash dot] (T1) -- (S2) (T2) -- (S0);
  \draw[pathD, thin] (T1) -- (T2) -- (T0);
  \draw[pathE, thin] (S0) -- (S1) -- (S2);
  \draw[pathA, line width=1.5pt] (T0) -- node[pos=0.36, fill=white, inner sep=1.1pt, font=\large, text=black] {$\mathsf{a}$} (S0);
  \draw[pathB, line width=1.5pt, dashed] (T0) -- node[pos=0.36, fill=white, inner sep=1.1pt, font=\large, text=black] {$\mathsf{b}$} (S2);
  \draw[black, line width=1.5pt, dash dot] (T0) -- node[pos=0.826, fill=white, inner sep=1.1pt, font=\large] {$\mathsf{c}$} (S1);
  \draw[pathD, line width=1.5pt] (T0) -- node[pos=0.365, fill=white, inner sep=1.1pt, font=\large, text=black] {$\mathsf{d}$} (T1);
  \draw[pathE, line width=1.5pt] (S2) -- node[pos=0.835, fill=white, inner sep=1.1pt, font=\large, text=black] {$\mathsf{e}$} (S0);
  \foreach \k in {0,1,2}{
    \node[circle, fill, inner sep=1.7pt] at (T\k) {};
    \draw[very thick] (S\k) ++(-0.035,-0.035) -- ++(0.07,0.07);
    \draw[very thick] (S\k) ++(-0.035,0.035) -- ++(0.07,-0.07);
  }
  \path (0:1.3) ++(0,0.05) node[anchor=south, inner sep=1pt] {$\hat{x}_\circ^{(0)}$};
  \path (120:1.27) ++(-0.05,0) node[anchor=east, inner sep=1pt] {$\hat{x}_\circ^{(1)}$};
  \path (240:1.27) ++(-0.05,0) node[anchor=east, inner sep=1pt] {$\hat{x}_\circ^{(2)}$};
  \path (S0) ++(0.05,0.04) node[anchor=south west, inner sep=1pt] {$\hat{x}_*^{(0)}$};
  \path (S1) ++(-0.06,0) node[anchor=east, inner sep=1pt] {$\hat{x}_*^{(1)}$};
  \path (S2) ++(0.05,-0.04) node[anchor=north west, inner sep=1pt] {$\hat{x}_*^{(2)}$};
\end{tikzpicture}
\caption{The plane of $\hat{x}$, drawn for $1<t^{-1/3}<2$. The dots are the turning points $\hat{x}_\circ^{(k)}$, the crosses are the singular points $\hat{x}_*^{(k)}$ and the zigzag lines are the cuts. The thick lines are one path for each of the five classes, and the thin lines are their images under the rotations by $2\pi/3$. For larger $t^{-1/3}$ the path $\mathsf e$ is bent, and it still passes on the left of $\hat{x}_\circ^{(0)}$.}
\label{fig:paths}
\end{figure}
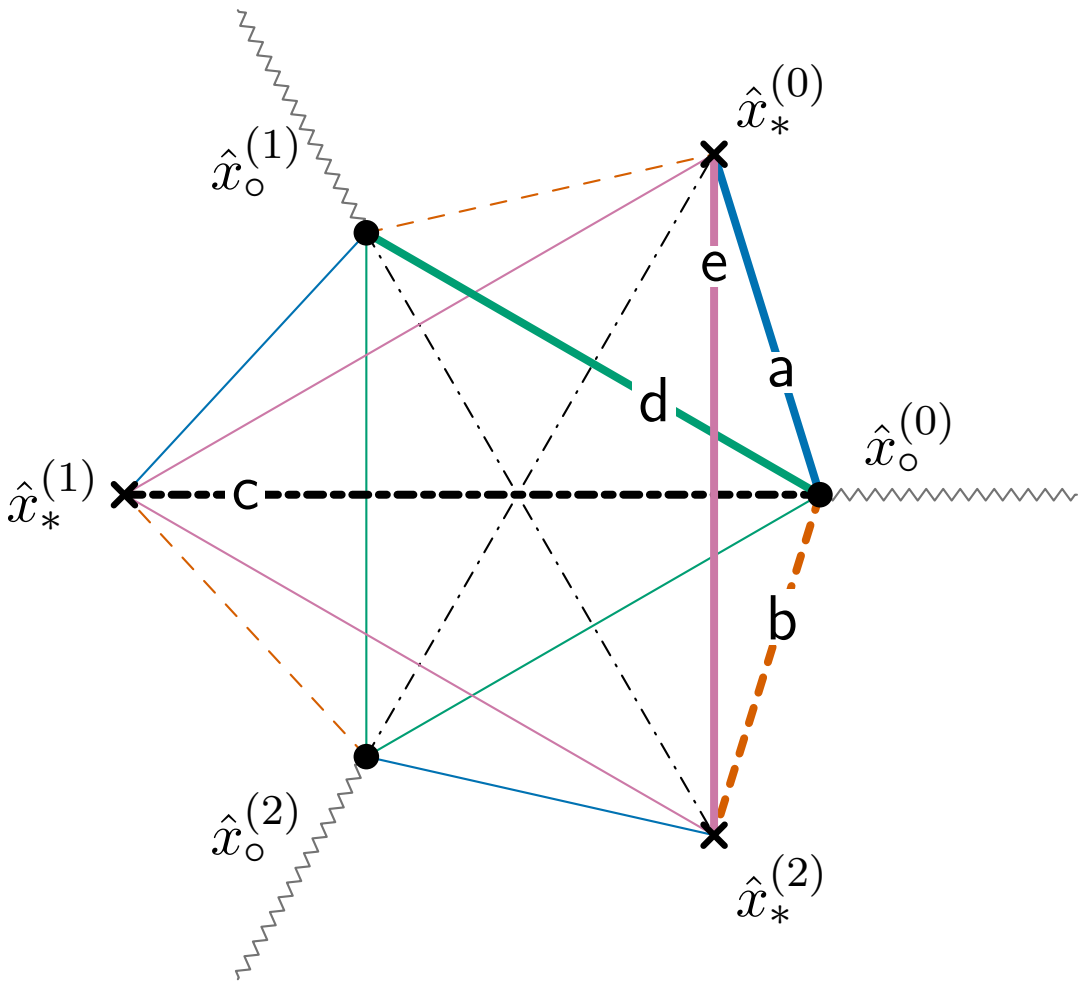

\paragraph{The special points.}
They are the three turning points and the three singular points,
\begin{equation}
\hat{x}_\circ^{(k)}=e^{2\pi \imath k/3}\,,\qquad \hat{x}_*^{(k)}=t^{-1/3}\,e^{\imath\pi(2k+1)/3}\,,\qquad k=0,1,2\,,
\end{equation}
shown in Figure~\ref{fig:paths}. To a path $\gamma$ between two of them we associate its period
\begin{equation}\label{eq:Z_gamma}
\mathcal Z_\gamma=2\int_\gamma\sqrt{\hat x^3-1}\,\mathrm d\hat x=-2\imath\int_\gamma\sqrt{1-\hat x^3}\,\mathrm d\hat x\,.
\end{equation}
The factor of two counts the two lifts of the path to the curve, which are taken with opposite orientations. The two lifts meet at each turning point. A singular point is a regular point of the curve, so that the two lifts of a path between two singular points are disjoint. The root $\sqrt{1-\hat x^3}$ is equal to one at the origin and is single-valued in the plane with the three cuts of the figure, so that the integral does not change if the path is deformed without crossing them.

\paragraph{Two integrals.}
We deform every path until it goes through the origin. We then need only the integrals from the origin to the special points. On the ray $\hat x=ue^{2\pi\imath k/3}$ one has $\hat x^3=u^3$, and on the ray $\hat x=ue^{\imath\pi(2k+1)/3}$ one has $\hat x^3=-u^3$. Hence
\begin{equation}\label{eq:two_integrals}
\begin{aligned}
\int_0^{\hat x_\circ^{(k)}}\sqrt{1-\hat x^3}\,\mathrm d\hat x&=e^{2\pi\imath k/3}\int_0^1\sqrt{1-u^3}\,\mathrm du=\frac{\mathrm{B}}{4}\,e^{2\pi\imath k/3}\,,\\
\int_0^{\hat x_*^{(k)}}\sqrt{1-\hat x^3}\,\mathrm d\hat x&=e^{\imath\pi(2k+1)/3}\int_0^{t^{-1/3}}\sqrt{1+u^3}\,\mathrm du=\mathrm{I}\left(t\right)e^{\imath\pi(2k+1)/3}\,.
\end{aligned}
\end{equation}
The first integral is $\textbf{B}(1/3,3/2)/3=\sqrt\pi\,\Gamma(4/3)/(2\,\Gamma(11/6))$, which is $\mathrm{B}/4$ by~\eqref{eq:B_const}. The second one is the definition~\eqref{eq:BI} of $\mathrm{I}(t)$. These two numbers are all that we need.

\paragraph{The five periods.}
The period of a path is $-2\imath$ times the difference of two of the integrals~\eqref{eq:two_integrals}. A rotation of the path by $2\pi/3$ multiplies its period by $e^{2\pi\imath/3}$, and a change of orientation multiplies it by $-1$. Up to these two operations there are five classes of paths. For the representatives drawn with a thick line in the figure we find the following periods.
\begin{equation}\label{eq:five_periods}
\renewcommand{\arraystretch}{1.55}
\setlength{\arraycolsep}{6pt}
\begin{array}{c|cc|lcl}
 & \textit{from} & \textit{to} & \multicolumn{3}{c}{\mathcal Z_\gamma}\\\hline
\mathsf a & \hat x_\circ^{(0)} & \hat x_*^{(0)} & -2\imath\left(e^{\imath\pi/3}\,\mathrm{I}-\mathrm{B}/4\right) & = & \sqrt3\,\mathrm{I}+\imath\left(\mathrm{B}/2-\mathrm{I}\right)=z_t\\
\mathsf b & \hat x_*^{(2)} & \hat x_\circ^{(0)} & -2\imath\left(\mathrm{B}/4-e^{-\imath\pi/3}\,\mathrm{I}\right) & = & \sqrt3\,\mathrm{I}-\imath\left(\mathrm{B}/2-\mathrm{I}\right)=\bar z_t\\
\mathsf c & \hat x_*^{(1)} & \hat x_\circ^{(0)} & -2\imath\left(\mathrm{B}/4+\mathrm{I}\right) & = & e^{-\imath\pi/2}\left(2\,\mathrm{I}+\mathrm{B}/2\right)=e^{-\imath\pi/2}\,m_{\mathsf c}\\
\mathsf d & \hat x_\circ^{(0)} & \hat x_\circ^{(1)} & -2\imath\left(e^{2\pi\imath/3}-1\right)\mathrm{B}/4 & = & e^{\imath\pi/3}\,\sqrt3\,\mathrm{B}/2=e^{\imath\pi/3}\,m_{\mathsf d}\\
\mathsf e & \hat x_*^{(2)} & \hat x_*^{(0)} & -2\imath\left(e^{\imath\pi/3}-e^{-\imath\pi/3}\right)\mathrm{I} & = & 2\sqrt3\,\mathrm{I}=m_{\mathsf e}
\end{array}
\end{equation}
Their moduli are the $m_{\mathsf g}$ of~\eqref{eq:tba_masses}, and $\varphi_t$ is the phase of the first one. Each entry can be checked by a numerical integration. We assume that the ratios~\eqref{eq:eps_wronskians} select these five paths, with shifts of $\uptheta$ by $\imath\pi/2$ for $\mathsf c$ and by $-\imath\pi/3$ for $\mathsf d$. The resulting factors $\imath$ and $e^{-\imath\pi/3}$ in $e^\uptheta$ cancel the phases of the corresponding periods in~\eqref{eq:five_periods}. This gives the first five coefficients in~\eqref{eq:driving}. The further assumption that $\log\mathrm{X}$ has no leading exponential gives $d_{\mathsf p}=0$.

\paragraph{The Lee--Yang limit.}
For $t\to0$ the singular points go to infinity, and the cubic oscillator with $l=0$ remains. In~\eqref{eq:two_integrals} only $\mathrm{I}$ depends on $t$. For large $u$ one has $\sqrt{1+u^3}=u^{3/2}+u^{-3/2}/2+\mathcal{O}(u^{-9/2})$, and the integral up to $u=t^{-1/3}$ is
\begin{equation}\label{eq:I_LY}
\mathrm{I}\left(t\right)=\frac{2}{5}\,t^{-5/6}+\frac{\mathrm{B}}{2}-t^{1/6}+\mathcal{O}\left(t^{7/6}\right)\,.
\end{equation}
The integral of $u^{3/2}$ gives the first term. Subtracting it leaves a convergent integral as $t\to0$, equal to $\mathrm{B}/2$ by~\eqref{eq:B_const}.

Substitution into~\eqref{eq:five_periods} gives the divergent and finite parts of the five periods,
\begin{equation}\label{eq:LY_periods}
\renewcommand{\arraystretch}{1.55}
\setlength{\arraycolsep}{10pt}
\begin{array}{c|cc}
 & \textit{divergent part} & \textit{finite part}\\\hline
\mathsf a & (4/5)\,e^{-\imath\pi/6}\,t^{-5/6} & m_{\mathsf d}\\
\mathsf b & (4/5)\,e^{\imath\pi/6}\,t^{-5/6} & m_{\mathsf d}\\
\mathsf c & (4/5)\,e^{-\imath\pi/2}\,t^{-5/6} & \sqrt3\,e^{-\imath\pi/2}\,m_{\mathsf d}\\
\mathsf d & 0 & e^{\imath\pi/3}\,m_{\mathsf d}\\
\mathsf e & (4\sqrt3/5)\,t^{-5/6} & 2\,m_{\mathsf d}
\end{array}
\end{equation}
The paths of $\mathsf a$, $\mathsf b$, $\mathsf c$ and $\mathsf e$ have an end on a singular point. They become infinitely long, and their periods diverge. The path of $\mathsf d$ joins two turning points, and its period does not depend on $t$. Its modulus $m_{\mathsf d}$ is the coefficient of the driving term that remains in the Lee--Yang limit of the integral equations (Section~\ref{sec:tba_equations}), and it fixes the finite parts of the other four periods.

\end{document}